\documentclass[
    prb,
    amsmath,
    amssymb,
    aps,
    superscriptaddress,
    floatfix,
    reprint,
    nofootinbib,
    nobibnotes,
    notitlepage
]{revtex4-1}

\usepackage[caption=false]{subfig}
\usepackage[normalem]{ulem}
\usepackage{amsfonts,amssymb,amsmath}
\usepackage{graphics}
\usepackage{graphicx}
\usepackage{nicefrac}
\usepackage{cases}
\usepackage{mathrsfs}
\usepackage{enumerate}
\usepackage{mathtools}
\usepackage{textcomp}
\usepackage{verbatim}
\usepackage{bm}          
\usepackage{soul}
\usepackage{cancel}
\usepackage{upgreek}
\usepackage{txfonts}
\usepackage{color}
\usepackage{float}
\usepackage{braket}
\usepackage{placeins}
\usepackage[colorlinks=true, urlcolor=blue, linkcolor=black]{hyperref}
\usepackage[papersize={8.5in,11in}]{geometry}
\usepackage{esint}
\renewcommand{\vec}[1]{\boldsymbol{#1}}
\newcommand {\be} {\begin{equation}}
\newcommand {\ee} {\end{equation}}
\newcommand {\e} {\varepsilon}

\usepackage{makecell}
\renewcommand{\arraystretch}{1.5} 

\begin{document}

\title{Chiral Spin Textures on a Triangular Lattice: Application to Valley-Polarized Wigner Crystals}

\author{Aatmaj Rajesh}
\thanks{These authors contributed equally to this work.}
\affiliation{Department of Physics, Ohio State University, Columbus, Ohio 43210, USA}

\author{Ahmed E. Fahmy}
\thanks{These authors contributed equally to this work.}
\affiliation{Department of Physics, Ohio State University, Columbus, Ohio 43210, USA}

\author{Austin Merkel}
\affiliation{Department of Physics, University of Texas, Austin, Texas 78712, USA}

\author{Brian Skinner}
\affiliation{Department of Physics, Ohio State University, Columbus, Ohio 43210, USA}

\date{\today}
\begin{abstract}
In the electronic Wigner crystal, the spin ordering is determined by an interplay between different ring exchange processes. In the presence of time reversal symmetry breaking, as arises in valley-polarized Wigner crystals in multilayer graphene, these ring exchange processes produce a chiral term in the spin Hamiltonian. Here we study the classical ground states of this Hamiltonian and find an intricate phase diagram that includes a cascade of skyrmion crystal phases. We develop an analytical description of these phases from which we obtain the full phase diagram and point to distinctive features in the magnetic susceptibility. We then use spin wave theory to understand the breaking of certain classically degenerate states and to comment on thermodynamic measurements that can distinguish different phases. We comment in detail on the application of our results to ongoing experiments in rhombohedral graphene. 

\end{abstract}
\maketitle

\section{Introduction}
\label{sec:Introduction}

The Wigner crystal (WC) is the canonical strongly-correlated state of a dilute two-dimensional electron system. When the Coulomb energy associated with electron-electron repulsion dominates over the kinetic energy, the electron positions freeze into a triangular lattice \cite{Wigner1934On}. The crystal's spin degrees of freedom remain active, and their ordering is governed by multi-particle ring exchange processes. While nearest-neighbor exchange favors antiferromagnetic (AFM) ordering, three-particle exchange favors ferromagnetism. A peculiarity of the triangular-lattice Wigner crystal is that three-particle exchange processes have a lower semiclassical action than nearest-neighbor exchange: even though three-particle tunneling involves a higher number of electrons moving, the corresponding potential energy barrier for simultaneously rotating three electrons in a triangular lattice is lower. Consequently, three-particle exchange dominates the spin Hamiltonian at asymptotically low electron density (large interaction parameter $r_s$), leading to ferromagnetic (FM) order \cite{chakravarty1999wigner, Katano2000Multiple, Kim2022interstitial}. At not-too-large $r_s$, in the vicinity of the quantum melting transition for the WC, multiple ring exchange processes are comparable in magnitude and the ordering is more complicated. Quantum Monte Carlo studies suggest a window of AFM order in between the quantum freezing transition $r_s \approx 32$ and the onset of FM order at $r_s \approx 38$ \cite{drummond2009phase, azadi2024quantum}. 

\begin{figure}
    \centering
    \includegraphics[width=\linewidth]{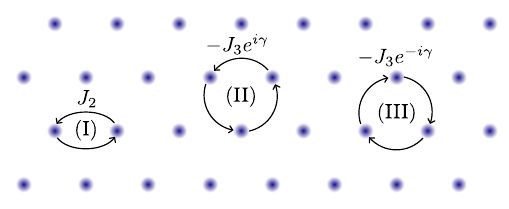}
    \caption{\textbf{Leading exchange processes in the Wigner crystal.} Process I represents two-particle exchange, while Process II (III) represents the counterclockwise (clockwise) three-particle ring exchange, which accumulates a Berry phase $\pm \gamma$. }
    \label{fig:ring_exchange}
\end{figure}

Interest in the nature of spin ordering in the WC has been revived by the dramatic appearance of evidence for Wigner crystallization in rhombohedral multilayer graphene at relatively high electron density \cite{Lu2024fractional, han_signatures_2025,  han2026evidence, sun2026real-space, zhou_competing_2026, skinner2026lecturenotestwodimensionalelectron}. In these experiments, the observed WC state precipitates from a valley-polarized Fermi liquid, suggesting that the WC is also valley polarized. It was pointed out in Refs.~\onlinecite{SandeepPRL, kim_exchange_2026} that for such a valley-polarized WC the presence of Berry curvature introduces a Berry phase to the ring exchange process, with a sign that depends on the direction of the exchange (see Fig.~\ref{fig:ring_exchange}). Consequently, the spin Hamiltonian acquires a chiral term even in the absence of magnetic field or spin-orbit coupling.  A minimal Hamiltonian for describing this effect includes only two-particle and three-particle exchange terms \cite{SandeepPRL}:
\begin{align}
H_\textrm{spin}  = & \, J_2 \sum_{\langle i, j \rangle} \left( \mathcal{P}_{ij} + \mathcal{P}_{ji} \right) - J_3 \sum_{i,j,k \in \triangle, \triangledown} \left( e^{i \gamma} \mathcal{P}_{ijk} + e^{-i \gamma} \mathcal{P}_{kji} \right) \nonumber \\
= & \, 4 \left(J_2 - J_3 \cos \gamma \right) \sum_{\langle i,j \rangle} \vec{S}_i \cdot \vec{S}_j  \nonumber \\  
& + 4 J_3 \sin\gamma\ \sum_{i,j,k \in \triangle, \triangledown} \vec{S}_i \cdot \left( \vec{S}_j \times \vec{S}_k \right) \nonumber \\
\equiv & \, J \sum_{\langle i,j \rangle} \vec{S}_i \cdot \vec{S}_j  + J_\chi \sum_{i,j,k \in \triangle, \triangledown} \vec{S}_i \cdot \left( \vec{S}_j \times \vec{S}_k \right).
\label{eq:Hspinchiral}
\end{align}
Here, $\gamma$ is the Berry phase associated with (counterclockwise) three-particle ring exchange, $J_2$ is the amplitude of two-electron exchange on neighboring sites of the triangular lattice, and $J_3$ is the amplitude for three-electron ring exchange on a given triangular plaquette. $\mathcal{P}_{ij}$ is a permutation operator that exchanges the spin labels on sites $i$ and $j$, and $\mathcal{P}_{ijk} = \mathcal{P}_{ij} \mathcal{P}_{jk}$ describes a counterclockwise ring exchange.

In this paper we consider the classical ground states of the Hamiltonian (\ref{eq:Hspinchiral}), including both FM and AFM nearest-neighbor coupling $J$, as well as the effect of Zeeman coupling (which in the WC context arises from Ising spin-orbit coupling and/or an external magnetic field). Using a variety of numerical techniques accompanied by linear spin-wave calculations, we find a remarkably intricate phase diagram that includes a cascade of skyrmion crystal phases. We analyze the magnetic signatures of these phases in detail and identify qualitative signatures of the magnetic phase transitions in the magnetic susceptibility and its symmetry.


Aspects of this problem have been studied previously in the context of magnetic insulators. On the AFM side $(J > 0)$, classical minimization of the Hamiltonian (\ref{eq:Hspinchiral}) yields a $120^\circ$ coplanar AFM state when $J_\chi/J$ is small, and a non-coplanar four-sublattice ``tetrahedral'' state when $J_\chi / J$ is large. (These two states are described in more detail below.) Near the boundary between these two states, density matrix renormalization group studies show a wide window occupied by a chiral spin liquid in the $S=1/2$ system \cite{KunYang_PhysRevB.96.075116}. A very recent study \cite{Bocquet2026skx2} also considers the Hamiltonian (\ref{eq:Hspinchiral}) for both FM and AFM values of $J$ and points out the existence of a skyrmion crystal phase. Our work extends the results of Ref.~\onlinecite{Bocquet2026skx2} in multiple ways, including extending the phase diagram to account for a Zeeman term, providing a finer resolution of the skyrmion crystal phases, describing these phases in terms of an analytic ansatz, computing the magnon spectra of the resulting phases, and providing features of the magnetic susceptibility that can distinguish the different phases.  Where our results overlap with Refs.~\onlinecite{KunYang_PhysRevB.96.075116, Bocquet2026skx2}, they agree.

The remainder of this paper is organized as follows. Section \ref{sec:Model and candidate ground states} introduces the spin Hamiltonian and defines a set of reference states, including the skyrmion crystal ansatz. Section \ref{sec:Numerical} describes our numerical methods. Section \ref{sec:Ground_state_phase} presents results for the ground state phase diagram and the magnetic susceptibility. Section \ref{main:sec-excitations} discusses the magnon excitations and their modification to the classical AFM phase, as well as thermodynamic quantities such as specific heat and entropy. Section \ref{sec:Wigner_section} discusses our results in the context of experiments on multilayer graphene. We conclude with a summary in Sec.~\ref{sec:conclusion}. 

\section{Model and candidate ground states}
\label{sec:Model and candidate ground states}

\subsection{Parameterization}
\label{subsec:Parameterization}
We treat the spins as classical vectors with magnitude $S=\tfrac12$ and write Eq.~\eqref{eq:Hspinchiral} with an applied field as
\begin{equation}
\begin{split}
\frac{H}{\tilde J} &= -\cos\varphi \sum_{\langle i,j\rangle} \vec S_i\cdot\vec S_j \\
  &\qquad + \sin\varphi \sum_{i,j,k\in\triangle,\triangledown} \vec S_i\cdot\big(\vec S_j\times\vec S_k\big) - B_z\sum_i S_i^z ,
\end{split}
\label{eq:Hparam}
\end{equation}
where we have made the substitutions
\begin{equation}
\begin{aligned}
\tilde J
&= \sqrt{J^2+J_\chi^2}
 = 4\sqrt{J_2^2-2J_2J_3\cos\gamma+J_3^2}, \\
\cos\varphi
&= \frac{4\left(J_3\cos\gamma-J_2\right)}{\tilde J},
\qquad
\sin\varphi
= \frac{4J_3\sin\gamma}{\tilde J}.
\end{aligned}
\label{eq:varphi}
\end{equation}
The field $B_z$ is specified in units of $\tilde J$. The single angle $\varphi$ fixes $J_\chi/J = -\tan\varphi$ across both signs of $J$, so that at $B_z = 0$ the value $\varphi=0$ corresponds to the pure ferromagnet, $\varphi=\pi/2$ to the pure chiral interaction, and $\varphi=\pi$ to the pure antiferromagnet. In the limit $J_2\to 0$, where three-particle exchange dominates, $\tilde J = 4J_3$ and $\varphi$ coincides with the Berry phase $\gamma$. We normalize $\tilde J = 1$ for convenience and quote the average energy per site. Except where otherwise stated, we focus on the limit of zero temperature.

A spatial mirror reflection reverses the orientation of every trianglular plaquette and maps $(\varphi, B_z)\to(-\varphi, B_z)$, while global spin inversion $\vec S_i\to-\vec S_i$ maps $(\varphi, B_z)\to(-\varphi,-B_z)$. It therefore suffices to consider $0\le\varphi\le\pi$ and $B_z\ge 0$. In this range $J_\chi\ge 0$, which favors textures with negative topological charge. Valley polarization in the system, which sets the sign of $J_\chi$, directly determines the topological charge of the resulting texture. Sites $i,j,k$ are taken to run counterclockwise over all triangles, and the topological charge is evaluated from the Berg--Lüscher solid angles $\Omega_{ijk}$\cite{Berg1981}, defined by
\begin{equation}
e^{i\Omega_{ijk}/2}
= \frac{1 + \hat{\vec S}_i\cdot\hat{\vec S}_j + \hat{\vec S}_j\cdot\hat{\vec S}_k + \hat{\vec S}_k\cdot\hat{\vec S}_i
      + i\,\hat{\vec S}_i\cdot\big(\hat{\vec S}_j\times\hat{\vec S}_k\big)}
       {\sqrt{2\big(1+\hat{\vec S}_i\cdot\hat{\vec S}_j\big)\big(1+\hat{\vec S}_j\cdot\hat{\vec S}_k\big)\big(1+\hat{\vec S}_k\cdot\hat{\vec S}_i\big)}},
\label{eq:BL}
\end{equation}

where $-2\pi<\Omega_{ijk}<2\pi$ and $Q = \frac{1}{4\pi}\sum_{\triangle,\triangledown}\Omega_{ijk}$.

\begin{figure}
    \centering
    \includegraphics[width=\linewidth]{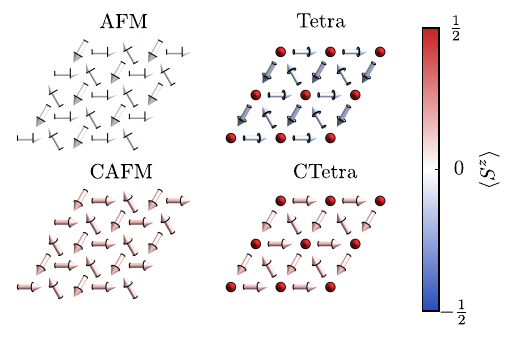}
    \caption{\textbf{Reference state spin textures.} (First row) Spin textures are shown for the zero-field $120 ^\circ$ coplanar antiferromagnetic (AFM) and tetrahedral (Tetra) states at $\varphi=\pi$ and $\varphi=2\pi/3$ respectively. (Second row) Under a finite field $B_z=1.5$, the spins in both textures cant towards the magnetic field, yielding the umbrella canted antiferromagnet (CAFM) and canted tetrahedral (CTetra) states.}
    \label{fig:reference_states.pdf}
\end{figure}

\subsection{Ferromagnetic, antiferromagnetic, and tetrahedral states}
\label{subsec:Reference states}
Several candidate ground states have closed-form energies. Figure \ref{fig:reference_states.pdf} shows the spin textures of these states. The ferromagnet (FM) has
\begin{equation}
E_\textrm{FM} = -\frac 3 4\cos\varphi - \frac 1 2B_z .
\label{eq:E_fm}
\end{equation}

For $\varphi>\pi/2$, the Heisenberg coupling is antiferromagnetic. At zero field, this coupling favors the $120^\circ$ coplanar antiferromagnet (AFM), which has no net magnetization or scalar chirality. At finite $B_z$, the AFM gives way to a canted antiferromagnet (CAFM). Classically, the Heisenberg energy of the CAFM depends only on its average magnetization, and the chiral term cancels between up and down triangles, so every three-sublattice state with the same average spin (including umbrella, Y, and V states\cite{afmQOBDKawamura1985, afmQOBDChubukov1991}) is degenerate. Quantum fluctuations lift this degeneracy, as we explore in Sec.~\ref{main:sec-afm}. As a representative, we take the umbrella state, in which all spins share the same polar angle $\theta$ from the $\hat z$ axis. The CAFM has energy
\begin{equation}
E_\text{CAFM} = -\frac 3 8 |\cos\varphi| - \frac{B_z^2}{18|\cos\varphi|},~~\cos\theta = \frac{2B_z}{9|\cos\varphi|},
\label{eq:E_CAFM}
\end{equation}
up to the saturation field $B_{\text{sat}} = \frac 9 2|\cos\varphi|$. Its magnetization grows linearly up to saturation, where it transitions continuously into the FM.

The four-sublattice tetrahedral (Tetra) state has four spin directions defined by the vertices of a regular tetrahedron. It has zero net magnetization, uniform scalar chirality $|\hat{\vec S}_i\cdot(\hat{\vec S}_j\times\hat{\vec S}_k)| = 4/(3\sqrt3)$ on every triangle, and $Q=-2$ over every unit cell. At $B_z=0$, this state has energy
\begin{equation}
E_\textrm{Tetra} = \frac 1 4\cos\varphi - \frac{1}{3\sqrt3}\sin\varphi.
\label{eq:E_tet}
\end{equation}
For finite $B_z$, one sublattice points along $\hat z$ while the others cant toward the $\hat z$ axis with common polar angle $\theta$, preserving the threefold symmetry about $\hat z$. This canted tetrahedral (CTetra) state has energy
\begin{equation}
\begin{aligned}
E_{\mathrm{CTetra}}
={}&-\frac{\cos\varphi}{16}
\left(9\cos^2\theta+6\cos\theta-3\right) \\
&-\frac{3\sqrt{3}\sin\varphi}{32}
(1-\cos\theta)^2(1+\cos\theta) \\
&-\frac{B_z}{8}(1+3\cos\theta),
\\[0.5ex]
\cos\theta
={}&\frac{1}{3}
+\frac{2\sqrt{3}\,|\cos\varphi|}{3\sin\varphi} \\
&-\frac{2}{3\sin\varphi}
\sqrt{
\left(\sqrt{3}\,|\cos\varphi|+\sin\varphi\right)^2
-\sqrt{3}B_z\sin\varphi
}.
\end{aligned}
\label{eq:E_Ctet}
\end{equation}

For $\pi/2 \leq \varphi \leq \varphi_t$, there is a first-order transition between the CTetra and FM states with critical polar angle and field given by
\begin{equation}
    \cos\theta_{c}=\frac{\sqrt 3 |\cos \varphi|}{\sin \varphi}, ~B_{c}=\frac 5 2 |\cos \varphi| + \frac{3 \sqrt 3}{4} \frac{\cos^2 \varphi}{\sin \varphi} + \frac{\sqrt 3} 4 \sin \varphi
    \label{eq:Ctet critical values}
\end{equation}
The upper end of this window in $\varphi$ is set by the CAFM, with
\begin{equation}
    \varphi_t=\pi-\tan^{-1}\!\left(\frac{4+\sqrt7}{\sqrt3}\right)\approx1.826,~~B_{t}=\frac92|\cos\varphi_t|\approx1.135,
    \label{eq:tet triple point}
\end{equation}
the triple point of the CTetra, CAFM and FM states. For $\varphi>\varphi_t$ the CTetra state instead undergoes a first-order transition into the CAFM, at the field where Eqs.~\eqref{eq:E_CAFM} and ~\eqref{eq:E_Ctet} cross. The boundary reaches $B_z=0$ at $\varphi=\pi-\tan^{-1}(3\sqrt3/8)\approx2.566$.

\begin{figure}
    \centering
    \includegraphics[width=\linewidth]{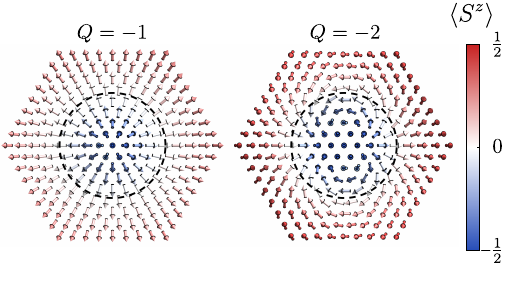}
    \caption{\textbf{Visualization of single skyrmion textures.} Spin textures are shown for skyrmions of charge $Q=-1$ and $Q=-2$ with $R=4$, as parameterized by Eqs. \eqref{eq:Wsingle} and \eqref{eq:stereo}. The dashed circle of radius $R$ indicates the distance from the core where $S_z=0$, setting the effective size of the skyrmion.}
    \label{fig:Q1_Q2_skyrmions}
\end{figure}

\subsection{Skyrmion instability}

When the chiral interaction (or, equivalently, the angle $\varphi$) is weak, the ground state of the spin system is FM. At a critical value of $\varphi$, the system becomes unstable with respect to forming a skyrmionic spin texture with long wavelength. We can understand the location of this instability by calculating the energy associated with forming a single skyrmion. Here we calculate this energy for arbitrary $Q<0$ as a function of $\varphi$ at $B_z=0$. We assume that the spin texture varies over distances large compared to the lattice constant, allowing us to adopt a continuum approach.

With $z=x+iy$, the parameterization is as follows\cite{Belavin1975}:
\begin{equation}
    W(z)=e^{i \alpha}(R/z)^{|Q|}, ~~R > 0,~ \alpha\in [0, 2\pi)
\label{eq:Wsingle}
\end{equation}
\begin{equation}
\vec{S}=\frac{1}{2(1+|W|^2)}(2 \text{ Re }W, -2\text{ Im } W,1-|W|^2)
\label{eq:stereo}
\end{equation}
where $R$ effectively sets the skyrmion size, with $r=R$ the radius at which $S_z=0$. The phase $\alpha$ sets the helicity of the skyrmion by producing uniform rotations of all spins about the $\hat z$ axis. Since this rotation is a $U(1)$ symmetry of our system, the helicity is an exact degeneracy. Therefore, without loss of generality, we can take $\alpha=0$. Figure \ref{fig:Q1_Q2_skyrmions} shows the spin textures produced by this parameterization for $Q=-1$ and $Q=-2$ skyrmions.

We can expand each term in the Hamiltonian to fourth order in the relative angle and approximate the energy as an integral rather than a discrete sum. For the Heisenberg interaction,
\begin{equation}
\sum_{\langle i,j \rangle} \vec S_i \cdot \vec S_j \approx \frac{\sqrt3}{2a^2}A-\sqrt3\pi |Q|+\frac{\sqrt3\pi^2}{12}\, g_{|Q|}\, \frac{a^2}{R^2},
\label{heisenberg_energy}
\end{equation}
where
\begin{equation}
g_{n}=\frac{n(n+1)}{\pi}\,\Gamma\!\left(\tfrac1n\right)\Gamma\!\left(2-\tfrac1n\right),
\end{equation}
so that $g_1=2/\pi$ and $g_2=3$. The first term is the ferromagnetic energy and scales with area $A$, and the second is the exchange energy of the skyrmion. Since $W$ is holomorphic, it saturates the Belavin-Polyakov bound\cite{Belavin1975} and depends only on $Q$. The last term is a higher-order correction. The derivation is detailed in Sec. \ref{subsec:heisenberg term}.

For the chiral term, similarly expanding out to fourth order and integrating gives
\begin{equation}
\sum_{ \langle i,j,k \rangle\in \triangle,\triangledown} \vec S_{i}\cdot(\vec S_j \times \vec S_k)\approx -\pi|Q| + \frac{\pi^2}{4}\, g_{|Q|}\, \frac{a^2}{R^2} .
\label{chiral_energy}
\end{equation}
Here, the first term is topological and the second is a higher-order correction. The derivation is detailed in Sec. \ref{subsec:chiral term}.

The full energy is then
\begin{equation}
\begin{split}
E &= -\frac{\sqrt 3}{2a^2}A\cos \varphi \\
  &\quad + \left(\sqrt 3 \pi|Q| - \frac{\sqrt 3 \pi^2}{12} g_{|Q|}\, \frac{a^2}{R^2}\right)\cos\varphi \\
  &\quad - \left(\pi|Q| -\frac{\pi^2}{4} g_{|Q|}\, \frac{a^2}{R^2}\right)\sin \varphi .
\end{split}
\end{equation}
We can define the chemical potential of a single skyrmion to be $\mu \equiv E-E_{\mathrm{ferro}}$ where $E_{\mathrm{ferro}}=-\frac{\sqrt 3}{2a^2}A\cos \varphi$ is the FM state's total energy over area $A$ at zero field. Then,
\begin{equation}
\begin{split}
\mu &= \frac{\sqrt 3 \pi}{12}\left(12|Q|-\pi g_{|Q|}\, \frac{a^2}{R^2}\right)\cos \varphi \\
  &\quad -\frac{\pi}{12}\left(12|Q|-3\pi g_{|Q|}\, \frac{a^2}{R^2}\right)\sin \varphi
\end{split}
\label{eq:skyrmion_mu}
\end{equation}
and
\begin{equation}
\frac{\partial \mu}{\partial R}=-\frac{\pi^2 }{6}\, g_{|Q|}\, \frac{a^2}{R^3}\left(3\sin \varphi - \sqrt 3 \cos \varphi\right).
\end{equation}
For $\varphi < \varphi_s\equiv\pi/6$, the value of $\partial \mu/\partial R>0$, meaning that a single skyrmion added to the system tends to shrink until it fanishes. For $\varphi>\varphi_s$, on the other hand, $\partial \mu/\partial R > 0$ so that an isolated skyrmion tends to expand without limit. There is therefore no stable single skyrmion of finite size for any $Q$. Depending on the sign of $\varphi-\varphi_s$, a single skyrmion will either grow or shrink without bound.

The critical value where $\mu =0$ is given by
\begin{equation}
\varphi_{c}=\tan^{-1}\!\left(\sqrt 3\, \frac{12|Q|-\pi g_{|Q|}\, a^2/R^2}{12|Q|-3\pi g_{|Q|}\, a^2/R^2}\right)>\varphi_s .
\end{equation}
In the limit of $R\to \infty$, the critical value is
\begin{equation}
\varphi_c = \tan^{-1}(\sqrt 3)=\frac \pi 3 \approx 1.047,
\end{equation}
independent of $Q$. This corresponds to $|J_\chi/J|=\sqrt 3$.

Therefore, at $\varphi=\pi/3$, we expect a degeneracy in the ground state between a ferromagnet and a single infinitely large skyrmion of any charge. For $\varphi>\pi/3$, $\mu<0$ for every $Q<0$, so the ferromagnet is unstable toward the formation of skyrmions, motivating the skyrmion crystal ansatz below.

\subsection{Skyrmion crystal ansatz}
\label{subsec:skyrmion crystal ansatz}

When the chiral interaction is only slightly larger than the critical value associated with skyrmion formation, or in other words $\varphi$ is slightly larger than $\varphi_c$, the skyrmions are large compared with the lattice spacing, and at leading order, the chiral term reduces to the topological charge. At fixed $Q$, the energy is therefore minimized by minimizing the exchange energy, which obeys the Belavin-Polyakov bound, and saturates only when the stereographic coordinate $W$ is holomorphic\cite{Belavin1975}. A holomorphic periodic texture is described by an elliptic function on its magnetic lattice. A non-constant elliptic function has at least two poles per unit cell, counted with multiplicity\cite{Ahlfors1979}. The number of poles, weighted by their degree, equals $|Q|$, so no holomorphic texture carries $|Q|=1$ per cell, leaving a minimum charge of $|Q|=2$. Independently, Monte Carlo annealing at intermediate $\varphi$, as described in Sec. \ref{subsec:Monte Carlo annealing}, converges to approximately periodic textures with a triangular superlattice carrying $Q=-2$ per magnetic unit cell. 

Together, these motivate a variational family of $Q=-2$ skyrmion crystals as a ground-state ansatz, defined by a holomorphic continuum texture sampled on the WC lattice. We replace Eq.~\eqref{eq:Wsingle} with the doubly periodic
\begin{equation}
    W_{\pm}(z)= (K\wp(z))^{\pm1}, ~~~K>0,
    \label{eq:Wlattice}
\end{equation}
where
\begin{equation}
  \wp(z) = \frac{1}{z^2}
  + \sum_{\lambda \in \Lambda_s \setminus \{0\}}
    \left[ \frac{1}{(z-\lambda)^2} - \frac{1}{\lambda^2} \right]
\end{equation}
is the Weierstrass elliptic function of the skyrmion lattice $\Lambda_s$, taken to be triangular. Weierstrass functions have previously been used to construct $|Q|=2$ skyrmion lattices in exchange-only models\cite{Capic2019}. We then apply the stereographic projection of Eq.~\eqref{eq:stereo}. 

In $W_+$, the double pole of $\wp$ at each point of $\Lambda_s$ yields a core with $\vec S=-\frac 1 2 \hat z$. Near each core, $W_+\approx K/z^2$, the isolated $Q=-2$ skyrmion of Eq. \eqref{eq:Wsingle}, with $R=K^{1/2}$. Therefore, $W_+$ describes a triangular lattice of $Q=-2$ skyrmions. In $W_-$, the two simple zeros of $\wp$ per unit cell produce a honeycomb lattice of $Q=-1$ skyrmions.

Because $W\to W^{-1}$ describes a global $\pi$ rotation of all spins about $\hat x$, which leaves the Heisenberg and chiral terms unchanged, the two ans\"atze are exactly degenerate at $B_z=0$. A nonzero $B_z$ lifts the degeneracy by selecting the orientation that is more easily canted by the field.

We take $\Lambda_s$ to be a triangular lattice spanned by 
\begin{equation}
\begin{aligned}
  \vec w_1 &= \frac{1}{q}\left( m\,\vec a_1 + n\,\vec a_2 \right),\\
  \vec w_2 &= R_{60^\circ}\,\vec w_1=\frac 1 q \left(-n \vec a_1 + (m+n)\vec a_2\right),
\end{aligned}
  \label{eq:skyrmlattice}
\end{equation}
for integers $m, n,q$ with $\gcd(m,n,q)=1$, so that the skyrmion lattice vectors are rational multiples of the WC lattice vectors. We label each ansatz candidate by two rational numbers $\{m/q, n/q\}$ when parameterized by $W_+$, and $\{m/q,n/q\}^-$ when parameterized by $W_-$.   As lattices $\{m/q, n/q\}$ and $\{n/q, m/q\}$ are related by a spatial reflection and spin mirror, they yield equal energies, and we need only enumerate $n\le m$. 

The spin configuration is obtained by evaluating Eqs.~\eqref{eq:Wlattice} and~\eqref{eq:stereo} at the sites of the WC. For $q=1$, $\Lambda_s$ is a superlattice of the WC lattice $\Lambda_{WC}$ and each skyrmion cell is itself a magnetic cell of $m^2+mn+n^2$ sites. For $q>1$, the sampled texture is periodic on the lattice of common periods of $\Lambda_{WC}$ and $\Lambda_s$, which we construct from the Hermite normal form of the two bases. The magnetic cell is then larger than the skyrmion cell, containing several inequivalent cores and carrying a charge of the corresponding multiple of $-2$. 

\section{Numerical Methods}
\label{sec:Numerical}

\subsection{Monte Carlo annealing}
\label{subsec:Monte Carlo annealing}
To identify candidate ground states without bias, we perform simulated annealing on the Hamiltonian in Eq.~\eqref{eq:Hparam} at $B_z=0$, using single-spin Metropolis updates on an $L_1\times L_2$ triangular lattice with periodic boundary conditions. The system dimensions $L_1, L_2$ are varied up to $L_1=L_2=40$ to accommodate textures of differing commensurability. The temperature is ramped linearly from $T=0.1 \tilde J$ to zero over the first 95\% of the run and held at $T=0$ for the remainder as a final quench. Runs are initialized from random, FM, AFM, and Tetra configurations, and the lowest final energy is retained. In the intermediate $\varphi$ regime, annealed configurations converge to approximately periodic textures on a triangular superlattice carrying $Q=-2$ per magnetic unit cell. This motivates the variational family of states described in Sec.~\ref{subsec:skyrmion crystal ansatz}, defining the skyrmion crystal ansatz. The magnetic cell of these textures grows as $\varphi$ is reduced toward a critical value $\varphi_c$, and only superlattices commensurate with the system fit on the torus. Together with the slow relaxation and poor convergence of large textures, the dilute cells that dominate the phase diagram near $\varphi_c$ are mostly inaccessible through annealing.

\subsection{Seeded relaxation and phase determination}
\label{seeded_relaxation}

To find the ground state across the $(\varphi, B_z)$ plane, we use a relaxation protocol seeded by the skyrmion crystal ansatz. At each point of a uniform $(\varphi, B_z)$ grid, the ansatz energy of every candidate $\{m/q, n/q\}$ and $\{m/q, n/q\}^-$ up to magnetic cells of 432 sites is minimized over $K$ by Newton's method\cite{NocedalWright2006} on the smallest periodic cell that supports that texture (generated by the Hermite normal form). The Tetra and CTetra states are identical to the state $\{2,0\}^-$ at its optimized $K$, meaning they can also be understood as skyrmion crystals. The FM and the CAFM enter through their closed-form energies, Eqs.~\eqref{eq:E_fm} and~\eqref{eq:E_CAFM}.  Each optimized ansatz is then relaxed from that seed to a local minimum of the Hamiltonian on the same cell to produce a candidate set of states.

Relaxation exploits the fact that Eq.~\eqref{eq:Hparam} is linear in each spin, $H = -\vec S_i\cdot\vec h_i + \text{const}$, with local field
\begin{equation}
\vec h_i = \cos\varphi \sum_{j\in\partial i} \vec S_j \;-\; \sin\varphi \sum_{\langle i,j,k \rangle \in \triangle_i, \triangledown_i} \vec S_j\times\vec S_k \;+\; B_z\,\hat z ,
\label{eq:hlocal}
\end{equation}
where $\partial i$ denotes the six neighbors of $i$ and the second sum runs over the six triangles containing $i$, ordered counterclockwise. The energy is therefore minimized with respect to $\vec S_i$ by aligning it with its field, $\vec S_i= S\,\vec h_i/|\vec h_i|$. We color each cell's periodic nearest-neighbor graph so that no bond, and hence no triangle, contains two sites of the same color. The fields of same-color sites are then independent, so each color class is updated at once. These sweeps lower the energy monotonically and preserve the spin length exactly, and we stop when $\max_i |\hat{\vec S}_i\times\vec h_i| < 10^{-6}$.

The energy of any fixed configuration is linear in the couplings,
\begin{equation}
E = -\cos\varphi\,\mathcal H + \sin\varphi\,\mathcal X - B_z\,\mathcal M ,
\label{eq:Elinear}
\end{equation}
where $\mathcal H$, $\mathcal X$, and $\mathcal M$ are the site-averaged bond, chirality, and magnetization sums. A configuration relaxed at one grid point is therefore a valid variational state at every other point. We pool all relaxed configurations and remove duplicates that share $(\mathcal H, \mathcal X, \mathcal M)$ triples up to numerical precision. Configurations related by a lattice translation or a global spin rotation about $\hat z$ share a triple, and any two configurations with the same triple are degenerate throughout the phase diagram.

The phase at each $(\varphi, B_z)$ is the minimum of Eq.~\eqref{eq:Elinear} over the pool and the closed-form states. Each pooled configuration is stationary at the grid point where it was relaxed, and using it at a nearby point overestimates the relaxed energy only at second order in $\delta \varphi$ and $\delta B_z$.

\begin{figure*}[t]
 \centering
 \includegraphics[width=\textwidth]{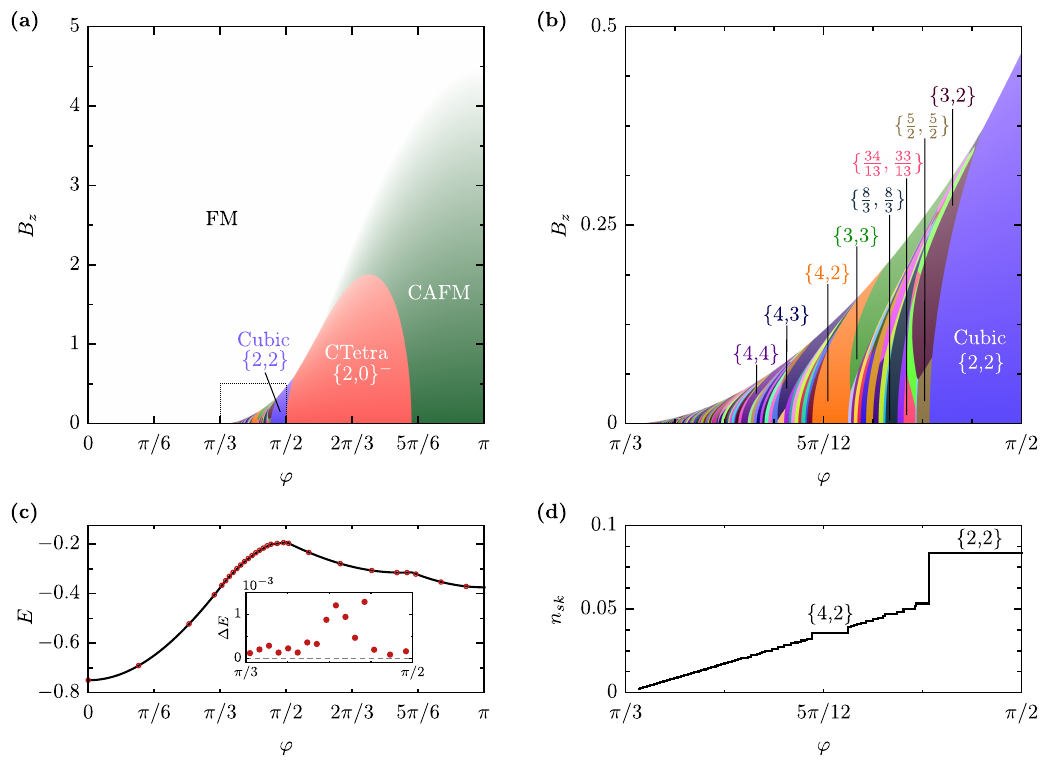}
 \caption{\textbf{Classical phase diagram of the chiral spin Hamiltonian.} \textbf{(a)} Relaxed spin textures as a function of $(\varphi,B_z)$ seeded by the skyrmion crystal ansatz and reference states, with labels as defined in Sec.~\ref{subsec:skyrmion crystal ansatz}. Distinct colors represent different phases while the saturation of each phase represents the net magnetization (full desaturation indicates complete polarization). \textbf{(b)} Enlarged view of the window ($\pi/3<\varphi < \pi/2$) with selected phases labeled. \textbf{(c)} Average ground state energies per site as a function of $\varphi$ at $B_z=0$. The solid line indicates energies achieved by seeded relaxation while dots are energies achieved by Monte Carlo. Outside the window, Monte Carlo agrees to numerical precision. Within the window (inset), Monte Carlo settles on energies slightly above the curve, indicating poor convergence for reasons discussed in Sec. \ref{subsec:Monte Carlo annealing}. \textbf{(d)} Skyrmion density $n_{sk}$ as a function of $\varphi$ at $B_z=0$. Skyrmion density is defined as $n_{sk}=q^2/(m^2 +mn+n^2)$. The density increases linearly from the critical point $\varphi_c=\pi/3$ with plateaus from commensurability. The line stops short of $\varphi_c$ because of the upper limit on the size of cell searched.}
 \label{fig:ansatz_diagram}
\end{figure*}

\begin{figure*}[t]
    \centering
    \includegraphics[width=0.97 \textwidth]{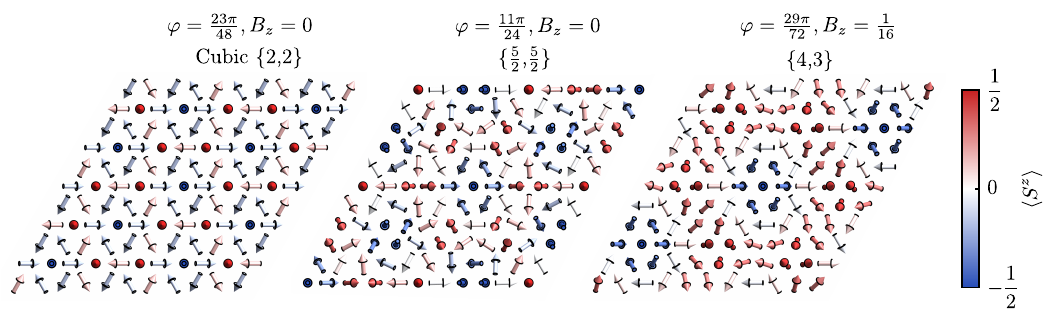}
    \caption{\textbf{Visualization of selected skyrmion crystal states.} 
    States are taken from three $(\varphi, B_z)$ points to highlight the structure of relaxed $\{m/q,n/q\}$ states (as defined in Sec. \ref{subsec:skyrmion crystal ansatz}). Each state consists of a triangular lattice of $Q=-2$ skyrmions with cores pointing down (in blue). For integer states ($q=1$), the skyrmion lattice is commensurate with the crystal lattice so the magnetic unit cell and skyrmion unit cell coincide. For fractional states ($q>1$), the skyrmion superlattice vector is not directly commensurate with the lattice so the magnetic cell contains several inequivalent skyrmion cores.}
    \label{fig:phase_textures.pdf}
\end{figure*}

\section{Ground state phases}
\label{sec:Ground_state_phase}

\subsection{Ground state phase diagram}

Seeded relaxation yields the ground-state phase diagram in the $(\varphi,B_z)$ plane shown in Fig.~\ref{fig:ansatz_diagram}(a). The FM phase occupies $0\le\varphi<\pi/3$ at zero field $B_z$ and the entire range at large field. At large $\varphi$, the CAFM joins the FM continuously at its saturation field. Between the CAFM and $\varphi=\pi/2$ lies the Tetra region, the $\{2,0\}^-$ state in the notation of Sec.~\ref{sec:skyrmion lattice ansatz}, which cants into the CTetra at finite field.
Between $\varphi=\pi/3$ and $\pi/2$ [Fig. \ref{fig:ansatz_diagram}(b)], a cascade of skyrmion crystal states appears. Each is a triangular lattice of $Q=-2$ skyrmions, which we refer to collectively as SkX-2 states. Near $\pi/2$ the cascade begins with a large $\{2,2\}$ region, which corresponds to the lattice SkX-2 identified in Ref.~\cite{Bocquet2026skx2}. We term this the cubic state as, in direct analogy with the tetrahedral state, the eight distinct spin directions in its 12-site magnetic cell point toward the vertices of a cube, with one body diagonal along $\hat z$ (Fig. \ref{fig:phase_textures.pdf}). Below the cubic region, the cascade continues down to the critical point $\varphi_c=\pi/3$ through both integer ($q=1$) and fractional ($q>1$) states.

With increasing field, the boundaries between SkX-2 states bend toward larger $\varphi$. In particular, the cubic region extends past $\varphi=\pi/2$. It is therefore stabilized even with AFM Heisenberg coupling, given a sufficiently strong chiral interaction and a finite field. Larger skyrmion textures are polarized more easily and give way to the FM at lower fields.

Figure \ref{fig:ansatz_diagram}(c) shows the energy per site at $B_z=0$, which varies continuously throughout. The FM energy connects smoothly to the SkX-2 region at $\varphi_c$, and has notable kinks at the first-order transitions between the cubic, Tetra, and AFM regions. Inside the skyrmion crystal window, Monte Carlo annealing lands slightly above the relaxed energies for the reasons discussed in Sec. \ref{subsec:Monte Carlo annealing}.

The skyrmion density $n_{sk}=q^2/(m^2+mn+n^2)$, the number of $Q=-2$ skyrmions per WC lattice site, grows linearly from $\varphi_c$ (Fig. \ref{fig:ansatz_diagram}(d)). It has plateaus at commensurate states such as $\{4,2\}$, where lattice-scale effects pin the skyrmion spacing. Since $n_{sk}\propto (\varphi-\varphi_c)$, the skyrmion lattice constant diverges as $(\varphi-\varphi_c)^{-1/2}$ near the critical point.

Figure \ref{fig:phase_textures.pdf} shows a sample of SkX-2 states. Each is a triangular lattice of cores pointing along $-\hat z$ (blue). Cores are spaced by $\frac m q \vec a_1 + \frac n q \vec a_2$. In integer states, every core is equivalent and the magnetic cell coincides with the skyrmion cell. In fractional states, the magnetic cell is larger and contains several inequivalent cores. As the skyrmion lattice grows, each core approaches the isolated $Q=-2$ skyrmion of Fig. \ref{fig:Q1_Q2_skyrmions}.

\begin{figure*}[t]
 \centering
 \includegraphics[width=.97\textwidth]{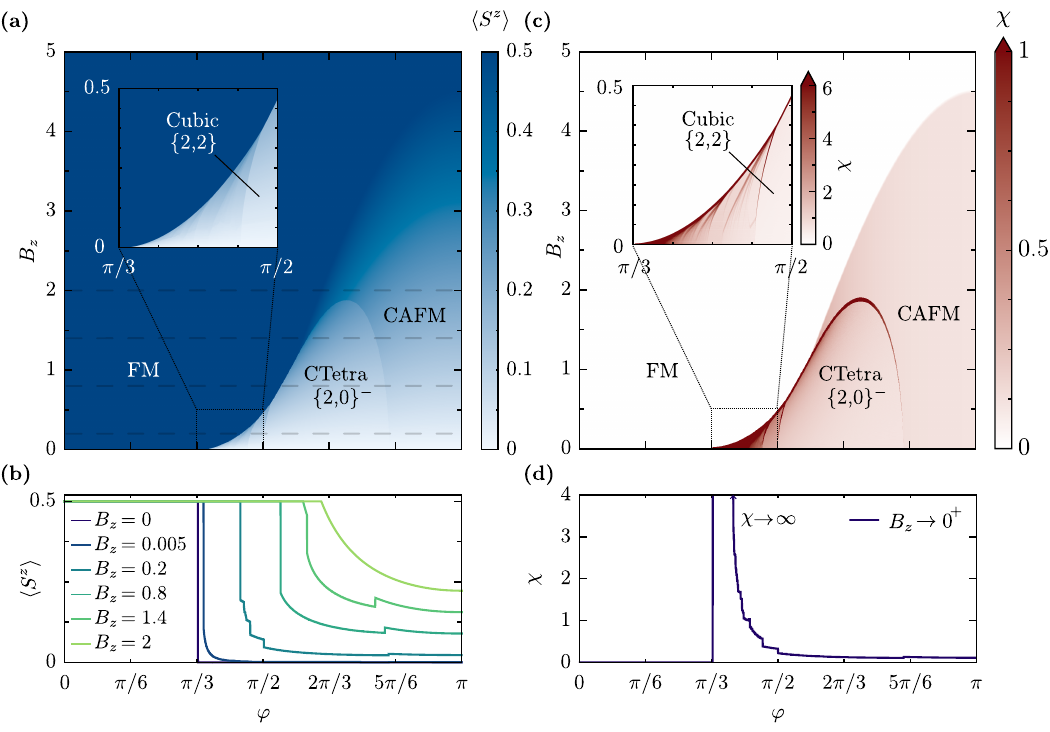}
\caption{\textbf{Magnetization and magnetic susceptibility across the classical phase diagram.} 
\textbf{(a)} Average magnetization $\braket{S^z}$ in the $(\varphi, B_z)$ plane. Dashed horizontal lines mark the cuts shown in (b). \textbf{(b)} $\braket{S^z}$ versus $\varphi$ at indicated applied fields. At $B_z=0$, every phase except the FM has zero net magnetization. \textbf{(c)} Magnetic susceptibility $\chi=\frac{\partial \braket{S^z}}{\partial B_z}$, computed by finite differences in $B_z$ at fixed $\varphi$. Dark lines mark first-order boundaries where the magnetization jumps. These converge to delta functions in the limit of small step size. \textbf{(d)} $\chi$ versus $\varphi$ for $B_z\to 0^+$. The susceptibility increases in steps that follow the commensurate plateaus and diverges at the SkX-2 to FM transition, $\varphi\to \varphi_c^+$.}
\label{fig:mag}
\end{figure*}
\subsection{Magnetization and magnetic susceptibility}

We now examine the magnetic response of the different phases. Figure \ref{fig:mag}(a) shows the average magnetization $\braket{S^z}$ across the $(\varphi,B_z)$ plane. The FM is fully polarized with $\braket{S^z}=1/2$. Every other phase has zero net magnetization at $B_z=0$ and polarizes as the field increases. The CAFM magnetization grows linearly with $\braket{S^z}=B_z/(9|\cos \varphi|)$ from Eq. \eqref{eq:E_CAFM}, and joins the FM continuously at the saturation field $B_{\text{sat}}=\frac 9 2 |\cos\varphi|$. The CAFM-CTetra boundary, meanwhile, is marked by a clear jump in magnetization. Within part of the CTetra region and throughout the SkX-2 window (inset), the magnetization rises with field before jumping discontinuously to full polarization at the FM boundary.

Figure \ref{fig:mag}(b) shows cuts of the magnetization at fixed $B_z$. At $B_z=0$, the magnetization is a step function that is fully polarized in the FM and zero in every other phase. At a small field, $B_z=0.005$, the magnetization curves upward with decreasing $\varphi$ before steeply connecting to the FM. As the field grows, the FM region extends to larger $\varphi$. At $B_z=0.2$, the curve shows a series of small steps as the system passes through first-order transitions between successive skyrmion crystals. The polarization increases overall toward lower $\varphi$. For higher fields, the curves consist of FM, CTetra, and CAFM portions, including a reentrant CAFM-CTetra-CAFM transition seen at $B_z=1.4$. The CTetra to CAFM transition is marked by a discontinuous increase in magnetization. At $B_z=2$, above the CTetra region, the FM gives way continuously to the CAFM.

Figure \ref{fig:mag}(c) shows the susceptibility $\chi=\frac{\partial \braket{S^z}}{\partial B_z}$ over the same plane, computed by finite differences in $B_z$ at fixed $\varphi$. In the CAFM, $\chi=1/(9|\cos\varphi|)$, independent of field, before dropping to zero at saturation. There is no peak in susceptibility at this boundary because the magnetization is continuous. Every other boundary in the diagram involves a jump in magnetization, which appears as a dark line. At a jump $\Delta\braket{S^z}$, the true susceptibility is a delta function. The finite-difference peak has height $\Delta  \braket{S^z}/\delta B_z$, which depends on the step size $\delta B_z$. Therefore, only the locations of these lines are physical, not their height. The susceptibility rises sharply on approach to the critical point at low field (inset). In the limit $B_z\to 0^+$, it diverges as $\varphi \to \varphi_c$ [Fig. \ref{fig:mag}(d)]. 

We emphasize that the phase diagram and magnetic responses described in this section are classical. For $S=1/2$, quantum fluctuations modify them. In the CAFM regime, for example, they lift the classical degeneracy and can stabilize a magnetization plateau. We examine the leading corrections through the magnon spectrum in Sec.~\ref{main:sec-afm}.

\subsection{Symmetries of the textures}
\label{main:sec-symmetry}

One discriminative feature of the cubic and tetrahedral phases is how symmetry constrains their magnetic susceptibility tensors into isotropic forms at zero field. To see this, we first note that at the level of the Hamiltonian, the chiral coupling breaks time reversal but preserves proper global spin rotations. At the level of the magnetic order, and without the existence of spin--orbit coupling, a spin
rotation need not accompany a spatial one, so we classify the different textures by spin-space operations $[U\Vert\{A|\bm t\}]$, with
$A$ acting on the lattice and $U$ on the spins~\cite{Etxebarria2025}. Such an operation is a symmetry of the Hamiltonian only if
$\det A\,\det U=+1$, because a lattice reflection reverses the orientation of every triangle and an improper spin operation
reverses the triple product. Table~\ref{tab:horizontal-symmetries} lists the spatial and proper-spin point groups of the representative textures and Supplementary Fig. \ref{fig:horizontal-symmetry-atlas-B0} shows them in the zero field limit. Their spin parts constrain the static susceptibility through $\boldsymbol\chi=U\boldsymbol\chi
U^{\mathsf T}$ \cite{Etxebarria2025}: a threefold axis ($C_3$, $D_3$) or $\mathit{SO}(2)$ makes it axial, while the tetrahedral group $T$ of the zero-field cubic
and tetrahedral states makes it isotropic (see Sec. \ref{sec:symmetry} for more details).

A stronger constraint comes from the global spin rotational symmetry. Rotating all spins and the field together leaves the
Hamiltonian invariant, so the minimized energy depends only on $|\bm B|$, and given that the magnetization is parallel to the field we find that
\begin{equation}
 \boldsymbol\chi=\operatorname{diag}\!\left(\frac{M_z}{B_z},\frac{M_z}{B_z},\frac{dM_z}{dB_z}\right),\qquad B_z>0 .
 \label{main:eq-chi}
\end{equation}
regardless of the symmetries of the stationary orders (see Supplementary Sec.~\ref{sec:symmetry}).

\begin{table}[tb]
 \centering
 \footnotesize\setlength{\tabcolsep}{3pt}\renewcommand{\arraystretch}{1.25}
 \begin{tabular}{lccccc}
 \hline
 Texture & $N$ & $G_r$ & $G_s^+$ & $\boldsymbol\chi$ & Pure $\mathcal I$\\
 \hline
 FM & 1 & $\bm C_{6v}$ & $\bm{SO(2)}$ & ax & yes\\
 120-AFM umbrella & 3 & $\bm C_{6v}\to\bm C_{3v}$ & $\bm D_3\to\bm C_3$ & ax & no\\
 Cubic $\{2,2\}$ & 12 & $\bm C_{6v}$ & $\bm T\to\bm C_3$ & iso $\to$ ax & yes\\
 Tetrahedral & 4 & $\bm C_{6v}$ & $\bm T\to\bm C_3$ & iso $\to$ ax & yes\\
 $\{3,2\}$ & 19 & $\bm C_3\to\bm C_6$ & $\bm C_3$ & ax & yes\\
 $\{3,3\}$ & 27 & $\bm C_{3v}\to\bm C_{6v}$ & $\bm C_3$ & ax & yes\\
 \hline
 \end{tabular}
 \caption{\textbf{Point groups of six spin textures:} spatial projection $G_r$, proper spin projection $G_s^+$,
 point-group constraint on $\boldsymbol\chi$ (ax $=\chi_{\rm ax}$, iso $=\chi_{\rm iso}$) and pure spatial inversion
 $\mathcal I$ at $B_z>0$. An arrow gives the change from $B_z=0$ to $B_z>0$; a single entry holds for both. The susceptibility tensor forms are defined in
 Eqs.~\eqref{eq:horizontal-axial-form} and
 \eqref{eq:horizontal-isotropic-form}. $N$ is the number of spins in the magnetic unit cell. The cone represents one member of the classically degenerate
 three-sublattice manifold. }
 \label{tab:horizontal-symmetries}
\end{table}

\section{Low-Energy Excitations}
\label{main:sec-excitations}

\begin{figure*}[t]
    \centering
    \includegraphics[width=0.9\textwidth]{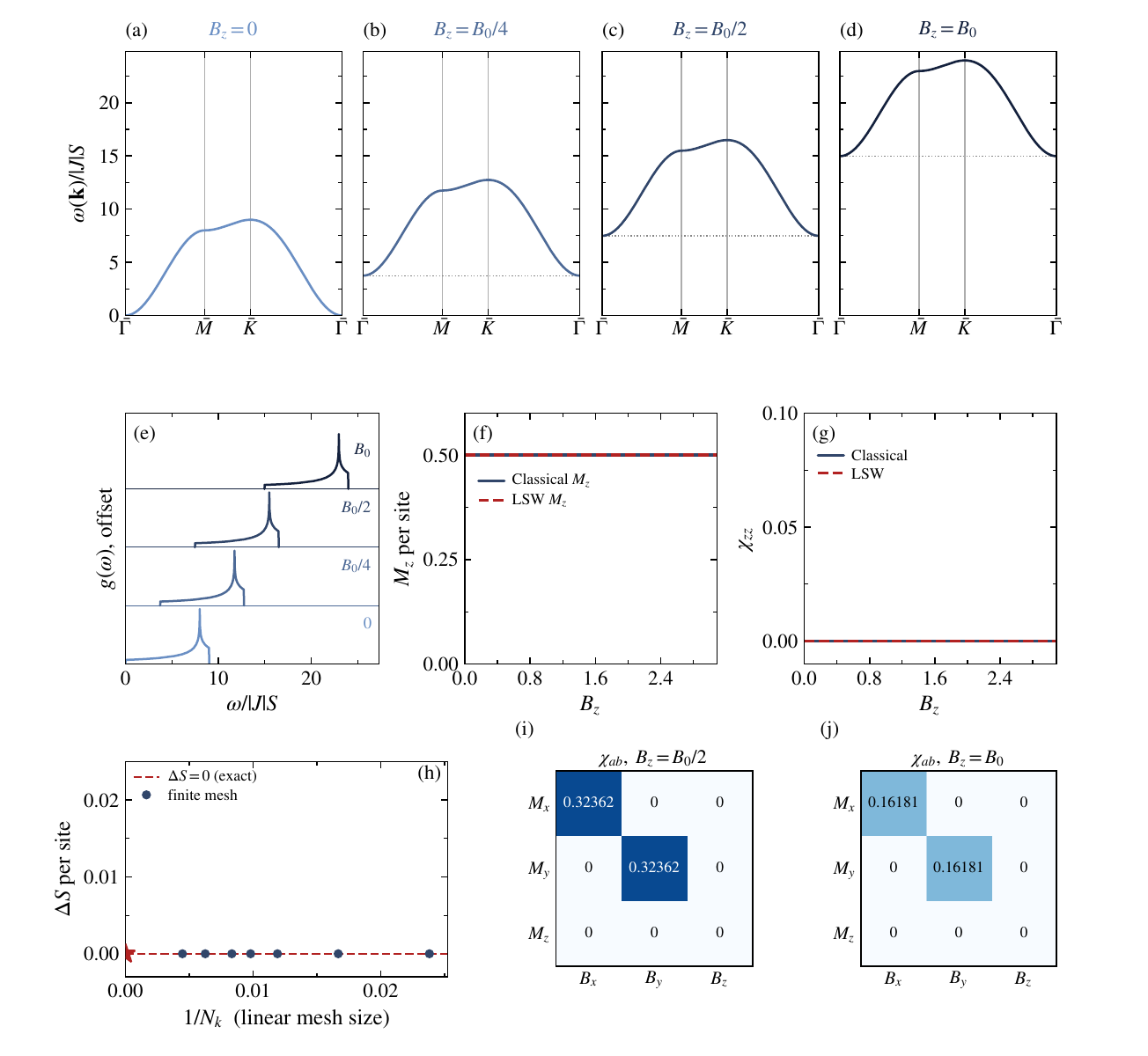}
    \caption{\textbf{Magnons and magnetic response of the polarized ferromagnetic
 state at $\varphi=0.8$} with a reference field $B_0=3.0$.
 (a)--(d) The single magnon band at $B_z=0,B_0/4,B_0/2,B_0$, with darker
 blue indicating a larger field. The dotted lines mark the Larmor
 energy $\omega=B_z$; energies are in units of $t=|J|S=0.348$.
 (e) Corresponding densities of states, vertically offset.
 (f) Classical and zero-temperature LSW magnetizations per site.
 (g) Their vanishing longitudinal susceptibility.
 (h) Calculated zero spin reduction on meshes with increasing sizes. (i),(j) Susceptibility tensors at $B_0/2$ and $B_0$, equal to
 $\operatorname{diag}(S/B_z,S/B_z,0)$.}
    \label{fig:ferromagnetic-summary}
\end{figure*}

In this section we discuss the magnon excitations associated with the various magnetic phases. Crucially, as we discuss below, the magnon bands are key for understanding both the partitioning of the classically degenerate AFM region of the phase diagram (through breaking the classical degeneracy via magnon zero-point energies) and for the appearance of a one-third magnetization plateau that can be directly measured in experiment. We also show how different phases can be discriminated experimentally by the number of magnon modes at the Brillouin zone center (as we summarize in Table \ref{main:tab-phases}), which is measurable through experiments such as Raman spectroscopy \cite{Raman.1.Cenker2021,Raman.2.Lujan2022,Raman.3.Luo2023,Raman.4.Mai2021} and tunneling spectroscopy \cite{Tunneling.1.Ganguli_2023,Tunneling.2.Klein_2018}. Such experiments can directly probe the number of $\Gamma$-magnons and therefore discriminate the large skyrmion crystals due to their enlarged magnetic unit cells and corresponding large number of magnon modes. Finally, we utilize the calculated magnon spectra to calculate thermodynamic properties such as specific heat and entropy, which provide an indication of which phases are stabilized over others by a small nonzero temperature \cite{Rozen2021Pomeranchuk, saito2021isospin, holleis2025fluctuating}. 

To calculate the magnon band structure of a chosen magnetic order, we use the canonical Holstein--Primakoff
transformation in the local frame $(\bm e^{(1)}_i,\bm e^{(2)}_i,\bm n_i)$ to expand about a classical texture $\{\bm n_i\}$,
\begin{equation}
  \bm S_i=\bigl(S-a^{\dagger}_i a^{\phantom{\dagger}}_i\bigr)\bm n_i
  +\sqrt{\tfrac{S}{2}}\;\bm\xi_i+\mathcal O\!\left(S^{-1/2}\right),
  \label{eq:hp}
\end{equation}
where $\bm\xi_i=\bm u^{\phantom{*}}_i a^{\phantom{\dagger}}_i
+\bm u^{*}_i a^{\dagger}_i$ and
$\bm u_i=\bm e^{(1)}_i+i\,\bm e^{(2)}_i$, so that
$\bm u_i\!\cdot\!\bm u_i^{\phantom{*}}=0$, $\bm u_i\!\cdot\!\bm u^{*}_i=2$ and
$\bm u_i\times\bm u^{*}_i=-2i\,\bm n_i$. Keeping the terms quadratic in the
bosons and Fourier transforming within the magnetic cell gives, for each $\bm k$
of the reduced Brillouin zone, a $2N\times2N$ problem in the Nambu spinor
$\psi_{\bm k}=\bigl(a_{1\bm k}\dots a_{N\bm k},\,
a^{\dagger}_{1,-\bm k}\dots a^{\dagger}_{N,-\bm k}\bigr)^{\!\top}$,
\begin{equation}
  H_2=\frac12\sum_{\bm k}\psi^{\dagger}_{\bm k}\,
      \mathcal M(\bm k)\,\psi^{\phantom{\dagger}}_{\bm k}+\mathrm{const},
  \label{eq:H2}
\end{equation}
with the block structure
\begin{equation}
  \mathcal M(\bm k)=\begin{pmatrix}
    A(\bm k) & B(\bm k)\\[2pt]
    B^{\dagger}(\bm k) & A^{\top}(-\bm k)
  \end{pmatrix}
  \label{eq:bdg}
\end{equation}
where the magnon Hamiltonian satisfies $\mathcal M\succ0$, i.e. a positive definiteness condition for stable magnetic textures. The magnon energies are the positive eigenvalues of $g\mathcal M$, and the diagonalizing matrix $T$ is paraunitary,
$T^{\dagger}gT=g$, so that the Bogoliubov transformation $b=T^{-1}a$ preserves the bosonic algebra.

We apply this construction to a representative point of every phase. The magnon bands and the magnetic response of the FM, CAFM, tetrahedral and cubic phases are shown in Figs.~\ref{fig:ferromagnetic-summary},
\ref{fig:afm120-summary}, \ref{fig:tetrahedral-summary} and \ref{fig:cubic-summary}, and the spectra of the skyrmion
crystals in Fig.~\ref{fig:p41-harmonics}. More details are provided in the Supplemental Material,
Secs.~\ref{sec:ferromagnetic-magnons}--\ref{sec:phase41-unrestricted}.

\begin{table}[tb]
 \centering
 \footnotesize\setlength{\tabcolsep}{6pt}\renewcommand{\arraystretch}{1.2}
 \begin{tabular}{lcccc}
 \hline
 Phase & $N$ & \makecell{gapless\\$B_z=0$} & \makecell{gapless\\$B_z>0$} & \makecell{$\Delta S$\\$B_z=0$} \\
 \hline
 FM & 1 & 1 quadratic & none & $0$ \\
 $120^\circ$ & 3 & 3 linear & \makecell{1 linear (Y, V)\\none (UUD)} & $0.261$ \\
 Tetra & 4 & 3 linear & 1 linear & \makecell{$0.210$ -- $0.302$} \\
 Cubic & 12 & 3 linear & 1 linear & \makecell{$0.122$ -- $0.152$} \\
 SkX & \makecell{28 -- 1021} & 3 linear & \makecell{1 linear} & \makecell{$0.009$ -- $0.120$} \\
 \hline
 \end{tabular}
 \caption{\textbf{Gapless magnon modes and magnetic moment reduction by the magnon excitations.} $N$ is the number
 of sites of the magnetic cell and $\Delta S$ the zero-point reduction of the ordered moment, averaged over the magnetic cell. $\Delta S$
 is given as its range over the zero-field extent of each phase: FM $0\le\varphi<\pi/3$, skyrmion crystals
 $1.10\le\varphi\le1.44$, cubic $1.448<\varphi<\pi/2$, tetrahedral $\pi/2<\varphi<2.566$ and $120^\circ$-AFM
 $2.566<\varphi\le\pi$. In the skyrmion, cubic and tetrahedral phases $\Delta S$ increases overall with $\varphi$, and it decreases toward the
 FM boundary. The ordered sublattice moment
 $S-\Delta S$ is usually measurable using experiments such as nuclear magnetic resonance \cite{NMR1.PhysRevB.15.4348, NMR2.PhysRevB.8.285,NMR3.Jaccarino1959,ENS3.AND.NMR.Kobler2001}.
 For the $120^\circ$ state $J_\chi$ drops out at harmonic order, so
 $\Delta S$ does not depend on $\varphi$ and equals the linear spin-wave value of the triangular Heisenberg antiferromagnet,
 $\Delta S=0.261$~\cite{Jolicoeur1989,Chernyshev2009}. The next order in $1/S$ changes it only slightly~\cite{Chubukov1994largeS,Chernyshev2009},
 while DMRG gives $S-\Delta S=0.205(15)$ at $S=\tfrac12$~\cite{White2007neel}. Quantum corrections to the
 sublattice moments of the tetrahedral state were studied in the multiple-spin-exchange model on the triangular lattice~\cite{Taira2019tetra}.}
 \label{main:tab-phases}
\end{table}

\subsection{Ferromagnet}
\label{main:sec-fm}
In the polarized state the chiral term vanishes at harmonic order, and the single magnon band is that of a nearest-neighbor
ferromagnet,
\begin{equation}
 \omega_{\bm k}=B_z+2t\big[3-\cos(\bm k\cdot\bm a_1)-\cos(\bm k\cdot\bm a_2)-\cos(\bm k\cdot\bm d_3)\big],
 \label{main:eq-fm}
\end{equation}
with $t=|J|S$ and $\bm d_3=\bm a_2-\bm a_1$. Figure~\ref{fig:ferromagnetic-summary}(a)--(d) shows this band at four fields:
the field shifts it rigidly, so the gap at $\bar\Gamma$ is exactly the Larmor energy $B_z$ and the bandwidth $9t$ does not
depend on the field. At zero field the band has a single quadratic Goldstone mode, $\omega\simeq\tfrac32t\,|\bm k|^2$, and
the density of states has a step at the band bottom [Fig.~\ref{fig:ferromagnetic-summary}(e)]. Given that there are no anomalous terms in the magnon Hamiltonian,
the zero-point reduction of the moment vanishes [Fig.~\ref{fig:ferromagnetic-summary}(h)] and the classical and linear spin-wave (LSW)-corrected magnetizations coincide, $M_z=S$ for $B_z>0$ (see Fig.~\ref{fig:ferromagnetic-summary}(f)).

\begin{figure*}
 \centering
 \includegraphics[width=.97\textwidth]{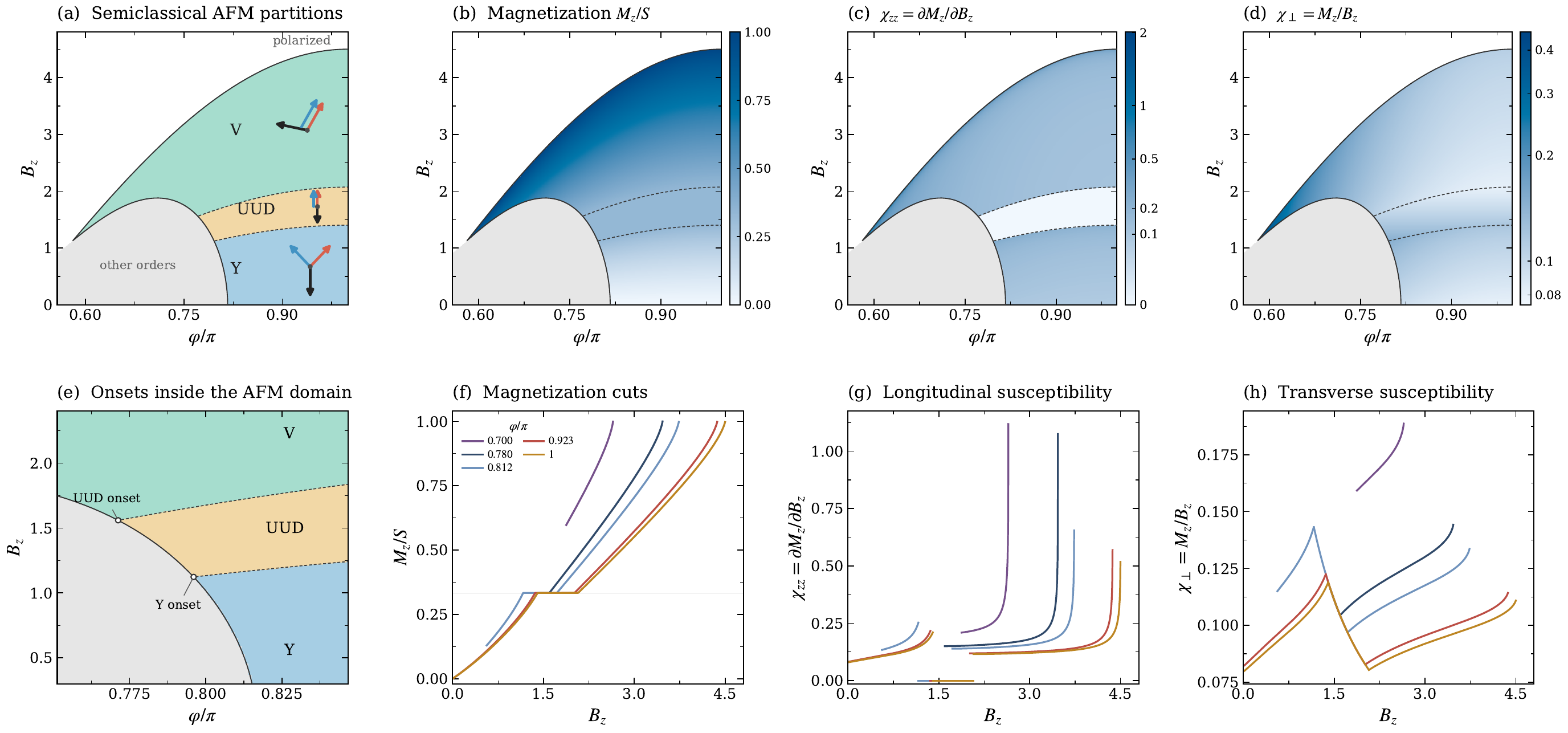}
 \caption{\textbf{Quantum order by disorder in the $120^\circ$ AFM region.}
 (a) Semiclassical partition of the $120^\circ$ AFM phase using the magnetization-cut
 construction \cite{afmQOBDColetta2016} (see also Supplementary Subsection \ref{sec:afm-qobd}) inside the classical
 canted-AFM domain bounded by the
 saturation line $B_z=\tfrac92|\cos\varphi|$.
 (b) Semiclassical magnetization $M_z/S$,
 (c) associated longitudinal susceptibility, i.e. susceptibility measured along the direction of the already existing field, $\chi_{zz}=\partial M_z/\partial B_z$ and
 (d) transverse susceptibility $\chi_\perp= \frac{\partial M_x}{\partial B_x}=\frac{\partial M_y}{\partial B_y}=\frac{M_z}{B_z}$ (see Supplementary Sec.~\ref{sec:symmetry} for the symmetry-based origin of this equality) over the same domain. (e) Onset of the UUD/V and Y/UUD
 phases in the AFM domain at $\varphi=2.423$ and $2.501$, respectively. (f)--(h) field cuts of $M_z/S$, $\chi_{zz}$ and $\chi_\perp$ at the
 indicated $\varphi$ values. }
 \label{fig:afm-OBD}
\end{figure*}

\subsection{$120^\circ$ antiferromagnet and quantum order by disorder}
\label{main:sec-afm}

In the CAFM region the classical ground state is a continuous family of three-sublattice states that have the same energy without being
related by any symmetry of the Hamiltonian. Quantum fluctuations, here the zero-point motion of the magnons \cite{afmQOBDRau2018}, lift this
accidental degeneracy and as we discuss below in detail split the field range into three ordered phases: the coplanar Y and V states and, between them, the
collinear up-up-down (UUD) state. For the triangular Heisenberg antiferromagnet, which is our $\varphi=\pi$ ($J_\chi=0$), this
selection is well established theoretically: quantum fluctuations select the Y and V states and widen the single UUD point into a
plateau of finite width at $M_z=S/3$~\cite{afmQOBDChubukov1991,Alicea2009plateau,afmQOBDColetta2016}. Experimentally, the
one-third plateau has been observed in the anisotropic triangular antiferromagnet Cs$_2$CuBr$_4$~\cite{Ono2003Cs2CuBr4} and in the
nearly ideal $S=1/2$ triangular antiferromagnet Ba$_3$CoSb$_2$O$_9$~\cite{Shirata2012BCSO,Susuki2013BCSO}. Here we
extend these $\varphi=\pi$ results to the whole CAFM region of our phase diagram. \\

Since every bond is shared between two triangles that traverse the bond in opposite directions, for every three sublattice ground state the chiral term contribution to each bond from one triangle cancels that of the traversing one, both for the classical energy as well as up to the quadratic order of the spin-wave expansion
(see Supplementary Subsection ~\ref{sec:bdg-chi} for more details). At harmonic order the problem is therefore a triangular Heisenberg
antiferromagnet, and $J_\chi$ enters only through the three-magnon vertex which we neglect in our analysis. In particular the energy depends on the three
sublattice spins only through their sum $\bm N=\bm n_A+\bm n_B+\bm n_C$,
\begin{equation}
 E=\frac{JS^2}{2}\left(|\bm N|^2-3\right)-\frac S3\,\bm B\cdot\bm N ,
 \label{main:eq-E3}
\end{equation}
so every state with $\bm N=3b\,\hat{\bm z}$, $b=B_z/B_c$ where $B_c=\tfrac92|\cos\varphi|$, is a classical
ground state. This gives rise to a second zero mode at $\bar\Gamma$, $\omega(\bar\Gamma)=\{0,0,B_z\}$, in
addition to the Goldstone mode of rotations about $\hat{\bm z}$. This degenerate family contains the non-coplanar umbrella,
the coplanar Y and V states and the collinear up-up-down (UUD) state whose visualization and Cartesian components of their sublattices
are presented in Supplementary Fig. \ref{fig:afm120-summary} and Supplementary Table~\ref{tab:afm-states}.

\begin{figure*}[t]
    \centering
    \includegraphics[width=0.85\textwidth]{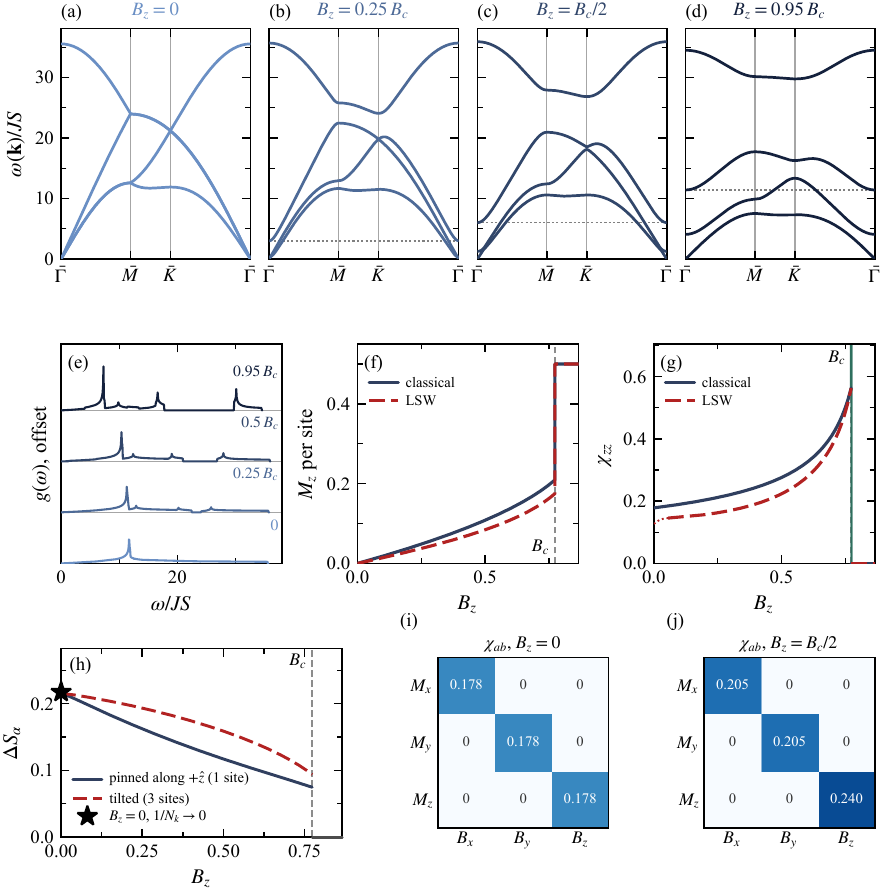}
    \caption{\textbf{Magnons and magnetic response of the tetrahedral phase at $\varphi=1.70$.}
 (a)--(d) Magnon dispersions at $B_z=0,B_c/4,B_c/2,0.95B_c$,
 with darker blue indicating a larger field. The dotted horizontal lines
 mark the Larmor energy $\omega=B_z$.
 (e) Corresponding densities of states with vertical offsets. 
 (f) Classical and LSW magnetizations per site, joined to $M_z=S$ at the transition point into FM at $B_c=0.773$.
 (g) Their magnetic susceptibility.
 (h) Zero-point spin reduction $\Delta S_\alpha$ of the sublattice pinned
 along $+\hat{\bm z}$ and of the three tilted ones, on a $64\times64$ mesh;
 above $B_c$ the polarized state has $\Delta S=0$. At $B_z=0$ the four
 sublattices are equivalent, and the star is their value extrapolated
 linearly ($N_k=33$--$160$ is the linear
 mesh size we adopted), $\Delta S=0.217$.
 (i),(j) magnetic susceptibility tensors at zero field and $B_c/2$.}
    \label{fig:tetrahedral-summary}
\end{figure*}

The zero-point energy of the magnons lifts this degeneracy (see Fig. \ref{fig:afm-OBD} and Supplementary Fig.~\ref{fig:qobd-selection}(a),(b)): as the field increases, the selected state is the $120^\circ$ state at $B_z=0$, the Y state for
$0<b<b_L$, the UUD state on a magnetization plateau $M_z=S/3$ for $b_L<b<b_U$, and then the V state up to saturation.

Supplementary Fig. \ref{fig:afm120-summary} shows the magnon spectra of the selected states through the field. At $B_z=0$ the three branches
of the $120^\circ$ state all end in linear Goldstone modes at $\bar\Gamma$ 
(Supplementary Fig.~\ref{fig:afm120-summary}(a)). In the Y and V states (panels (b), (d), (e)) one zero mode at $\bar\Gamma$ is the linear
Goldstone mode of rotations about $\hat{\bm z}$, the second is the accidental mode, and the third branch starts at the
Larmor energy $B_z$. The accidental mode is gapless and disperses quadratically at harmonic order. It is worth noting that the accidental zero mode is not protected by symmetry, and magnon interactions give it a pseudo-Goldstone gap at order $1/S$, set by the
curvature of the same zero-point energy that selects the state~\cite{afmQOBDRau2018,afmQOBDZhitomirsky2012,afmQOBDSavary2012};
such an order-by-disorder gap has been observed for example in Er$_2$Ti$_2$O$_7$~\cite{afmQOBDRoss2014}.
The UUD state is collinear, so its spectrum on the plateau is fully gapped (panel (c)), with zone-center gaps
\begin{equation}
 \Delta_-=B_z-b_LB_c,\qquad \Delta_+=b_UB_c-B_z ,
 \label{main:eq-uud-gaps}
\end{equation}
which close at the two plateau edges, where UUD turns into Y or V.

\subsection{Tetrahedral and Cubic phases}
\label{main:sec-tet}
The tetrahedral state has the scalar chirality of the same sign on up and down triangles. Unlike in the three-sublattice states, the chiral coupling therefore survives at harmonic order and
modifies hopping and pairing differently. At zero field the texture breaks all three spin rotations with no net moment and
has three linear Goldstone modes (Fig.~\ref{fig:tetrahedral-summary}(a)). The top of the band is an optical mode at
$\omega(\bar\Gamma)=16J_\chi S^2/\sqrt3$, set by the chiral coupling. In a field (panels (b)--(d)), one linear Goldstone mode survives, the Larmor mode
appears at $B_z$, and a further soft mode acquires a gap that grows with
the field.

\begin{figure*}[t]
    \centering
    \includegraphics[width=0.85\textwidth]{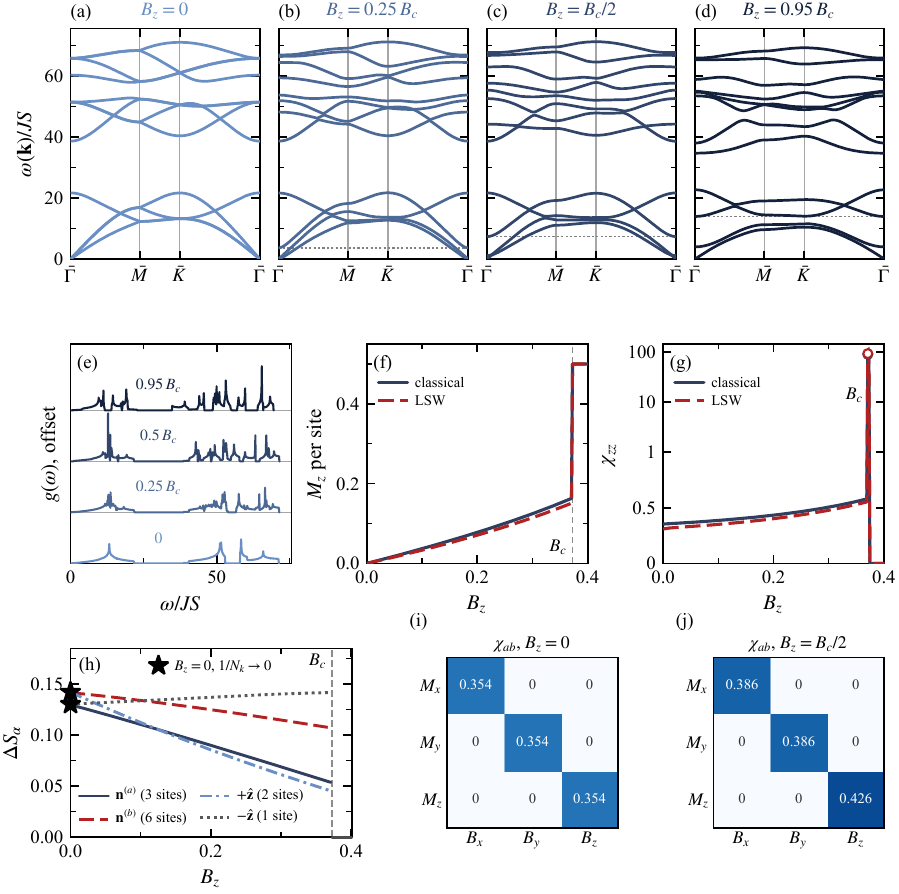}
    \caption{\textbf{Magnon excitations and magnetic response of the cubic phase at $\varphi=1.52$.}
 (a)--(d) The twelve magnon branches along
 $\bar\Gamma$--$\bar M$--$\bar K$--$\bar\Gamma$ at $B_z=0$,
 $B_c/4$, $B_c/2$, and $0.95B_c$, respectively; dotted lines mark the $\omega=B_z$ gapped mode.
 Energies are in units of $|J|S=0.025$.
 (e) Densities of states at the same four fields, normalized to one mode per
 lattice site and offset vertically.
 (f) Classical and LSW magnetizations per site.
 (g) The corresponding susceptibilities. 
 (h) Zero-point spin reduction $\Delta S_\alpha$ of the four inequivalent sublattices of Eq.~\eqref{eq:cube-basis}, with their number of sites in the cell, on a $64\times64$ mesh; above $B_c$ the polarized state has
 $\Delta S=0$. At $B_z=0$ they form two classes, the directions that appear once ($\bm n^{(a)}_j$, $-\hat{\bm z}$) and twice ($\bm n^{(b)}_j$, $+\hat{\bm z}$). The stars are their values extrapolated linearly in ($N_k=21$--$120$ was adopted), $\Delta S=0.130$ and $0.142$, with cell average $0.138$.
 (i,j) Magnetic susceptibility tensors at zero field and at
 $B_z=B_c/2=0.186$, respectively.
 The reference field $B_c=0.373$ is the cubic--FM transition.}
    \label{fig:cubic-summary}
\end{figure*}

The cubic state has twelve sites and eight spin directions. Its twelve magnon branches
are shown in Fig.~\ref{fig:cubic-summary}(a)--(d). At zero field they end in three linear Goldstone modes, and an interband
gap to the higher branches (panel (e)). In a field, the cubic state behaves like the tetrahedral one, with one linear Goldstone mode, the Larmor
mode and a soft mode whose gap increases with the field.

\subsection{Skyrmion crystals}
\label{main:sec-skx}
\begin{figure*}[t]
 \centering
 \includegraphics[width=1\textwidth]{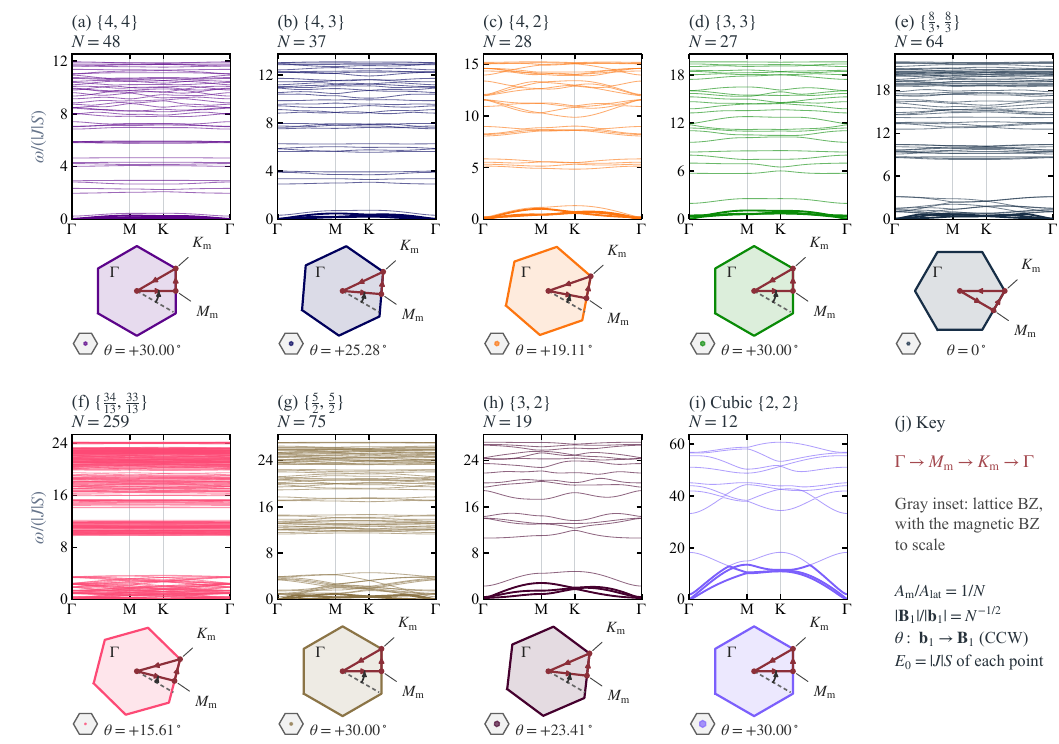}
 \caption{\textbf{Magnon spectra and reciprocal geometry of the relaxed phases at the representative points of Table~\ref{tab:p41-points}}.
 Each of (a)--(i) pairs the spectrum along $\bar\Gamma$--$\bar M$--$\bar K$--$\bar\Gamma$ of its own magnetic Brillouin zone. The lowest three branches of each phase are emphasized. The insets compare the
 magnetic zone with the structural zone, at area ratio $1/N$. The signed angle is measured counterclockwise from the structural reciprocal vector $\bm b_1$
 to the magnetic reciprocal vector $\bm B_1$. Panel (j) summarizes the conventions.}
 \label{fig:p41-harmonics}
\end{figure*}

For a skyrmion state $\{m/q,n/q\}$ the common period of the skyrmion and atomic lattices
fixes a magnetic cell of $N$ sites carrying a charge $Q=-2$ per skyrmion cell. We computed the harmonic spectra of these crystals at one representative point inside each region (Table~\ref{tab:p41-points}). Figure~\ref{fig:p41-harmonics} shows the resulting spectra in the magnetic Brillouin zone of each crystal. A few low,
dispersive branches lie below many narrow higher bands. In a field, every crystal keeps one linear Goldstone mode, from free $\hat{\bm z}$-rotations. 

\subsection{Magnon thermodynamics}
\label{main:sec-entropy} 

Another discriminative feature of the skyrmion crystal window is the large spin entropy (and consequently magnon heat capacity) of these textures stemming from the large number of available magnon modes due to the enlarged size of the magnetic unit cell. As we discuss briefly in this subsection and in more detail in Supplementary Section \ref{sec:spin-entropy}, this leads to the favoring of these crystals at finite temperatures over the other smaller phases (e.g. cubic, Tetra).

At temperatures $T\ll\tilde J$ the only accessible spin configurations are small deviations from the ordered texture, so the
spin entropy is that of a gas of magnons. The harmonic Hamiltonian is a set of independent oscillators (i.e. magnon normal modes), and the magnon entropy reads
\begin{equation}
 \frac{S}{N}=\int_0^\infty d\omega\,g(\omega)\,s(\omega/T),\qquad
 s(x)=\frac{x}{e^{x}-1}-\ln\!\big(1-e^{-x}\big),
 \label{main:eq-S}
\end{equation}
where $g(\omega)$ is the magnon density of states per site ($k_B=1$). A mode contributes of order one when $\omega\lesssim T$ and
is frozen otherwise, so $S/N$, and similarly the magnon specific heat, $C=T\,\partial S/\partial T$,
roughly counts the magnon modes per site below $T$.

Supplementary Fig. \ref{fig:se-thermo} maps the entropy and the specific heat over the phase diagram at $T=0.01$ and $T=0.001$. The
skyrmion crystals stand out by around one to two orders of magnitude above the other phases since their large magnetic cells fold many low branches into the small magnetic zone. The gapped polarized ferromagnet and UUD
plateau have exponentially small $S$ and $C$. Temperature blurs the phase boundaries in these maps, because all modes with $\omega\lesssim T$
contribute about equally and differences between spectra below $T$ are washed out. In the skyrmion window, the many soft branches
below $T=0.01$ make neighboring phases look alike, whereas at $T=0.001$ only the Goldstone and the softest collective modes
remain, and the individual phases stand out
(Sec.~\ref{sec:spin-entropy}).

\section{Comments on Wigner crystallization in multilayer graphene}
\label{sec:Wigner_section}

In the preceding sections we took the Hamiltonian of Eq.~(\ref{eq:Hparam}) to be given, and we calculated the phase diagram in terms of the parameters $\varphi = -\arctan (J_\chi/J)$ and $B_z$. In this section we comment on the implications of our results for experiments on WCs, with a particular focus on multilayer graphene.

The spin Hamiltonian in the WC is determined by the exchange constants $J_N$ for $N$-electron ring exchange processes and by the Berry phase $\gamma$ associated with each process. The constants $J_N$ can be calculated using the semiclassical instanton method, which involves finding the classical action $S_N$ along the least-action path that exchanges the positions of the electrons.  This calculation is controlled by the dimensionless interaction parameter $r_s = 1/\sqrt{\pi n a_B^2}$, where $n$ is the electron density and $a_B = \hbar^2 \epsilon/me^2$ is the effective Bohr radius, in Gaussian units (with $\epsilon$ the dielectric constant and $m$ the effective mass). The action $S_N$ is proportional to $\hbar \sqrt{r_s}$, so that the semiclassical limit corresponds to $r_s \gg 1$. The result is given by \cite{Kim2022interstitial}
\begin{equation}
    J_N = \frac{A_N}{r_s^{3/2}} \frac{e^2}{\epsilon a_B} \left( \frac{b_N \sqrt{r_s}}{2 \pi} \right)^{1/2} \exp(-b_N \sqrt{r_s}),
    \label{eq: exchangeJN}
\end{equation}
where $A_N$ is a numerical constant of order unity and $b_N$ is another numerical constant that describes the path of least action. Crucially, $b_3 < b_2$, so that FM exchange driven by the $J_3$ process dominates at asymptotically large $r_s$. Ref.~\onlinecite{Kim2022interstitial} estimates $\Delta b \equiv b_2 - b_3 = 0.118$. 

\begin{figure}
    \centering
    \includegraphics[width=\linewidth]{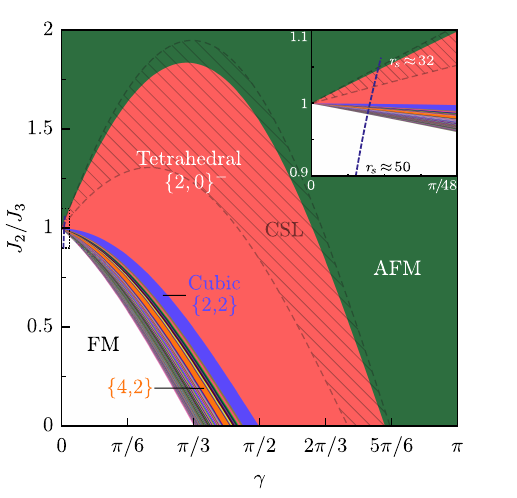}
    \caption{
     \textbf{Zero-field phase diagram of the chiral Wigner crystal as a function of Berry phase $\gamma$ and relative exchange interaction $J_2/J_3$}. The inset shows an enlarged view of the dotted region near the multicritical point $(\gamma, J_2/J_3)=(0,1)$, from which a fan of SkX-2 states separates the FM from the AFM. The dashed line indicates a path through the phase diagram associated with varying the density from $r_s \approx 32$ to $r_s \approx 50$ while keeping the value of the Berry curvature constant with $\gamma=1/r_s$. The shaded area indicates regions of chiral spin liquid (CSL), according to the calculations of Ref.~\onlinecite{KunYang_PhysRevB.96.075116}.}
    \label{fig:J2J3}
\end{figure}

If we take the description of Eqs.~(\ref{eq:Hspinchiral}) and (\ref{eq:Hparam}), in which all but 2- and 3-electron exchange processes are ignored, then the AFM to FM transition in the conventional WC occurs when $J_2 = J_3$, at which point the magnitude $J$ of the Heisenberg term changes sign. Figure \ref{fig:J2J3} shows our phase diagram in the space of $J_2/J_3$ and the Berry phase $\gamma$ associated with three-particle ring exchange for the case $B_z = 0$. Note that all phases meet at $J_2/J_3 = 1$ and $\gamma = 0$, which is where both $J$ and $J_\chi$ vanish.

Using the description of Eq.~(\ref{eq: exchangeJN}) would suggest that the prefactor $A_2 > A_3$, so that $J_2 - J_3$ changes sign at a critical value of $r_s$. If we take at face value the numerical results from Quantum Monte Carlo, which suggest an AFM to FM transition at $r_s \approx 38$ \cite{drummond2009phase, azadi2024quantum} in the conventional WC, we get an approximate formula $J_2/J_3 \approx 2.07 \exp(-0.118 \sqrt{r_s})$. (Older work using path integral Monte Carlo suggests a much larger critical $r_s \approx 175$ for the AFM to FM transition \cite{bernu2001exchange}, which would give $J_2/J_3 \approx 4.7 \exp(-0.118 \sqrt{r_s})$.) Since the interaction parameter $r_s \propto 1/\sqrt{n}$, this expression for $J_2/J_3$ implies that the magnitude and sign of the nearest-neighbor exchange can be controlled by the electron density, with larger $r_s$ (smaller density) corresponding to smaller $J_2/J_3$.  

The Berry curvature $\gamma$ is determined by the Berry flux enclosed by reciprocal-space tunneling paths, as discussed in Ref.~\onlinecite{SandeepPRL}. If one imagines a uniform Berry curvature $\Omega$ In the large-$r_s$ limit, then $\gamma \propto \Omega/(a_B^2 r_s)$. For a gapped Dirac Hamiltonian (e.g., monolayer graphene aligned with hexagonal boron nitride), $\Omega$ and $a_B^2$ are comparable in magnitude near the bottom of the band, so one can generally expect a small $\gamma \sim 1/r_s$, since $r_s \gtrsim 32$ in the WC phase. In rhombohedral multilayer graphene, however, the Berry curvature is enhanced by having multiple layers (with $N_L$ layers corresponding to $N_L \pi$ Berry flux in the vicinity of each valley of the hybridized conduction band), and is concentrated in a non-uniform way near minima of the band, so that $\gamma$ may be somewhat larger in these contexts. The changing of the band by perpendicular displacement field also has the effect of redistributing the Berry curvature in momentum space, so that the effective value of $\gamma$ may change even at fixed density.  In this sense one can view the two-parameter space of $J_2/J_3$ and $\gamma$ as being controlled by two gate voltages, which together determine the total electron density $n$ and the effective Berry curvature.

As an illustration, we include in Fig.~\ref{fig:J2J3} a line corresponding to varying density while the Berry curvature $\Omega$ is kept fixed, assuming a simple expression $\gamma = 1/r_s$ for the Berry phase. Importantly, even though $\gamma$ is small, this path still cuts through every magnetic phase. We add onto this diagram the prediction of Ref.~\onlinecite{KunYang_PhysRevB.96.075116}, which studied the AFM side of the phase diagram using density matrix renormalization group techniques and which found a wide window of parameter space corresponding to a chiral spin liquid phase. These results, together with our classical phase diagram, suggest the exciting possibility that spin liquid order may already be realized experimentally in the spin ordering of WCs in rhombohedral graphene.

It is important to emphasize that in rhombohedral graphene the electron dispersion is not well described by a simple parabolic dependence with an effective mass $m$, and consequently the phase diagram of the WC state can be strongly modified relative to the conventional case \cite{Silvestrov2017Wigner, joy2023wigner, soejima2025lambda, aguilar2025full, dong2026crystals, abouelkomsan2026rhombohedral}. We can nonetheless make a rough estimate of the exchange energy scale associated with spin ordering by associating the observed critical density $n_c$ for quantum melting of the WC with $r_s \approx 32$. For example, in rhombohedral six-layer graphene, $n_c$ is as large as $0.4 - 1.1 \times 10^{12}$\,cm$^{-2}$ (in the presence of a displacement field) \cite{han_signatures_2025, han2026evidence, sun2026real-space}, which gives an effective Bohr radius $a_B \approx 2$\,nm. Inserting this value into Eq.~(\ref{eq: exchangeJN}), and using a dielectric constant $\epsilon = 4$ (corresponding to a boron nitride substrate) gives values for $J_2$ and $J_3$ of only a few millikelvin, due to the strong, exponential dependence of $J_N$ on $r_s$. This estimate suggests that realizing the chiral spin phases described here may be difficult at realistic temperatures, although a more careful estimate is needed, given the sensitivity of this estimate to the tunneling action constants $b_N$, which so far have only been calculated for a parabolic dispersion. 

Rhombohedral graphene (unlike monolayer graphene) also has a non-negligible Ising spin-orbit coupling, which has been estimated experimentally to range between $50$ \cite{Arp2024Intervalley} and $> 120$ $\mu$eV \cite{auerbach_isospin_2025} (on the order of a few Kelvin). This spin-orbit coupling acts as a Zeeman field $B_z$ for valley-polarized electrons, and could potentially overwhelm the more delicate exchange interactions associated with $J_2$, $J_3$. However, this Ising term can in principle be counteracted by a relatively weak external magnetic field, so that the effective value of $B_z$ is brought to be arbitrary small.

\section{Summary and conclusion}
\label{sec:conclusion}

In this paper we have presented the classical ground state and magnetic properties of the chiral Hamiltonian described in Eqs.~(\ref{eq:Hspinchiral}) and (\ref{eq:Hparam}), which describes the spin Hamiltonian of a valley-polarized Wigner crystal. The corresponding phase diagram is surprisingly rich. While the conventional WC admits only FM and AFM states, the presence of a Berry phase-induced chiral term in the valley-polarized WC gives rise to a cascade of skyrmion crystal phases separating the AFM and FM states, and to an apparent regime corresponding to a chiral spin liquid (see Fig.~\ref{fig:J2J3}). 
Boundaries between phases are marked by discontinuous jumps in the magnetization, with the exception of the AFM state, which transitions continuously to the FM. These jumps are manifest as divergences in the magnetic susceptibility at phase boundaries,  
which can potentially serve as key experimental manifestations of the magnetic phase transitions. We have also identified the symmetries of the different spin textures and their constraints on the magnetic susceptibility tensor.

Other experimentally relevant features are identified by examining the magnon spectrum of these phases. The magnon zero-point energy breaks the classical degeneracy of the AFM phase, producing a version of the well-known one-third magnetization plateau of the pure Heisenberg AFM that extends across a range of nonzero chiral coupling. We further provide a linear spinwave treatment of the magnetization and magnetic susceptibility of the different phases, calculate the quantum zero-point reduction of the magnetic moments, and determine the number of magnon modes at the Brillouin zone center as potential differentiating features. Additionally, we associate large skyrmion crystal phases with an enhanced spin entropy and specific heat, which are in principle measurable through compressibility measurements and can give rise to a Pomeranchuk effect (as in, e.g., Refs.~\onlinecite{Rozen2021Pomeranchuk, saito2021isospin, holleis2025fluctuating}).

For the WC, the relative strength of the chiral interaction can be effectively controlled by the electron density, allowing one to realistically traverse through all magnetic phases by tuning the value of the top and back gate voltage in double-gated devices. At zero temperature, this suggests the exciting possibility of chiral WC phases and even spin liquid physics appearing in the spin degree of freedom of the WC states observed in recent experiments  \cite{Lu2024fractional, han_signatures_2025,  han2026evidence, sun2026real-space, zhou_competing_2026, skinner2026lecturenotestwodimensionalelectron}. The corresponding phase transitions should be readily apparent in magnetization, magnetic susceptibility, and compressibility measurements, provided that the temperature can be made lower than the characteristic spin coupling $J$. While a naive estimation based on the canonical jellium-model WC yields a very small value of $J$ on the order of a few mK (see Sec.~\ref{sec:Wigner_section}), a real calculation is necessary that accounts for the non-parabolic dispersion relation that is of crucial importance in rhombohedral graphene. 


\acknowledgments
The authors are grateful to Poulomi Chakraborty, Shi Feng, and Mohit Randeria for helpful discussions, and to Sandeep Joy and Leonid Levitov for a related collaboration.
This work was primarily funded by the National Science Foundation MRSEC program under grant DMR-2011876 to the Center for Emergent Materials at Ohio State. B.S.\ acknowledges support from the US National Science Foundation under Grant No. DMR-2045742.
Code writing and debugging during this work was assisted through Claude Code. All scientific content, including the physical model, derivations, analysis, and conclusions, are the authors’ own. AI tools were used minimally to edit the wording and grammar during writing.

\bibliography{WC+OM}

@article{azadi2024quantum,
  title = {Quantum Monte Carlo study of the phase diagram of the two-dimensional uniform electron liquid},
  author = {Azadi, Sam and Drummond, N. D. and Vinko, Sam M.},
  journal = {Phys. Rev. B},
  volume = {110},
  issue = {24},
  pages = {245145},
  numpages = {10},
  year = {2024},
  month = {Dec},
  publisher = {American Physical Society},
  doi = {10.1103/PhysRevB.110.245145},
  url = {https://link.aps.org/doi/10.1103/PhysRevB.110.245145}
}

@misc{abouelkomsan2026rhombohedral,
      title={Rhombohedral Graphene: A Tale of Many Crystals}, 
      author={Ahmed Abouelkomsan and Filippo Gaggioli and Daniele Guerci and Liang Fu},
      year={2026},
      eprint={2608.00167},
      archivePrefix={arXiv},
      primaryClass={cond-mat.str-el},
      url={https://arxiv.org/abs/2608.00167}, 
}

@misc{dong2026crystals,
      title={Crystals Caught Doping: Metallic Wigner Crystals in Rhombohedral Graphene}, 
      author={Junkai Dong and Tomohiro Soejima and Daniel E. Parker and Ashvin Vishwanath},
      year={2026},
      eprint={2604.00114},
      archivePrefix={arXiv},
      primaryClass={cond-mat.str-el},
      url={https://arxiv.org/abs/2604.00114}, 
}

@misc{skinner2026lecturenotestwodimensionalelectron,
      title={Lecture Notes: The two-dimensional electron Wigner crystal -- What's old and what's new?}, 
      author={Brian Skinner},
      year={2026},
      eprint={2607.13933},
      archivePrefix={arXiv},
      primaryClass={cond-mat.str-el},
      url={https://arxiv.org/abs/2607.13933}, 
}

@misc{sun2026real-space,
      title={Real-space Visualization of Emergent Electron Crystals in Rhombohedral Graphene}, 
      author={Yiming Sun and Jinghao Deng and Jiabin Xie and Donghan Ge and Hongyuan Li and Takashi Taniguchi and Kenji Watanabe and Xiaomeng Liu},
      year={2026},
      eprint={2609.12057},
      archivePrefix={arXiv},
      primaryClass={cond-mat.mes-hall},
      url={https://arxiv.org/abs/2609.12057}, 
}

@misc{han2026evidence,
	title={Evidence of Metallic Wigner Crystal in Rhombohedral Graphene}, 
	author={Tonghang Han and Jackson P. Butler and Shenyong Ye and Zhenqi Hua and Surajit Dutta and Zach Hadjri and Zhenghan Wu and Jixiang Yang and Junseok Seo and Phatthanon Pattanakanvijit and Emily Aitken and Kenji Watanabe and Takashi Taniguchi and Peng Xiong and Eli Zeldov and Zhengguang Lu and Raymond Ashoori and Long Ju},
	year={2026},
	eprint={2604.00113},
	archivePrefix={arXiv},
	primaryClass={cond-mat.mes-hall},
	url={https://arxiv.org/abs/2604.00113}, 
}

@article{bernu2001exchange,
  title = {Exchange Frequencies in the 2D Wigner Crystal},
  author = {Bernu, B. and C{\^a}ndido, Ladir and Ceperley, D. M.},
  journal = {Phys. Rev. Lett.},
  volume = {86},
  issue = {5},
  pages = {870--873},
  numpages = {0},
  year = {2001},
  month = {Jan},
  publisher = {American Physical Society},
  doi = {10.1103/PhysRevLett.86.870},
  url = {https://link.aps.org/doi/10.1103/PhysRevLett.86.870}
}

@misc{zhou_competing_2026,
	title = {Competing {Orders} {Driven} by {Wigner} {Crystal} {Phase} in {Rhombohedral} {Graphene}},
	url = {http://arxiv.org/abs/2607.15014},
	doi = {10.48550/arXiv.2607.15014},
	urldate = {2026-11-30},
	publisher = {arXiv},
	author = {Zhou, Zekang and Krötzsch, Kilian and Ayache, Raphaël and Li, Yonggen and Joy, Sandeep and Watanabe, Kenji and Taniguchi, Takashi and Heiblum, Moty and Roulleau, Preden and Banerjee, Mitali},
	month = jul,
	year = {2026},
	note = {arXiv:2607.15014 [cond-mat.mes-hall]},
}

@article{kim_exchange_2026,
	title = {Exchange interactions of a {Wigner} crystal in a magnetic field and {Berry} curvature: {Multiparticle} tunneling through complex trajectories},
	volume = {113},
	shorttitle = {Exchange interactions of a {Wigner} crystal in a magnetic field and {Berry} curvature},
	url = {https://link.aps.org/doi/10.1103/lj9b-3myv},
	doi = {10.1103/lj9b-3myv},
	number = {14},
	urldate = {2026-07-07},
	journal = {Physical Review B},
	publisher = {American Physical Society},
	author = {Kim, Kyung-Su},
	month = apr,
	year = {2026},
	pages = {144434},
}

@article{Kim2022interstitial,
  title = {Interstitial-Induced Ferromagnetism in a Two-Dimensional Wigner Crystal},
  author = {Kim, Kyung-Su and Murthy, Chaitanya and Pandey, Akshat and Kivelson, Steven A.},
  journal = {Phys. Rev. Lett.},
  volume = {129},
  issue = {22},
  pages = {227202},
  numpages = {6},
  year = {2022},
  month = {Nov},
  publisher = {American Physical Society},
  doi = {10.1103/PhysRevLett.129.227202},
  url = {https://link.aps.org/doi/10.1103/PhysRevLett.129.227202}
}

@article{drummond2009phase,
  title = {Phase Diagram of the Low-Density Two-Dimensional Homogeneous Electron Gas},
  author = {Drummond, N. D. and Needs, R. J.},
  journal = {Phys. Rev. Lett.},
  volume = {102},
  issue = {12},
  pages = {126402},
  numpages = {4},
  year = {2009},
  month = {Mar},
  publisher = {American Physical Society},
  doi = {10.1103/PhysRevLett.102.126402},
  url = {https://link.aps.org/doi/10.1103/PhysRevLett.102.126402}
}

@misc{joy2023wigner,
      title={Wigner crystallization in Bernal bilayer graphene}, 
      author={Sandeep Joy and Brian Skinner},
      year={2023},
      eprint={2310.07751},
      archivePrefix={arXiv},
}

@article{Silvestrov2017Wigner,
  title = {Wigner crystal phases in bilayer graphene},
  author = {Silvestrov, P. G. and Recher, P.},
  journal = {Phys. Rev. B},
  volume = {95},
  issue = {7},
  pages = {075438},
  numpages = {8},
  year = {2017},
  month = {Feb},
  publisher = {American Physical Society},
  doi = {10.1103/PhysRevB.95.075438},
  url = {https://link.aps.org/doi/10.1103/PhysRevB.95.075438}
}

@article{holleis2025fluctuating,
  title={Fluctuating magnetism and Pomeranchuk effect in multilayer graphene},
  author={Holleis, Ludwig and Xie, Tian and Xu, Siyuan and Zhou, Haoxin and Patterson, Caitlin L and Panigrahi, Archisman and Taniguchi, Takashi and Watanabe, Kenji and Levitov, Leonid S and Jin, Chenhao and others},
  journal={Nature},
  volume={640},
  number={8058},
  pages={355--360},
  year={2025},
  publisher={Nature Publishing Group UK, London}
}

@article{saito2021isospin,
  title={Isospin Pomeranchuk effect in twisted bilayer graphene},
  author={Saito, Yu and Yang, Fangyuan and Ge, Jingyuan and Liu, Xiaoxue and Taniguchi, Takashi and Watanabe, Kenji and Li, JIA and Berg, Erez and Young, Andrea F},
  journal={Nature},
  volume={592},
  number={7853},
  pages={220--224},
  year={2021},
  publisher={Nature Publishing Group UK, London}
}

@article{soejima2025lambda,
  title = {$\ensuremath{\lambda}$-Jellium Model for the Anomalous Hall Crystal},
  author = {Soejima, Tomohiro and Dong, Junkai and Vishwanath, Ashvin and Parker, Daniel E.},
  journal = {Phys. Rev. Lett.},
  volume = {135},
  issue = {18},
  pages = {186505},
  numpages = {7},
  year = {2025},
  month = {Oct},
  publisher = {American Physical Society},
  doi = {10.1103/x53d-12s6},
  url = {https://link.aps.org/doi/10.1103/x53d-12s6}
}

@article{auerbach_isospin_2025,
	title = {Isospin magnetic texture and intervalley exchange interaction in rhombohedral tetralayer graphene},
	volume = {21},
	copyright = {2025 The Author(s)},
	issn = {1745-2481},
	url = {https://www.nature.com/articles/s41567-025-03035-z},
	doi = {10.1038/s41567-025-03035-z},
	language = {en},
	number = {11},
	urldate = {2026-12-03},
	journal = {Nature Physics},
	publisher = {Nature Publishing Group},
	author = {Auerbach, Nadav and Dutta, Surajit and Uzan, Matan and Vituri, Yaar and Zhou, Yaozhang and Meltzer, Alexander Y. and Grover, Sameer and Holder, Tobias and Emanuel, Peleg and Huber, Martin E. and Myasoedov, Yuri and Watanabe, Kenji and Taniguchi, Takashi and Oreg, Yuval and Berg, Erez and Zeldov, Eli},
	month = nov,
	year = {2025},
	pages = {1765--1772},
}

@article{Wigner1934On,
  title = {On the Interaction of Electrons in Metals},
  author = {Wigner, E.},
  journal = {Phys. Rev.},
  volume = {46},
  issue = {11},
  pages = {1002--1011},
  numpages = {0},
  year = {1934},
  month = {Dec},
  publisher = {American Physical Society},
  doi = {10.1103/PhysRev.46.1002},
  url = {https://link.aps.org/doi/10.1103/PhysRev.46.1002}
}

@article{chakravarty1999wigner,
author = { Sudip   Chakravarty  and  Steven   Kivelson  and  Cheta   Nayak  and  Klaus   Voelker },
title = {Wigner glass, spin liquids and the metal-insulator transition},
journal = {Philosophical Magazine B},
volume = {79},
number = {6},
pages = {859-868},
year  = {1999},
publisher = {Taylor & Francis},
doi = {10.1080/13642819908214845},
URL = {https://doi.org/10.1080/13642819908214845},
}

@article{Katano2000Multiple,
  title = {Multiple-spin exchange in a two-dimensional Wigner crystal},
  author = {Katano, Masafumi and Hirashima, D. S.},
  journal = {Phys. Rev. B},
  volume = {62},
  issue = {4},
  pages = {2573--2580},
  numpages = {0},
  year = {2000},
  month = {Jul},
  publisher = {American Physical Society},
  doi = {10.1103/PhysRevB.62.2573},
  url = {https://link.aps.org/doi/10.1103/PhysRevB.62.2573}
}

@article{KunYang_PhysRevB.96.075116,
  title = {Global phase diagram and quantum spin liquids in a spin-$\frac{1}{2}$ triangular antiferromagnet},
  author = {Gong, Shou-Shu and Zhu, W. and Zhu, J.-X. and Sheng, D. N. and Yang, Kun},
  journal = {Phys. Rev. B},
  volume = {96},
  issue = {7},
  pages = {075116},
  numpages = {10},
  year = {2017},
  month = {Aug},
  publisher = {American Physical Society},
  doi = {10.1103/PhysRevB.96.075116},
  url = {https://link.aps.org/doi/10.1103/PhysRevB.96.075116}
}

@Article{Lu2024fractional,
author={Lu, Zhengguang
and Han, Tonghang
and Yao, Yuxuan
and Reddy, Aidan P.
and Yang, Jixiang
and Seo, Junseok
and Watanabe, Kenji
and Taniguchi, Takashi
and Fu, Liang
and Ju, Long},
title={Fractional quantum anomalous Hall effect in multilayer graphene},
journal={Nature},
year={2024},
month={Feb},
day={01},
volume={626},
number={8000},
pages={759-764},
issn={1476-4687},
doi={10.1038/s41586-023-07010-7},
url={https://doi.org/10.1038/s41586-023-07010-7}
}

@Article{Arp2024Intervalley,
author={Arp, Trevor
and Sheekey, Owen
and Zhou, Haoxin
and Tschirhart, C. L.
and Patterson, Caitlin L.
and Yoo, H. M.
and Holleis, Ludwig
and Redekop, Evgeny
and Babikyan, Grigory
and Xie, Tian
and Xiao, Jiewen
and Vituri, Yaar
and Holder, Tobias
and Taniguchi, Takashi
and Watanabe, Kenji
and Huber, Martin E.
and Berg, Erez
and Young, Andrea F.},
title={Intervalley coherence and intrinsic spin--orbit coupling in rhombohedral trilayer graphene},
journal={Nature Physics},
year={2024},
month={Sep},
day={01},
volume={20},
number={9},
pages={1413-1420},
issn={1745-2481},
doi={10.1038/s41567-024-02560-7},
url={https://doi.org/10.1038/s41567-024-02560-7}
}

@article{han_signatures_2025,
	title = {Signatures of {Chiral} {Superconductivity} in {Rhombohedral} {Graphene}},
	volume = {643},
	issn = {0028-0836, 1476-4687},
	url = {http://arxiv.org/abs/2408.15233},
	doi = {10.1038/s41586-025-09169-7},
	number = {8072},
	urldate = {2025-07-29},
	journal = {Nature},
	author = {Han, Tonghang and Lu, Zhengguang and Hadjri, Zach and Shi, Lihan and Wu, Zhenghan and Xu, Wei and Yao, Yuxuan and Cotten, Armel A. and Sedeh, Omid Sharifi and Weldeyesus, Henok and Yang, Jixiang and Seo, Junseok and Ye, Shenyong and Zhou, Muyang and Liu, Haoyang and Shi, Gang and Hua, Zhenqi and Watanabe, Kenji and Taniguchi, Takashi and Xiong, Peng and Zumbühl, Dominik M. and Fu, Liang and Ju, Long},
	month = jul,
	year = {2025},
	pages = {654--661},
}

@misc{aguilar2025full,
      title={Full, three-quarter, half and quarter Wigner crystals in Bernal bilayer graphene}, 
      author={Enrique Aguilar-Méndez and Titus Neupert and Glenn Wagner},
      year={2025},
      eprint={2505.09685},
      archivePrefix={arXiv},
}

@article{Jolicoeur1989,
  author  = {Jolicoeur, Th. and Le Guillou, J. C.},
  title   = {Spin-wave results for the triangular {H}eisenberg antiferromagnet},
  journal = {Phys. Rev. B},
  volume  = {40},
  pages   = {2727--2729},
  year    = {1989},
  doi     = {10.1103/PhysRevB.40.2727}
}

@article{Chernyshev2009,
  author  = {Chernyshev, A. L. and Zhitomirsky, M. E.},
  title   = {Spin waves in a triangular lattice antiferromagnet: Decays, spectrum renormalization, and singularities},
  journal = {Phys. Rev. B},
  volume  = {79},
  pages   = {144416},
  year    = {2009},
  doi     = {10.1103/PhysRevB.79.144416}
}

@article{afmQOBDChubukov1991,
 author={Chubukov, A. V. and Golosov, D. I.},
 title={Quantum theory of an antiferromagnet on a triangular lattice in a magnetic field},
 journal={Journal of Physics: Condensed Matter}, volume={3}, number={1},
 pages={69--82}, year={1991}, doi={10.1088/0953-8984/3/1/005}
}

@article{afmQOBDColetta2016,
 author={Coletta, Tommaso and T{\'o}th, Tam{\'a}s A. and Penc, Karlo and Mila, Fr{\'e}d{\'e}ric},
 title={Semiclassical theory of the magnetization process of the triangular lattice {Heisenberg} model},
 journal={Physical Review B}, volume={94}, pages={075136}, year={2016},
 doi={10.1103/PhysRevB.94.075136}, eprint={1605.06347}, archivePrefix={arXiv}
}

@article{afmQOBDHenley1989,
  author = {Henley, C. L.},
  title = {Ordering due to disorder in a frustrated vector antiferromagnet},
  journal = {Phys. Rev. Lett.},
  volume = {62},
  pages = {2056},
  year = {1989},
  doi = {10.1103/PhysRevLett.62.2056}
}

@article{afmQOBDRau2018,
  author = {Rau, Jeffrey G. and McClarty, Paul A. and Moessner, Roderich},
  title = {Pseudo-{Goldstone} Gaps and Order-by-Quantum Disorder in Frustrated Magnets},
  journal = {Phys. Rev. Lett.},
  volume = {121},
  pages = {237201},
  year = {2018},
  doi = {10.1103/PhysRevLett.121.237201}
}

@article{afmQOBDZhitomirsky2012,
  author = {Zhitomirsky, M. E. and Gvozdikova, M. V. and Holdsworth, P. C. W. and Moessner, R.},
  title = {Quantum Order by Disorder and Accidental Soft Mode in {Er$_2$Ti$_2$O$_7$}},
  journal = {Phys. Rev. Lett.},
  volume = {109},
  pages = {077204},
  year = {2012},
  doi = {10.1103/PhysRevLett.109.077204}
}

@article{afmQOBDSavary2012,
  author = {Savary, Lucile and Ross, Kate A. and Gaulin, Bruce D. and Ruff, Jacob P. C. and Balents, Leon},
  title = {Order by Quantum Disorder in {Er$_2$Ti$_2$O$_7$}},
  journal = {Phys. Rev. Lett.},
  volume = {109},
  pages = {167201},
  year = {2012},
  doi = {10.1103/PhysRevLett.109.167201}
}

@article{afmQOBDRoss2014,
  author = {Ross, K. A. and Qiu, Y. and Copley, J. R. D. and Dabkowska, H. A. and Gaulin, B. D.},
  title = {Order by Disorder Spin Wave Gap in the {XY} Pyrochlore Magnet {Er$_2$Ti$_2$O$_7$}},
  journal = {Phys. Rev. Lett.},
  volume = {112},
  pages = {057201},
  year = {2014},
  doi = {10.1103/PhysRevLett.112.057201}
}

@article{SandeepPRL,
  title = {Chiral Wigner Crystal Phases Induced by Berry Curvature},
  author = {Joy, Sandeep and Levitov, Leonid and Skinner, Brian},
  journal = {Phys. Rev. Lett.},
  volume = {135},
  issue = {25},
  pages = {256502},
  numpages = {8},
  year = {2025},
  month = {Dec},
  publisher = {American Physical Society},
  doi = {10.1103/h5hy-jh6m},
  url = {https://link.aps.org/doi/10.1103/h5hy-jh6m}
}

@article{afmQOBDKawamura1985,
  author = {Kawamura, H. and Miyashita, S.},
  title = {Phase Transition of the {Heisenberg} Antiferromagnet on the Triangular Lattice in a Magnetic Field},
  journal = {J. Phys. Soc. Jpn.},
  volume = {54},
  pages = {4530},
  year = {1985},
  doi = {10.1143/JPSJ.54.4530}
}

@article{Etxebarria2025,
 author={Etxebarria, Jesus and Perez-Mato, J. Manuel and Tasci, Emre S. and Elcoro, Luis},
 title={Crystal tensor properties of magnetic materials with and without spin--orbit coupling. Application of spin point groups as approximate symmetries},
 journal={Acta Crystallographica Section A}, year={2025}, volume={81},
 doi={10.1107/S2053273325004127}, eprint={2502.03934}, archivePrefix={arXiv}
}

@article{Rozen2021Pomeranchuk,
 author={Rozen, Asaf and Park, Jeong Min and Zondiner, Uri and Cao, Yuan and Rodan-Legrain, Daniel and Taniguchi, Takashi and Watanabe, Kenji and Oreg, Yuval and Stern, Ady and Berg, Erez and Jarillo-Herrero, Pablo and Ilani, Shahal},
 title={Entropic evidence for a {Pomeranchuk} effect in magic-angle graphene},
 journal={Nature}, volume={592}, pages={214--219}, year={2021},
 doi={10.1038/s41586-021-03319-3}
}

@article{Byrd1995LBFGSB,
 author={Byrd, Richard H. and Lu, Peihuang and Nocedal, Jorge and Zhu, Ciyou},
 title={A Limited Memory Algorithm for Bound Constrained Optimization},
 journal={SIAM J. Sci. Comput.}, volume={16}, number={5}, pages={1190--1208}, year={1995},
 doi={10.1137/0916069}
}

@article{Zhu1997LBFGSB,
 author={Zhu, Ciyou and Byrd, Richard H. and Lu, Peihuang and Nocedal, Jorge},
 title={Algorithm 778: {L-BFGS-B}: {Fortran} Subroutines for Large-Scale Bound-Constrained Optimization},
 journal={ACM Trans. Math. Softw.}, volume={23}, number={4}, pages={550--560}, year={1997},
 doi={10.1145/279232.279236}
}

@article{Virtanen2020SciPy,
 author={Virtanen, Pauli and Gommers, Ralf and Oliphant, Travis E. and others},
 title={{SciPy} 1.0: Fundamental Algorithms for Scientific Computing in {Python}},
 journal={Nat. Methods}, volume={17}, pages={261--272}, year={2020},
 doi={10.1038/s41592-019-0686-2}
}

@article{Bocquet2026skx2,
  title = {Properties of the skyrmion crystal in the Heisenberg triangular lattice with scalar chirality},
  author = {Bocquet, H. and Ganahl, C. J. and Scheurer, M. S. and Derlet, P. M. and L{\"a}uchli, A. M.},
  journal = {Phys. Rev. B},
  volume = {114},
  issue = {20},
  pages = {204416},
  numpages = {12},
  year = {2026},
  month = {Oct},
  publisher = {American Physical Society},
  doi = {10.1103/fg74-7ssk},
  url = {https://link.aps.org/doi/10.1103/fg74-7ssk}
}

@article{Belavin1975,
  author  = {Belavin, A. A. and Polyakov, A. M.},
  title   = {Metastable states of two-dimensional isotropic ferromagnets},
  journal = {JETP Lett.},
  volume  = {22},
  pages   = {245},
  year    = {1975}
}

@book{Ahlfors1979,
  author    = {Ahlfors, Lars V.},
  title     = {Complex Analysis: An Introduction to the Theory of Analytic Functions of One Complex Variable},
  edition   = {3rd},
  publisher = {McGraw-Hill},
  address   = {New York},
  year      = {1979}
}

@article{Capic2019,
  author  = {Capic, D. and Garanin, D. A. and Chudnovsky, E. M.},
  title   = {Biskyrmion lattices in centrosymmetric magnetic films},
  journal = {Phys. Rev. Research}, volume = {1}, pages = {033011}, year = {2019},
  doi     = {10.1103/PhysRevResearch.1.033011}}

@book{NocedalWright2006,
  author    = {Nocedal, Jorge and Wright, Stephen J.},
  title     = {Numerical Optimization}, edition = {2nd},
  publisher = {Springer}, address = {New York}, year = {2006}}

@article{Berg1981,
  author  = {Berg, B. and L{\"u}scher, M.},
  title   = {Definition and statistical distributions of a topological number in the lattice {O(3)} $\sigma$-model},
  journal = {Nucl. Phys. B},
  volume  = {190},
  number  = {2},
  pages   = {412--424},
  year    = {1981},
  doi     = {10.1016/0550-3213(81)90568-X}
}

@article{Chubukov1994largeS,
  author = {Chubukov, A. V. and Sachdev, S. and Senthil, T.},
  title = {Large-{$S$} expansion for quantum antiferromagnets on a triangular lattice},
  journal = {J. Phys.: Condens. Matter},
  volume = {6},
  number = {42},
  pages = {8891--8902},
  year = {1994}
}

@article{White2007neel,
  author = {White, Steven R. and Chernyshev, A. L.},
  title = {Ne{\'e}l Order in Square and Triangular Lattice {Heisenberg} Models},
  journal = {Phys. Rev. Lett.},
  volume = {99},
  pages = {127004},
  year = {2007},
  doi = {10.1103/PhysRevLett.99.127004}
}

@article{Taira2019tetra,
  author = {Taira, Shogo and Yasuda, Chitoshi and Momoi, Tsutomu and Kubo, Kenn},
  title = {Spin-Wave Theory for the Scalar Chiral Phase in the Multiple-Spin Exchange Model on a Triangular Lattice},
  journal = {J. Phys. Soc. Jpn.},
  volume = {88},
  pages = {014701},
  year = {2019},
  doi = {10.7566/JPSJ.88.014701}
}

@article{Alicea2009plateau,
  author = {Alicea, Jason and Chubukov, Andrey V. and Starykh, Oleg A.},
  title = {Quantum Stabilization of the 1/3-Magnetization Plateau in {Cs$_2$CuBr$_4$}},
  journal = {Phys. Rev. Lett.},
  volume = {102},
  pages = {137201},
  year = {2009},
  doi = {10.1103/PhysRevLett.102.137201}
}

@article{Shirata2012BCSO,
  author = {Shirata, Yutaka and Tanaka, Hidekazu and Matsuo, Akira and Kindo, Koichi},
  title = {Experimental Realization of a Spin-1/2 Triangular-Lattice {Heisenberg} Antiferromagnet},
  journal = {Phys. Rev. Lett.},
  volume = {108},
  pages = {057205},
  year = {2012},
  doi = {10.1103/PhysRevLett.108.057205}
}

@article{Ono2003Cs2CuBr4,
  author = {Ono, T. and Tanaka, H. and Aruga Katori, H. and Ishikawa, F. and Mitamura, H. and Goto, T.},
  title = {Magnetization plateau in the frustrated quantum spin system {Cs$_2$CuBr$_4$}},
  journal = {Phys. Rev. B},
  volume = {67},
  pages = {104431},
  year = {2003},
  doi = {10.1103/PhysRevB.67.104431}
}

@article{Susuki2013BCSO,
  author = {Susuki, Takuya and Kurita, Nobuyuki and Tanaka, Takuya and Nojiri, Hiroyuki and Matsuo, Akira and Kindo, Koichi and Tanaka, Hidekazu},
  title = {Magnetization Process and Collective Excitations in the {$S=1/2$} Triangular-Lattice {Heisenberg} Antiferromagnet {Ba$_3$CoSb$_2$O$_9$}},
  journal = {Phys. Rev. Lett.},
  volume = {110},
  pages = {267201},
  year = {2013},
  doi = {10.1103/PhysRevLett.110.267201}
}

@article{NMR1.PhysRevB.15.4348,
  title = {Spin-wave analysis of the sublattice magnetization of the quadratic double-layer antiferromagnet ${\mathrm{K}}_{3}$${\mathrm{Mn}}_{2}$${\mathrm{F}}_{7}$},
  author = {Arts, A. F. M. and de Wijn, H. W.},
  journal = {Phys. Rev. B},
  volume = {15},
  issue = {9},
  pages = {4348--4359},
  numpages = {0},
  year = {1977},
  month = {May},
  publisher = {American Physical Society},
  doi = {10.1103/PhysRevB.15.4348},
  url = {https://link.aps.org/doi/10.1103/PhysRevB.15.4348}
}

@article{NMR2.PhysRevB.8.285,
  title = {Spin-Wave Analysis of the Quadratic-Layer Antiferromagnets ${\mathrm{K}}_{2}$Ni${\mathrm{F}}_{4}$, ${\mathrm{K}}_{2}$Mn${\mathrm{F}}_{4}$, and ${\mathrm{Rb}}_{2}$Mn${\mathrm{F}}_{4}$},
  author = {de Wijn, H. W. and Walker, L. R. and Walstedt, R. E.},
  journal = {Phys. Rev. B},
  volume = {8},
  issue = {1},
  pages = {285--299},
  numpages = {0},
  year = {1973},
  month = {Jul},
  publisher = {American Physical Society},
  doi = {10.1103/PhysRevB.8.285},
  url = {https://link.aps.org/doi/10.1103/PhysRevB.8.285}
}

@article{NMR3.Jaccarino1959,
  author  = {Jaccarino, V. and Walker, L. R.},
  title   = {{MNR} in antiferromagnetic {Mn$^{19}$F$_2$}},
  journal = {J. Phys. Radium},
  volume  = {20},
  number  = {2-3},
  pages   = {341},
  year    = {1959},
  doi     = {10.1051/jphysrad:01959002002-3034100}
}

@article{ENS3.AND.NMR.Kobler2001,
  author  = {K{\"o}bler, U. and Hoser, A. and Kawakami, M. and Abens, S.},
  title   = {Observation of a spin wave exponent of 5/2 in the uniaxial antiferromagnet {MnF$_2$}},
  journal = {Physica B},
  volume  = {307},
  number  = {1--4},
  pages   = {175--183},
  year    = {2001},
  doi     = {10.1016/S0921-4526(01)00633-0}
}

@article{Raman.1.Cenker2021,
  author  = {Cenker, John and Huang, Bevin and Suri, Nishchay
             and Thijssen, Pearl and Miller, Aaron
             and Song, Tiancheng and Taniguchi, Takashi
             and Watanabe, Kenji and McGuire, Michael A.
             and Xiao, Di and Xu, Xiaodong},
  title   = {Direct observation of two-dimensional magnons
             in atomically thin {CrI$_3$}},
  journal = {Nat. Phys.},
  volume  = {17},
  number  = {1},
  pages   = {20--25},
  year    = {2021},
  doi     = {10.1038/s41567-020-0999-1}
}

@article{Raman.2.Lujan2022,
  author  = {Lujan, David and Choe, Jeongheon
             and Rodriguez-Vega, Martin and Ye, Zhipeng
             and Leonardo, Aritz and Nunley, T. Nathan
             and Chang, Liang-Juan and Lee, Shang-Fan
             and Yan, Jiaqiang and Fiete, Gregory A.
             and He, Rui and Li, Xiaoqin},
  title   = {Magnons and magnetic fluctuations in atomically
             thin {MnBi$_2$Te$_4$}},
  journal = {Nat. Commun.},
  volume  = {13},
  pages   = {2527},
  year    = {2022},
  doi     = {10.1038/s41467-022-29996-w}
}

@article{Raman.3.Luo2023,
  author  = {Luo, Jiaming and Li, Shuyi and Ye, Zhipeng
             and Xu, Rui and Yan, Han and Zhang, Junjie
             and Ye, Gaihua and Chen, L. and Hu, D.
             and Teng, X. and Smith, W. A.
             and Yakobson, B. I. and Dai, P.
             and Nevidomskyy, A. H. and He, R. and Zhu, H.},
  title   = {Evidence for Topological Magnon--Phonon
             Hybridization in a {2D} Antiferromagnet
             down to the Monolayer Limit},
  journal = {Nano Lett.},
  volume  = {23},
  number  = {5},
  pages   = {2023--2030},
  year    = {2023},
  doi     = {10.1021/acs.nanolett.3c00351}
}

@article{Raman.4.Mai2021,
  author  = {Mai, Thuc T. and Garrity, Kevin F.
             and McCreary, Amber and Argo, Joshua
             and Simpson, Jeffrey R. and Doan-Nguyen, Vicky
             and Vald{\'e}s Aguilar, Rolando
             and Hight Walker, Angela R.},
  title   = {Magnon-phonon hybridization in {2D}
             antiferromagnet {MnPSe$_3$}},
  journal = {Sci. Adv.},
  volume  = {7},
  number  = {44},
  pages   = {eabj3106},
  year    = {2021},
  doi     = {10.1126/sciadv.abj3106}
}

@article{Tunneling.1.Ganguli_2023,
   title={Visualization of Moiré Magnons in Monolayer Ferromagnet},
   volume={23},
   ISSN={1530-6992},
   url={http://dx.doi.org/10.1021/acs.nanolett.3c00417},
   DOI={10.1021/acs.nanolett.3c00417},
   number={8},
   journal={Nano Letters},
   publisher={American Chemical Society (ACS)},
   author={Ganguli, Somesh Chandra and Aapro, Markus and Kezilebieke, Shawulienu and Amini, Mohammad and Lado, Jose L. and Liljeroth, Peter},
   year={2023},
   month=Apr, pages={3412–3417} }

@article{Tunneling.2.Klein_2018,
   title={Probing magnetism in 2D van der Waals crystalline insulators via electron tunneling},
   volume={360},
   ISSN={1095-9203},
   url={http://dx.doi.org/10.1126/science.aar3617},
   DOI={10.1126/science.aar3617},
   number={6394},
   journal={Science},
   publisher={American Association for the Advancement of Science (AAAS)},
   author={Klein, D. R. and MacNeill, D. and Lado, J. L. and Soriano, D. and Navarro-Moratalla, E. and Watanabe, K. and Taniguchi, T. and Manni, S. and Canfield, P. and Fernández-Rossier, J. and Jarillo-Herrero, P.},
   year={2018},
   month=June, pages={1218–1222} }

\onecolumngrid
\setcounter{section}{0}\setcounter{subsection}{0}\setcounter{equation}{0}\setcounter{figure}{0}\setcounter{table}{0}
\renewcommand{\thesection}{S\arabic{section}}
\renewcommand{\theequation}{S\arabic{equation}}
\renewcommand{\thefigure}{S\arabic{figure}}
\renewcommand{\thetable}{S\Roman{table}}
\renewcommand{\theHsection}{supp.\arabic{section}}
\renewcommand{\theHsubsection}{supp.\arabic{section}.\arabic{subsection}}
\renewcommand{\theHequation}{supp.\arabic{equation}}
\renewcommand{\theHfigure}{supp.\arabic{figure}}
\renewcommand{\theHtable}{supp.\arabic{table}}
\pdfbookmark[0]{Supplemental Material}{supp-bookmark}
\begin{center}
{\large\bfseries Supplementary Materials}
\end{center}
\label{supp:contents}

\vspace{6pt}
\begin{center}{\bfseries Contents}\end{center}
\vspace{2pt}
\begingroup\small
\setlength{\parindent}{0pt}
\hyperref[sec:single skyrmion energy]{\ref*{sec:single skyrmion energy}\quad Continuum energy of a single skyrmion}\dotfill\pageref{sec:single skyrmion energy}\\
\hyperref[sec:ferromagnetic-magnons]{\ref*{sec:ferromagnetic-magnons}\quad Magnons and response of the ferromagnetic phase}\dotfill\pageref{sec:ferromagnetic-magnons}\\
\hyperref[supp:afm]{\ref*{supp:afm}\quad The canted $120^\circ$ antiferromagnet}\dotfill\pageref{supp:afm}\\
\hyperref[sec:tetrahedral-magnons]{\ref*{sec:tetrahedral-magnons}\quad Magnons and response of the tetrahedral phase}\dotfill\pageref{sec:tetrahedral-magnons}\\
\hyperref[sec:cubic-magnons]{\ref*{sec:cubic-magnons}\quad Magnons and response of the cubic phase}\dotfill\pageref{sec:cubic-magnons}\\
\hyperref[sec:phase41-unrestricted]{\ref*{sec:phase41-unrestricted}\quad Labelled skyrmion phases beyond the ansatz}\dotfill\pageref{sec:phase41-unrestricted}\\
\hyperref[supp:horizontal]{\ref*{supp:horizontal}\quad A horizontal cut at $B_z=0.1$}\dotfill\pageref{supp:horizontal}\\
\hyperref[sec:symmetry]{\ref*{sec:symmetry}\quad Symmetries of the different textures}\dotfill\pageref{sec:symmetry}\\
\hyperref[sec:spin-entropy]{\ref*{sec:spin-entropy}\quad Magnon thermodynamics: entropy, specific heat and free energy}\dotfill\pageref{sec:spin-entropy}\par
\endgroup

\section{Continuum energy of a single skyrmion}
\label{sec:single skyrmion energy}

We analytically calculate the energy associated with the formation of a single skyrmion in the continuum limit. We assume large skyrmions with $R\gg a$ so that the spin texture varies slowly on the lattice scale. We write $\vec S_i=S\vec n(\vec r_i)$, with $\vec n$ a unit vector, and use the ansatz of Eqs.~\eqref{eq:Wsingle} and~\eqref{eq:stereo} with $\alpha=0$, $W(x,y)=[R/(x+iy)]^{|Q|}$, so that
\begin{equation}
 \vec n=\frac{\left(2\,\mathrm{Re}\,W,\,-2\,\mathrm{Im}\,W,\,1-t\right)}{1+t},\qquad
 t\equiv|W|^2=\left(\frac{R^2}{x^2+y^2}\right)^{|Q|}.
 \label{eq:sk-ansatz-t}
\end{equation}

\subsection{Heisenberg term}
\label{subsec:heisenberg term}

Summing every site over its six neighbors counts each bond twice:
\begin{equation}
 \begin{aligned}
 \sum_{\langle i,j\rangle}\vec n_i\cdot\vec n_j=\frac12\sum_{(x,y)}\vec n(x,y)\cdot\Big[
 &\vec n(x+a,y)+\vec n(x-a,y)
  +\vec n\big(x+\tfrac a2,y+\tfrac{\sqrt3a}{2}\big)+\vec n\big(x-\tfrac a2,y-\tfrac{\sqrt3a}{2}\big)\\
 &+\vec n\big(x-\tfrac a2,y+\tfrac{\sqrt3a}{2}\big)+\vec n\big(x+\tfrac a2,y-\tfrac{\sqrt3a}{2}\big)\Big].
 \end{aligned}
 \label{eq:sk-heis-sum}
\end{equation}
We Taylor-expand each neighbor to fourth order. Summing over the six neighbors cancels all odd orders and leaves
\begin{equation}
 \sum_{\langle i,j\rangle}\vec n_i\cdot\vec n_j\approx\frac12\sum_{(x,y)}\vec n\cdot\left[6\vec n
 +\frac{3a^2}{2}\left(\partial_x^2+\partial_y^2\right)\vec n
 +\frac{3a^4}{32}\left(\partial_x^4+2\partial_x^2\partial_y^2+\partial_y^4\right)\vec n\right].
 \label{eq:sk-heis-expanded}
\end{equation}
Substituting the ansatz, both derivative terms depend on position only through $u\equiv x^2+y^2$:
\begin{equation}
 \vec n\cdot\left(\partial_x^2+\partial_y^2\right)\vec n=-\frac{8|Q|^2t}{u(1+t)^2},\qquad
 \vec n\cdot\left(\partial_x^2+\partial_y^2\right)^2\vec n=-\frac{32|Q|^2t\left[(|Q|+1)^2-2(3|Q|^2-1)t+(|Q|-1)^2t^2\right]}{u^2(1+t)^4},
\end{equation}
so that
\begin{equation}
 \sum_{\langle i,j\rangle}\vec n_i\cdot\vec n_j\approx\sum_{(x,y)}\left[3-\frac{6a^2|Q|^2t}{u(1+t)^2}
 -\frac{3a^4|Q|^2}{2}\,\frac{t\left[(|Q|+1)^2-2(3|Q|^2-1)t+(|Q|-1)^2t^2\right]}{u^2(1+t)^4}\right].
 \label{eq:sk-heis-summand}
\end{equation}
We convert the sum to an integral, $\sum_{(x,y)}\to\frac{2}{\sqrt3a^2}\int dx\,dy$. For a function of $u$ alone, $\int dx\,dy\,F(x^2+y^2)=\pi\int_0^\infty du\,F(u)$. The first term then gives $2\sqrt3A/a^2$, where $A$ is the area of the system. For the remaining terms we change variables from $u$ to $t$ through $u=R^2t^{-1/|Q|}$, under which
\begin{equation}
 \int_0^\infty du\,u^{-1}F=\frac{1}{|Q|}\int_0^\infty dt\,t^{-1}F,\qquad
 \int_0^\infty du\,u^{-2}F=\frac{1}{|Q|R^2}\int_0^\infty dt\,t^{1/|Q|-1}F.
 \label{eq:sk-u-to-t}
\end{equation}
The second term then gives
\begin{equation}
 \frac{2\pi}{\sqrt3a^2}\left(-6a^2|Q|^2\right)\int_0^\infty du\,\frac{t}{u(1+t)^2}
 =-\frac{12\pi|Q|}{\sqrt3}\int_0^\infty\frac{dt}{(1+t)^2}=-4\sqrt3\pi|Q|.
\end{equation}
For the third term we use $\int_0^\infty dt\,t^{s-1}(1+t)^{-4}=\Gamma(s)\Gamma(4-s)/6$, which gives
\begin{equation}
 \begin{aligned}
 \int_0^\infty dt\,\frac{t^{1/|Q|}\left[(|Q|+1)^2-2(3|Q|^2-1)t+(|Q|-1)^2t^2\right]}{(1+t)^4}
 &=\frac16\Big[(|Q|+1)^2\,\Gamma\!\left(1+\tfrac{1}{|Q|}\right)\Gamma\!\left(3-\tfrac{1}{|Q|}\right)\\
 &\qquad-2(3|Q|^2-1)\,\Gamma\!\left(2+\tfrac{1}{|Q|}\right)\Gamma\!\left(2-\tfrac{1}{|Q|}\right)\\
 &\qquad+(|Q|-1)^2\,\Gamma\!\left(3+\tfrac{1}{|Q|}\right)\Gamma\!\left(1-\tfrac{1}{|Q|}\right)\Big]
 =-\frac{\pi g_{|Q|}}{3|Q|},
 \end{aligned}
\end{equation}
with $g_{|Q|}=|Q|(|Q|+1)\,\Gamma(1/|Q|)\,\Gamma(2-1/|Q|)/\pi$. The third term therefore contributes $\frac{\sqrt3\pi^2}{3}g_{|Q|}\frac{a^2}{R^2}$. In total,
\begin{equation}
 \sum_{\langle i,j\rangle}\vec n_i\cdot\vec n_j\approx\frac{2\sqrt3A}{a^2}-4\sqrt3\pi|Q|+\frac{\sqrt3\pi^2}{3}\,g_{|Q|}\,\frac{a^2}{R^2}.
 \label{eq:sk-heis-total}
\end{equation}
Multiplying by $S^2$ with $S=\tfrac12$ reproduces Eq. \eqref{heisenberg_energy}.

\subsection{Chiral term}
\label{subsec:chiral term}

Each site is the first vertex of one up and one down triangle, both ordered counterclockwise:
\begin{equation}
 \sum_{\triangle,\triangledown}\vec n_i\cdot\left(\vec n_j\times\vec n_k\right)=\sum_{(x,y)}\vec n(x,y)\cdot\Big[
 \vec n(x+a,y)\times\vec n\big(x+\tfrac a2,y+\tfrac{\sqrt3a}{2}\big)
 +\vec n(x-a,y)\times\vec n\big(x-\tfrac a2,y-\tfrac{\sqrt3a}{2}\big)\Big].
 \label{eq:sk-chi-sum}
\end{equation}
We expand each neighbor to fourth order. Odd orders cancel between the two triangles, and terms containing an undifferentiated $\vec n$ inside the cross product vanish. Collecting remaining terms,
\begin{equation}
 \begin{aligned}
 \sum_{\triangle,\triangledown}\vec n_i\cdot\left(\vec n_j\times\vec n_k\right)\approx\sum_{(x,y)}\vec n\cdot\Big[
 &\sqrt3a^2\,\partial_x\vec n\times\partial_y\vec n
 +a^4\Big(-\frac18\,\partial_x\vec n\times\partial_x^3\vec n
 +\frac{\sqrt3}{8}\,\partial_x\vec n\times\partial_x^2\partial_y\vec n
 +\frac38\,\partial_x\vec n\times\partial_x\partial_y^2\vec n\\
 &+\frac{\sqrt3}{8}\,\partial_x\vec n\times\partial_y^3\vec n
 +\frac{\sqrt3}{4}\,\partial_x^2\vec n\times\partial_x\partial_y\vec n
 +\frac38\,\partial_x^2\vec n\times\partial_y^2\vec n
 +\frac{\sqrt3}{6}\,\partial_x^3\vec n\times\partial_y\vec n\Big)\Big].
 \end{aligned}
 \label{eq:sk-chi-expanded}
\end{equation}
Substituting the ansatz, the second-order term depends only on $u$, while the fourth-order terms also carry the combinations $x^2-y^2$ and $xy$:
\begin{equation}
 \begin{aligned}
 \sum_{\triangle,\triangledown}\vec n_i\cdot\left(\vec n_j\times\vec n_k\right)\approx\sum_{(x,y)}\Bigg[
 &-\frac{4\sqrt3a^2|Q|^2t}{u(1+t)^2}
 -\frac{\sqrt3a^4|Q|^2}{u^2}\,\frac{t\left[(|Q|+1)^2-2(5|Q|^2-1)t+(|Q|-1)^2t^2\right]}{(1+t)^4}\\
 &-\frac{2a^4|Q|^2}{u^3}\,\frac{t\left[(|Q|+1)(|Q|+2)-4(|Q|^2-1)t+(|Q|-1)(|Q|-2)t^2\right]}{(1+t)^4}
 \left(\frac{x^2-y^2}{\sqrt3}+2xy\right)\Bigg].
 \end{aligned}
 \label{eq:sk-chi-summand}
\end{equation}
Converting to an integral as before, the second-order term gives
\begin{equation}
 \frac{2\pi}{\sqrt3a^2}\left(-4\sqrt3a^2|Q|^2\right)\int_0^\infty du\,\frac{t}{u(1+t)^2}
 =-8\pi|Q|\int_0^\infty\frac{dt}{(1+t)^2}=-8\pi|Q|.
\end{equation}
The last term integrates to zero by the symmetries $x\leftrightarrow y$ and $y\to-y$. For the middle term,
\begin{equation}
 \begin{aligned}
 \int_0^\infty dt\,\frac{t^{1/|Q|}\left[(|Q|+1)^2-2(5|Q|^2-1)t+(|Q|-1)^2t^2\right]}{(1+t)^4}
 &=\frac16\Big[(|Q|+1)^2\,\Gamma\!\left(1+\tfrac{1}{|Q|}\right)\Gamma\!\left(3-\tfrac{1}{|Q|}\right)\\
 &\qquad-2(5|Q|^2-1)\,\Gamma\!\left(2+\tfrac{1}{|Q|}\right)\Gamma\!\left(2-\tfrac{1}{|Q|}\right)\\
 &\qquad+(|Q|-1)^2\,\Gamma\!\left(3+\tfrac{1}{|Q|}\right)\Gamma\!\left(1-\tfrac{1}{|Q|}\right)\Big]
 =-\frac{\pi g_{|Q|}}{|Q|},
 \end{aligned}
\end{equation}
so it contributes $2\pi^2g_{|Q|}\frac{a^2}{R^2}$. In total,
\begin{equation}
 \sum_{\triangle,\triangledown}\vec n_i\cdot\left(\vec n_j\times\vec n_k\right)\approx-8\pi|Q|+2\pi^2\,g_{|Q|}\,\frac{a^2}{R^2}.
 \label{eq:sk-chi-total}
\end{equation}
Multiplying by $S^3$ with $S=\tfrac12$ reproduces Eq. \eqref{chiral_energy}.

\section{Magnons and response of the ferromagnetic phase}
\label{sec:ferromagnetic-magnons}

The ferromagnetic phase has a simple uniform spin texture with one spin per magnetic unit cell, giving rise to a single magnon branch. All spins are parallel, so the classical scalar chirality vanishes.

For this section, we use the following representative point in the ferromagnetic
region of Eq.~\eqref{eq:Hparam}:
\begin{equation}
 \varphi=0.8,\qquad
 J=-\cos\varphi=-0.697,\qquad
 J_\chi=\sin\varphi=0.717.
 \label{eq:fm-parameters}
\end{equation}

The magnetic and structural unit cells coincide. Their translations and
reciprocal vectors are
\begin{equation}
 \begin{gathered}
 \bm A_1=\bm a_1=a(1,0),\qquad
 \bm A_2=\bm a_2=a(1/2,\sqrt3/2),\\
 \bm B_1=\frac{2\pi}{a}\left(1,-\frac1{\sqrt3}\right),\qquad
 \bm B_2=\frac{2\pi}{a}\left(0,\frac2{\sqrt3}\right).
 \end{gathered}
 \label{eq:fm-cell}
\end{equation}
The cell area is $A_{\rm uc}=\sqrt3a^2/2$, and the Brillouin zone is the
structural hexagon. We retain the path
$\bar\Gamma\!\to\!\bar M\!\to\!\bar K\!\to\!\bar\Gamma$,
with $\bar M=\bm B_1/2$ and $\bar K=(2\bm B_1+\bm B_2)/3$.
For $\bm B=B_z\hat{\bm z}$ with $B_z>0$, every classical spin has
$\bm n_i=\hat{\bm z}$. Thus
\begin{equation}
 \bm n_i\cdot\bm n_j=1,\qquad
 \bm n_i\cdot(\bm n_j\times\bm n_k)=0,\qquad Q=0.
 \label{eq:fm-invariants}
\end{equation}

Since the chirality term vanishes on
the uniform texture, counting three exchange bonds per site gives
\begin{equation}
 E_{\rm FM}(B_z)=3JS^2-B_zS=-\tfrac34\cos\varphi-\tfrac12B_z,\qquad
 M_z^{\rm cl}(B_z)=S,
 \label{eq:fm-energy}
\end{equation}
in agreement with Eq.~\eqref{eq:E_fm}. Here $E_{\rm FM}$ is the energy per site.

\subsection{Spin-wave Hamiltonian}\label{supp:sub1}
All local frames can be chosen equal to the Cartesian frame. The
Holstein--Primakoff expansion is
\begin{equation}
 S_i^z=S-a_i^\dagger a_i,\qquad
 S_i^+=\sqrt{2S}\,a_i+\cdots,\qquad
 S_i^-=\sqrt{2S}\,a_i^\dagger+\cdots .
 \label{eq:fm-HP}
\end{equation}
At harmonic order, the contributions generated by the chiral interaction cancel, giving
$H_\chi^{(2)}=0$ and the quadratic Hamiltonian therefore contains only
exchange and Zeeman terms,
\begin{equation}
 H_2=(B_z-6JS)\sum_i a_i^\dagger a_i
 +JS\sum_{\langle ij\rangle}
       (a_i^\dagger a_j+a_j^\dagger a_i).
 \label{eq:fm-H2-real}
\end{equation}
with no anomalous terms
$a_i a_j$ or $a_i^\dagger a_j^\dagger$, so the Fourier transform directly
diagonalizes the harmonic problem:
\begin{equation}
 H_2=\sum_{\bm k}\omega_{\bm k}\,a_{\bm k}^\dagger a_{\bm k}.
 \label{eq:fm-H2}
\end{equation}
In Bogoliubov notation its normal block is $A_{\bm k}=\omega_{\bm k}$,
its anomalous block is zero, and the Bogoliubov transformation
\begin{equation}
 a_{\alpha\bm k}=\sum_\nu\left[
 U_{\alpha\nu}(\bm k)b_{\nu\bm k}
 +V_{\alpha\nu}(\bm k)b_{\nu,-\bm k}^\dagger\right]
 \label{eq:fm-UV}
\end{equation}
has $U_{\bm k}=1$,
$V_{\bm k}=0$. Interactions between two or more magnons remain beyond
this quadratic Hamiltonian.

\subsection{The magnon spectrum}\label{supp:sub2}
With $\bm d_3=\bm a_2-\bm a_1$, the single band is
\begin{equation}
 \omega_{\bm k}=B_z+2t\big[3-\cos(\bm k\cdot\bm a_1)
 -\cos(\bm k\cdot\bm a_2)-\cos(\bm k\cdot\bm d_3)\big].
 \label{eq:fm-dispersion}
\end{equation}
where $t=|J|S=\tfrac12\cos\varphi=0.348$. The characteristic energies are
\begin{equation}
 \omega_{\bar\Gamma}=B_z,\qquad
 \omega_{\bar M}=B_z+8t,\qquad
 \omega_{\bar K}=B_z+9t.
 \label{eq:fm-special-energies}
\end{equation}
Expanding near the zone center gives
\begin{equation}
 \omega_{\bm k}=B_z+D|\bm k|^2+O(|\bm k|^4),\qquad
 D=\frac32ta^2=0.523\,a^2.
 \label{eq:fm-stiffness}
\end{equation}

\FloatBarrier
\section{The canted $120^\circ$ antiferromagnet}
\label{supp:afm}

\subsection{Exact cancellation of the chiral coupling}\label{supp:sub6}
\label{sec:bdg-chi}

\paragraph*{Sublattices.}
With $\bm a_1=a(1,0)$ and $\bm a_2=a(\tfrac12,\tfrac{\sqrt3}{2})$, the site $\bm r=n_1\bm a_1+n_2\bm a_2$ belongs to the sublattice
\begin{equation}
  \varepsilon(\bm r)=(n_2-n_1)\ \mathrm{mod}\ 3\in\{0,1,2\}.
  \label{eq:sublabel}
\end{equation}
The magnetic cell, spanned by $\bm a_1+\bm a_2$ and $2\bm a_2-\bm a_1$, holds one site of each sublattice; the spins
$\bm n_0,\bm n_1,\bm n_2$ are the $\bm n_A,\bm n_B,\bm n_C$ of Table~\ref{tab:afm-states}. The nearest-neighbour vectors
$D_+=\{\bm a_2,-\bm a_1,\bm a_1-\bm a_2\}$ raise $\varepsilon$ by one and their opposites lower it. Every up triangle
$\{\bm r,\bm r+\bm a_1,\bm r+\bm a_2\}$ and every down triangle $\{\bm r+\bm a_1,\bm r+\bm a_2,\bm r+\bm a_1+\bm a_2\}$ holds one site of each
sublattice, and counterclockwise traversal visits the sublattices in opposite cyclic order,
\begin{equation}
  (\varepsilon,\varepsilon{+}2,\varepsilon{+}1)_{\rm up},\qquad
  (\varepsilon,\varepsilon{+}1,\varepsilon{+}2)_{\rm down},\qquad \varepsilon\equiv\varepsilon(\bm r).
  \label{eq:triangles}
\end{equation}

Now we discuss why the scalar-chirality coupling contributes nothing to the quadratic Hamiltonian of any three-sublattice state. By inserting
Eq.~\eqref{eq:hp} in the chiral term and using cyclic invariance of the triple product, the
quadratic part of a single triangle is
\begin{equation}
  X^{(2)}_{ijk}=-S^{2}\chi^{(0)}_{ijk}\!\!\sum_{l\in\{i,j,k\}}\!\!
      a^{\dagger}_la^{\phantom{\dagger}}_l
   +\frac{S^{2}}{2}\sum_{\rm cyc}\bm n_i\!\cdot\!(\bm\xi_j\times\bm\xi_k),
  \label{eq:chi-quad}
\end{equation}
where $\chi^{(0)}_{ijk}=\bm n_i\!\cdot\!(\bm n_j\times\bm n_k)$ and the second
sum runs over the three cyclic permutations of $(i,j,k)$. The two families in Eq.~\eqref{eq:chi-quad} vanish for different reasons.
 
\paragraph*{Bond terms.} Choose a nearest-neighbour bond $\langle p,q\rangle$ in
the second family. It belongs to exactly two triangles, one upward and one
downward. The two triangles lie on opposite sides of the bond, so counterclockwise traversal runs the bond in
opposite directions. The two
contributions to Eq.~\eqref{eq:chi-quad} are therefore
\begin{equation}
  \frac{S^{2}}{2}\,\bm n_{\varepsilon''}\!\cdot\!
    \bigl[\bm\xi_p\times\bm\xi_q+\bm\xi_q\times\bm\xi_p\bigr]=0,
  \label{eq:bond-pair}
\end{equation}
an operator identity that holds bond by bond regardless of the values of the $\bm n_\varepsilon$.
 
\paragraph*{Vertex terms.} Fix instead a site $l$ on sublattice $\varepsilon$.
It is shared by six triangles, three upward and three downward, whose classical
chiralities are $\mp\chi_0$ by Eq.~\eqref{eq:triangles}, with
$\chi_0=\bm n_\varepsilon\!\cdot\!(\bm n_{\varepsilon+1}\times
\bm n_{\varepsilon+2})$. The coefficient of
$a^{\dagger}_la^{\phantom{\dagger}}_l$ in the first family of
Eq.~\eqref{eq:chi-quad} is thus
\begin{equation}
  -S^{2}\!\!\sum_{\langle ijk\rangle\ni l}\!\!\chi^{(0)}_{ijk}
  =-S^{2}\bigl[3(-\chi_0)+3(+\chi_0)\bigr]=0.
  \label{eq:vertex-sum}
\end{equation}
 
The same two countings applied one order lower show that the classical
[$\mathcal O(S^{3})$] and linear [$\mathcal O(S^{5/2})$] contributions of
$H_\chi$ vanish as well, so
\begin{equation}
  H^{(0)}_\chi=H^{(1)}_\chi=H^{(2)}_\chi=0,
  \label{eq:chi-zero}
\end{equation}
and hence $A_\chi(\bm k)=B_\chi(\bm k)=0$ for every $\bm k$ and every $B_z$.
The cancellation
therefore holds for every member of the three-sublattice manifold. The first nonzero contribution of the chirality term is the three-magnon vertex
$\propto J_\chi S^{3/2}\,\bm\xi_i\!\cdot\!(\bm\xi_j\times\bm\xi_k)$.

\subsection{Quantum order by disorder in the AFM phase}\label{supp:sub8}
\label{sec:afm-qobd}

\paragraph*{Classical degeneracy.}
Consider an arbitrary three-sublattice state, $\bm S_i=S\bm n_{\varepsilon(i)}$,
with three unit vectors $\bm n_A,\bm n_B,\bm n_C$ on the sublattices of
Eq.~\eqref{eq:sublabel}. There are three bonds per site, each joining two
different sublattices, so the exchange energy per site is
$JS^2(\bm n_A\!\cdot\!\bm n_B+\bm n_B\!\cdot\!\bm n_C+\bm n_C\!\cdot\!\bm n_A)$.
The chiral energy vanishes identically: by Eq.~\eqref{eq:triangles}, an up and
a down triangle visit the same three directions in opposite cyclic order, so
their triple products cancel in pairs (Sec.~\ref{sec:bdg-chi}). With the total spin of a triangle,
\begin{equation}
 \bm N=\bm n_A+\bm n_B+\bm n_C,
 \label{eq:qobd-L}
\end{equation}
and $\bm n_A\!\cdot\!\bm n_B+\bm n_B\!\cdot\!\bm n_C+\bm n_C\!\cdot\!\bm n_A
=\tfrac12(|\bm N|^2-3)$, the energy per site is
\begin{equation}
 E_3=\frac{JS^2}{2}\left(|\bm N|^2-3\right)-\frac S3\,\bm B\cdot\bm N .
 \label{eq:qobd-E3}
\end{equation}
The energy depends
on the three spins only through their sum. For $J>0$ it is minimized by
\begin{equation}
 \bm N=\frac{\bm B}{3JS}=3b\,\hat{\bm z},\qquad
 b\equiv\frac{B_z}{B_c},\qquad B_c=9JS=\tfrac92|\cos\varphi|,
 \label{eq:qobd-constraint}
\end{equation}
with $E_3=-\tfrac32JS^2-B_z^2/(18J)$, reproducing $E_{\rm CAFM}$ of
Eq.~\eqref{eq:E_CAFM}. Any three unit vectors that add up to
$3b\hat{\bm z}$ form a classical ground state.

To describe these states, we write the three spin directions in Cartesian components,
\begin{equation}
 \bm n_a=\bigl(\rho_a\cos\alpha_a,\ \rho_a\sin\alpha_a,\ z_a\bigr),\qquad
 \rho_a=\sqrt{1-z_a^2},\qquad a=A,B,C,
 \label{eq:qobd-manifold}
\end{equation}
where $z_a$ is the component along the field, and $\rho_a$ and $\alpha_a$ are the length and the azimuth of the
in-plane part. The condition $\bm N=3b\hat{\bm z}$ then says two things. The components along the field add up to
$3b$, $z_A+z_B+z_C=3b$, and the three in-plane parts add up to zero, so they form a closed triangle with sides
$\rho_A$, $\rho_B$ and $\rho_C$. Hence $z_A$ and $z_B$ can be chosen freely, as long as the three lengths $\rho_a$ obey
the triangle inequality. Then $z_C=3b-z_A-z_B$, and the triangle fixes the azimuths $\alpha_a$ up to a common rotation
about the field and a mirror image.

At $B_z=0$ the solutions are the $120^\circ$ states with the spin plane in any orientation, all related by global
rotations. For $0<b<1$ the field leaves only the rotation about $\hat{\bm z}$ as an exact symmetry, but the ground states
still form a two-parameter family, labelled by $(z_A,z_B)$; this extra degeneracy is accidental.
Table~\ref{tab:afm-states} lists its named members. The umbrella has $z_A=z_B=z_C=b$ and an equilateral in-plane
triangle. In the coplanar states the triangle is flat, so the three spins lie in one plane that contains the field:
the Y state ($b\le\tfrac13$), the UUD state ($b=\tfrac13$, the only collinear member) and the V state
($b\ge\tfrac13$). A further coplanar member, the inverted Y, has $\bm n_A=+\hat{\bm z}$ and $z_B=z_C=(3b-1)/2$.
All members have the same classical energy $E_3$ and the same classical magnetization $M_z^{\rm cl}=Sb$.

\begin{table}[!htbp]
 \centering
 \footnotesize\setlength{\tabcolsep}{3pt}\renewcommand{\arraystretch}{1.3}
 \begin{tabular}{llccc}
 \hline
 State & $b$ & $\bm n_A$ & $\bm n_B$ & $\bm n_C$ \\
 \hline
 $120^\circ$ & $0$ & $\hat{\bm x}$ & $\bm e_+$ & $\bm e_-$ \\
 umbrella & $(0,1)$ & $\rho\hat{\bm x}+b\hat{\bm z}$ & $\rho\bm e_++b\hat{\bm z}$ & $\rho\bm e_-+b\hat{\bm z}$ \\
 Y & $(0,\tfrac13]$ & $-\hat{\bm z}$ & $s_Y\hat{\bm x}+c_Y\hat{\bm z}$ & $-s_Y\hat{\bm x}+c_Y\hat{\bm z}$ \\
 UUD & $\tfrac13$ & $-\hat{\bm z}$ & $\hat{\bm z}$ & $\hat{\bm z}$ \\
 V & $[\tfrac13,1)$ & $-s_A\hat{\bm x}+c_A\hat{\bm z}$ & $\tfrac{s_A}{2}\hat{\bm x}+c_V\hat{\bm z}$ & $\tfrac{s_A}{2}\hat{\bm x}+c_V\hat{\bm z}$ \\
 \hline
 \end{tabular}
 \caption{Sublattice spin directions $\bm n_A$, $\bm n_B$, $\bm n_C$ (unit vectors, field along
 $\hat{\bm z}$) of the named members of the classical three-sublattice manifold at reduced field $b=B_z/B_c$, with
 $\bm e_\pm=\bigl(-\tfrac12,\pm\tfrac{\sqrt3}{2},0\bigr)$. All
 satisfy $\bm n_A+\bm n_B+\bm n_C=3b\,\hat{\bm z}$ and have the same classical energy, Eq.~\eqref{eq:qobd-E3}. Here
 $\rho=\sqrt{1-b^2}$; $c_Y=(1+3b)/2$ and $s_Y=\sqrt{1-c_Y^2}=\tfrac{\sqrt3}{2}\sqrt{(1-3b)(1+b)}$; $c_A=(3b^2-1)/(2b)$,
 $s_A=\sqrt{1-c_A^2}=\sqrt{(9b^2-1)(1-b^2)}/(2b)$ and $c_V=(3b^2+1)/(4b)$. The $120^\circ$ state lies in the $xy$ plane, the
 Y and V states in the $xz$ plane, which contains the field. In the Y state $\bm n_A$ is antiparallel to the field and
 $\bm n_B$, $\bm n_C$ are mirror images; as $b\to\tfrac13$ they close onto $+\hat{\bm z}$ and the state becomes UUD. In the V
 state $\bm n_B=\bm n_C$, and $\bm n_A$ turns from $-\hat{\bm z}$ at $b=\tfrac13$ to $+\hat{\bm z}$ at saturation. On the
 plateau selected by order by disorder, $b_L<b<b_U$ [Eq.~\eqref{eq:afm-qobd-plateau}], the state stays collinear UUD. At
 $b=0$ the Y state is the $120^\circ$ state rotated into the $xz$ plane.}
 \label{tab:afm-states}
\end{table}

\paragraph*{Lifting degeneracy by zero-point fluctuations.}
Quantum fluctuations select among degenerate classical states through their
harmonic zero-point energy~\cite{afmQOBDHenley1989}. For a classical ground
state with quadratic Hamiltonian Eq.~\eqref{eq:H2}, the zero-point correction
per site is
\begin{equation}
 E_1=\frac{1}{3N_k}\sum_{\bm k\in{\rm MBZ}}\frac12
 \Bigl[\sum_{\nu=1}^{3}\omega_\nu(\bm k)-{\rm Tr}\,A(\bm k)\Bigr]
 \equiv JS\,f(b;z_A,z_B),
 \label{eq:qobd-e1}
\end{equation}
where the factor $1/3$ converts the three-site magnetic cell to energy per
site. Because $J_\chi$ drops out of the quadratic Hamiltonian of every
three-sublattice state [Eq.~\eqref{eq:chi-zero}], and the remaining exchange
and Zeeman blocks scale as $JS$ at fixed $b$, the dimensionless function $f$
depends only on $b$ and on the position $(z_A,z_B)$ on the manifold. 

\begin{figure}
 \centering
 \includegraphics[width=0.8\textwidth]{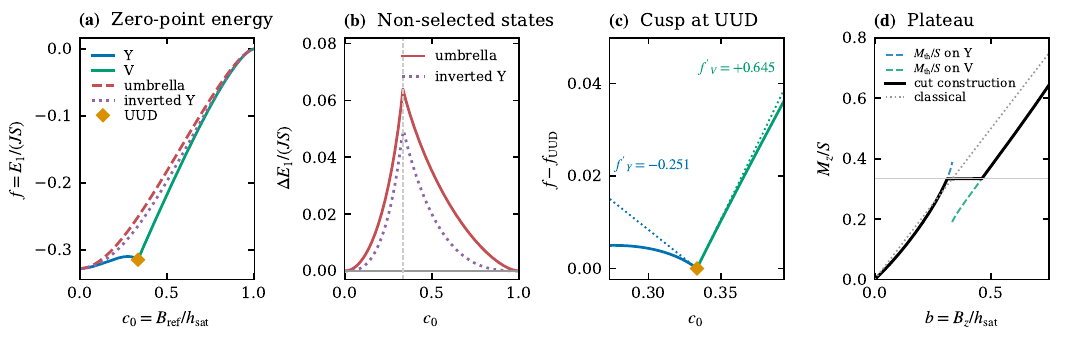}
 \caption{\textbf{Magnon zero-point energy and the appearance of the UUD plateau.}
 (a) Zero-point energy $f=E_1/(JS)$, Eq.~\eqref{eq:qobd-e1}, of the Y, V, umbrella and inverted-Y
 branches and of UUD versus the reference field $c_0$.
 (b) Penalty of the umbrella and of the inverted Y relative to the selected
 Y/UUD/V state.
 (c) Cusp of $f$ at UUD; dotted lines have the one-sided slopes of
 Eq.~\eqref{eq:qobd-cusp}.
 (d) Magnetization, Eq.~\eqref{eq:qobd-Mth}, on the Y and V
 branches (dashed), the magnetization-cut curve with its plateau
 [Eq.~\eqref{eq:afm-qobd-plateau}] and the classical magnetization (dotted straight line).}
 \label{fig:qobd-selection}
\end{figure}

Evaluation of $f$ over the manifold shows that at every field its minimum lies on the coplanar states [see also Fig.~\ref{fig:qobd-selection}(a),(b)].
At $B_z=0$ all candidates
coincide, because they are related by a global rotation. The selection in the
AFM phase is 
\begin{equation}
 0<b<\tfrac13:\ \text{Y},\qquad b=\tfrac13:\ \text{UUD},\qquad
 \tfrac13<b<1:\ \text{V},
 \label{eq:qobd-selection}
\end{equation}
with the plateau window derived below, in agreement with the large-$S$ analysis of the triangular Heisenberg
antiferromagnet~\cite{afmQOBDChubukov1991,afmQOBDColetta2016}. 

\paragraph*{The UUD plateau.}
Selection at the single reference point $b=1/3$ would give UUD only at one
field. The collinear state in fact occupies a finite field interval, because
$f$ has a cusp there. Approaching UUD along the Y and V branches gives
different one-sided slopes [Fig.~\ref{fig:qobd-selection}(c)],
\begin{equation}
 f'_Y\!\left(\tfrac13^-\right)=-0.251,\qquad
 f'_V\!\left(\tfrac13^+\right)=+0.645 .
 \label{eq:qobd-cusp}
\end{equation}
The selected
zero-point energy therefore has a downward-pointing kink, a local minimum, at
the collinear state.

As a consequence of the kink in the $E_1$ spin-wave energy as a function of the field, the magnetization displays a discontinuity at $H =B_c/3$. As a result, there is a negative jump in the magnetization that happens as the field is increased above $B_c/3$. This nonmonotonous behavior of the magnetization is nonphysical and it stems as an artifact of the harmonic truncation of the $1/S$ expansion.

We use instead the nonlinear
magnetization-cut construction of Ref.~\cite{afmQOBDColetta2016} that effectively calculates the plateau without the technical complexity of the beyond-LSWT calculations.
Differentiating the selected branch energy gives the thermodynamic
magnetization
\begin{equation}
 M_z=Sb-\frac{f'(b)}{9},
 \label{eq:qobd-Mth}
\end{equation}
which includes the leading quantum canting of the sublattices. Its
intersections with $S/3$ [Fig.~\ref{fig:qobd-selection}(d)],
\begin{equation}
 b_L-\frac{f'_Y(b_L)}{9S}=\frac13,\qquad
 b_U-\frac{f'_V(b_U)}{9S}=\frac13,
 \label{eq:qobd-cut}
\end{equation}
gives a flat $M_z=S/3$ segment that makes the magnetization monotonic. At
$S=\tfrac12$,
\begin{equation}
 b_L=0.311,\qquad b_U=0.460.
 \label{eq:afm-qobd-plateau}
\end{equation}
 
In absolute units the plateau lines are
$B_{L,U}(\varphi)=b_{L,U}\,\tfrac92|\cos\varphi|$, and they divide the canted $120^\circ$ region of the phase diagram into
its Y, UUD and V parts, shown in Fig.~\ref{fig:afm-OBD}(a).

\begin{figure}
 \centering
 \includegraphics[width=0.7\textwidth]{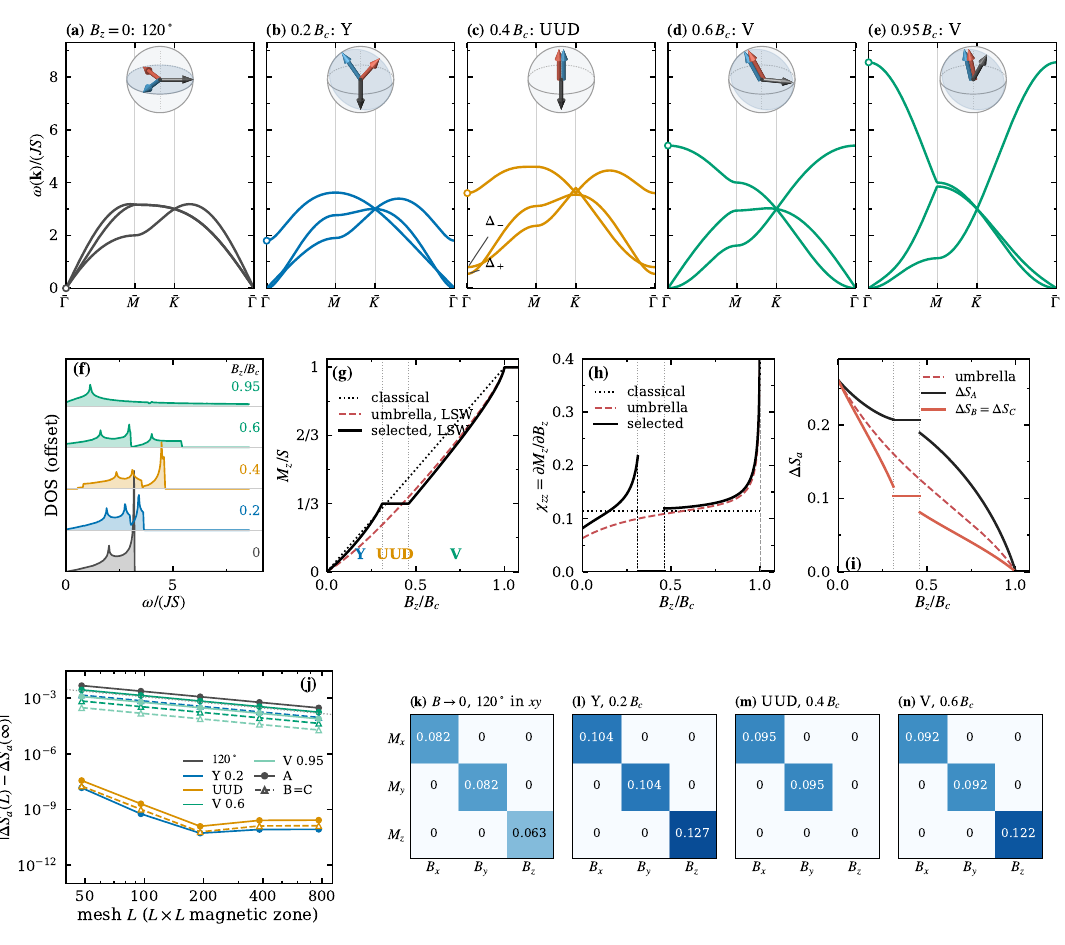}
 \caption{\small \textbf{Magnons and magnetic response of the $120^\circ$
 antiferromagnet at $\varphi=2.9$}, following the states selected by quantum order
 by disorder (Sec.~\ref{sec:afm-qobd}). Dotted vertical lines in (g)--(i) mark the plateau
 edges $b_L$ and $b_U$ that separate the Y, UUD and V states.
 (a)--(e) Magnon bands at $B_z/B_c=0$ ($120^\circ$), $0.2$ (Y), $0.4$ (UUD),
 $0.6$ and $0.95$ (V), in units of $JS=0.485$; open circles mark the Larmor
 energy $\omega(\bar\Gamma)=B_z$. All bands are harmonic. In (b), (d) and (e) the
 accidental zero mode at $\bar\Gamma$ is therefore gapless and quadratic; magnon interactions
 gap it at order $1/S$~\cite{afmQOBDRau2018,afmQOBDZhitomirsky2012}. In (c) the zone-center
 gaps $\Delta_\pm$ are those of Eq.~\eqref{main:eq-uud-gaps}.
 (f) Normalized magnon densities of states at the same fields, with offsets.
 (g) Magnetization: classical (dotted), linear spin waves (LSW) on the
 umbrella branch (dashed) and on the selected states (solid), with the UUD
 plateau $M_z=S/3$ [Eq.~\eqref{eq:afm-qobd-plateau}].
 (h) Longitudinal susceptibility $\chi_{zz}=\partial M_z/\partial B_z$ for the
 same three cases; $\chi_{zz}=0$ on the plateau.
 (i) Zero-point spin reduction $\Delta S_a$ of the selected states, resolved
 by sublattice ($A$ is the spin that is antiparallel to the field in Y and
 UUD and the unpaired spin in V; $\Delta S_B=\Delta S_C$), compared with the
 umbrella (dashed).
 (j) Convergence of $\Delta S_a$ with the linear size $L$ of the
 magnetic-zone mesh, relative to the extrapolated value.
 (k)--(n) Susceptibility tensors $\chi_{ab}$ of the selected
 states; the classical value is $\chi_{ab}=\delta_{ab}/(9J)=0.114\,\delta_{ab}$.}
 \label{fig:afm120-summary}
\end{figure}

\subsection{Quantum zero-point reduction of the spin moment }\label{supp:sub7}
\label{sec:zero_point_reduction}

Classically, each moment is a vector of length $S$ along its axis $\bm n_i$,
and the ordered moment is $S$. However, no classical three-sublattice state
(the $120^\circ$, Y, UUD or V state alike) is an eigenstate of
$H$, and the spin transverse components $\bm S_i\!\cdot\!\bm e^{(1)}_i$ and
$\bm S_i\!\cdot\!\bm e^{(2)}_i$ do not commute, so even at $T=0$ the spins
fluctuate about their classical directions. In the language of Eq.~\eqref{eq:hp}, the ground state of
$H_2$ is the vacuum of the Bogoliubov quasiparticles $b_i$ rather than of the
original bosons $a_i$: therefore whenever $B(\bm k)\neq0$, $H_2$ contains anomalous pair terms
$a^{\dagger}_{\bm k}a^{\dagger}_{-\bm k}+{\rm h.c.}$, and the state
annihilated by every $b$ is a superposition of $a$-pairs with
$\langle a^{\dagger}_ia^{\phantom{\dagger}}_i\rangle\neq0$. Since
$\bm S_i\!\cdot\!\bm n_i=S-a^{\dagger}_ia^{\phantom{\dagger}}_i$ is an operator
identity, each moment is shortened along its own axis by
\begin{equation}
  \Delta S_i=\langle a^{\dagger}_ia^{\phantom{\dagger}}_i\rangle ,
  \label{eq:dS-def}
\end{equation}

the zero-point reduction of the ordered moment, which a diffraction experiment
sees as a Bragg intensity below the classical value. In a field the moments
are canted, and the same reduction reaches the magnetisation, though only
through a projection. The moment on site $i$ is $(S-\Delta S_i)\,\bm n_i$, and
only its component along the field, $(S-\Delta S_i)\cos\theta_i$ with
$\cos\theta_i=\bm n_i\!\cdot\!\hat{\bm z}$, contributes to $M_z$. Averaged over
sites,
\begin{equation}
  M_z=\frac1N\sum_i\bigl(S-\Delta S_i\bigr)\cos\theta_i ,
  \label{eq:Mz-def}
\end{equation}
and with $M_z^{\rm cl}=\frac{S}{N}\sum_i\cos\theta_i$ for the classical value,
the reduction of the magnetisation is
\begin{equation}
  \Delta M_z\equiv M_z^{\rm cl}-M_z=\frac1N\sum_i\Delta S_i\cos\theta_i .
  \label{eq:dMz-def}
\end{equation}
Each site contributes its own depletion weighted by the cosine of its canting
angle. For a
ferromagnet, where $B(\bm k)=0$ and the classical state is exact, the reduction
vanishes identically; for an antiferromagnet it is the leading quantum
correction.

\FloatBarrier
\section{Magnons and response of the tetrahedral phase}
\label{sec:tetrahedral-magnons}

The tetrahedral phase has a four-site magnetic unit cell, with one spin
direction at each vertex of a regular tetrahedron. Like the cubic phase,
it has negative scalar chirality on both up and down triangles, so the
chiral coupling contributes to the classical energy and to the quadratic
magnon Hamiltonian.

\subsection{Magnetic cell and zero-field texture}\label{supp:sub9}
Throughout this section we adopt:
\begin{equation}
 \varphi=1.70,\qquad
 J=-\cos\varphi=0.129,\qquad
 J_\chi=\sin\varphi=0.992 .
 \label{eq:tet-parameters}
\end{equation}
This point lies inside the zero-field tetrahedral window
$\pi/2<\varphi<\pi-\arctan(3\sqrt3/8)=2.566$ of
Sec.~\ref{subsec:Reference states}, and below the triple point
$\varphi_t=1.826$ at which the tetrahedral--ferromagnetic field of
Eq.~\eqref{eq:Ctet critical values} meets the canted-$120^\circ$ saturation
field $\tfrac92|\cos\varphi|$.
The exchange is antiferromagnetic, while the positive chiral coupling
favors negative scalar chirality.

The magnetic translations are
\begin{equation}
 \bm A_1=2\bm a_1,\qquad \bm A_2=2\bm a_2 .
 \label{eq:tet-cell}
\end{equation}
Both have length $2a$, and the magnetic cell has four times the area of the
structural cell. Its reciprocal vectors are
\begin{equation}
 \bm B_1=\frac\pi a\left(1,-\frac1{\sqrt3}\right),\qquad
 \bm B_2=\frac\pi a\left(0,\frac2{\sqrt3}\right).
 \label{eq:tet-reciprocal}
\end{equation}
The magnetic Brillouin zone is therefore a regular hexagon with one-quarter
the area of the structural zone. We plot the dispersion along
$\bar\Gamma\!\to\!\bar M\!\to\!\bar K\!\to\!\bar\Gamma$,
where $\bar M=\bm B_1/2$ and $\bar K=(2\bm B_1+\bm B_2)/3$.

Choose one tetrahedral vertex along $+z$ and write the directions as
\begin{equation}
 \bm n_0=\hat{\bm z},\qquad
 \bm n_{j+1}=s\bm R_j+c\hat{\bm z},\quad j=0,1,2,\qquad
 \bm R_j=\left(\cos\frac{2\pi j}{3},
                   \sin\frac{2\pi j}{3},0\right),\qquad
 c=\cos\theta,\quad s=\sin\theta .
 \label{eq:tet-texture}
\end{equation}
The four basis sites $\bm r_\alpha=l_\alpha\bm a_1+w_\alpha\bm a_2$
carry these directions in the order
\begin{equation}
 \begin{array}{c|c|c}
 \alpha&(l_\alpha,w_\alpha)&\bm n_\alpha\\ \hline
 0&(0,0)&\hat{\bm z}\\
 1&(0,1)&s\bm R_0+c\hat{\bm z}\\
 2&(1,0)&s\bm R_1+c\hat{\bm z}\\
 3&(1,1)&s\bm R_2+c\hat{\bm z}
 \end{array}
 \label{eq:tet-basis}
\end{equation}
At zero field, $c=-1/3$ and $s=2\sqrt2/3$. Every pair of distinct
directions has the same scalar product, and the texture satisfies
\begin{equation}
 \bm n_\alpha\cdot\bm n_\beta=-\tfrac13\quad(\alpha\ne\beta),\qquad
 \sum_{\alpha=0}^3\bm n_\alpha=0,\qquad
 \frac14\sum_\alpha\bm n_\alpha\bm n_\alpha^{\mathsf T}
       =\frac13\mathbb I,\qquad
 \chi_\triangle^{(0)}
 =\bm n_i\cdot(\bm n_j\times\bm n_k)=-\frac4{3\sqrt3}.
 \label{eq:tet-invariants}
\end{equation}
There are three bonds and two elementary triangles per site, giving
\begin{equation}
 E_{\rm tet}(0)=-JS^2-\frac8{3\sqrt3}J_\chi S^3
              =-0.223 ,
 \label{eq:tet-energy-zero}
\end{equation}
which is Eq.~\eqref{eq:E_tet} evaluated at this $\varphi$.
Each of the eight oriented triangles in the magnetic cell subtends a solid
angle $-\pi$. Their sum divided by $4\pi$ gives the zero-field topological
charge $Q=-2$ per magnetic cell.

\subsection{Canting in the magnetic field}\label{supp:sub10}
For $\bm B=B_z\hat{\bm z}$, the field-selected tetrahedral branch retains
Eqs.~\eqref{eq:tet-texture} and \eqref{eq:tet-basis}, with a single
field-dependent $c$. Substituting this texture into the Hamiltonian gives
the energy per site
\begin{equation}
 E(c;B_z)=\frac{3JS^2}{4}(3c^2+2c-1)
 -\frac{3\sqrt3J_\chi S^3}{4}(1-c)^2(1+c)
 -\frac{B_zS}{4}(1+3c),
 \label{eq:tet-energy-angle}
\end{equation}
which coincides with Eq.~\eqref{eq:E_Ctet}.
The six triangles containing the $+z$ sublattice have chirality
$-\sqrt3(1-c^2)/2$, while the two containing only tilted spins have
$3\sqrt3c(1-c^2)/2$. These coincide at zero field but evolve differently
as the three tilted spins move toward the field axis.

The stationarity condition $\partial E/\partial c=0$ becomes
\begin{equation}
 B_z=(1+3c)\left[2JS+\sqrt3J_\chi S^2(1-c)\right].
 \label{eq:tet-canting}
\end{equation}
We select the solution connected continuously to $c=-1/3$ at zero field;
it is also stationary against independent transverse variations of all four
spins. As a metastable state this branch would continue to a fold at
$B_z=(\sqrt3|\cos\varphi|+\sin\varphi)^2/(\sqrt3\sin\varphi)=0.859$.
Its classical magnetization is
\begin{equation}
 M_z^{\rm cl}(B_z)=-\frac{dE_{\rm tet}}{dB_z}
                 =\frac S4(1+3c).
 \label{eq:tet-Mclassical}
\end{equation}
Thus the curvature of the magnetization follows directly from the
nonlinear relation between $c$ and $B_z$.

The fully polarized state has $E_{\rm FM}=3JS^2-B_zS$.
On the stationary tetrahedral branch their energy difference reduces to
\begin{equation}
 E_{\rm tet}-E_{\rm FM}
 =\frac{3S}{4}(1-c)^2
          \left(2\sqrt3J_\chi S^2c-3JS\right).
 \label{eq:tet-energy-difference}
\end{equation}
The phase transition therefore occurs at
\begin{equation}
 \begin{gathered}
 c_c=\frac{\sqrt3J}{2J_\chi S}=0.225,\qquad
 B_c=\sqrt3J_\chi S^2+5JS+\frac{9J^2}{4\sqrt3J_\chi}
     =0.773,\\
 M_z^{\rm cl}(B_c^-)=0.209,\qquad M_z^{\rm FM}=0.5,\qquad
 \Delta M_z^{\rm cl}=0.291 .
 \end{gathered}
 \label{eq:tet-crossing}
\end{equation}

\subsection{Local-frame expansion and the surviving chiral terms}\label{supp:sub11}

For an exchange bond, the normal and anomalous coefficients are
\begin{equation}
 t^J_{pq}=\frac{JS}{2}\bm u_p\cdot\bm u_q^*,\qquad
 \Delta^J_{pq}=\frac{JS}{2}\bm u_p\cdot\bm u_q,
 \label{eq:tet-exchange-bond}
\end{equation}
and each endpoint receives the diagonal contribution
$-JS\bm n_p\cdot\bm n_q$. Writing
$\bm\xi_i=\bm u_i^*a_i+\bm u_i a_i^\dagger$, the quadratic part of the
spin triple product on a counterclockwise triangle is
\begin{equation}
 X^{(2)}_{pqr}
 =-S^2\chi^{(0)}_{pqr}\sum_{\ell=p,q,r}a_\ell^\dagger a_\ell
  +\frac{S^2}{2}\sum_{\rm cyc}
                  \bm n_r\cdot(\bm\xi_p\times\bm\xi_q).
 \label{eq:tet-chiral-quadratic}
\end{equation}
Each cyclic edge consequently contributes
\begin{equation}
 t^\chi_{pq;r}
   =\frac{J_\chi S^2}{2}\bm n_r\cdot(\bm u_p\times\bm u_q^*),\qquad
 \Delta^\chi_{pq;r}
   =\frac{J_\chi S^2}{2}\bm n_r\cdot(\bm u_p\times\bm u_q),
 \label{eq:tet-chiral-bond}
\end{equation}
while each vertex receives $-J_\chi S^2\chi^{(0)}_{pqr}$.

For the regular zero-field tetrahedron, the two triangles sharing a bond
can be combined explicitly. If they are traversed as $(p,q,r)$ and
$(q,p,\ell)$, their opposite directions obey
$\bm n_r-\bm n_\ell=-\sqrt3(\bm n_p\times\bm n_q)$.
The total bond coefficients simplify to
\begin{equation}
 t_{pq}=\frac S2\left(J-\frac{4J_\chi S}{\sqrt3}\right)
                   \bm u_p\cdot\bm u_q^*,\qquad
 \Delta_{pq}=\frac S2\left(J+\frac{2J_\chi S}{\sqrt3}\right)
                   \bm u_p\cdot\bm u_q,
 \label{eq:tet-bond-simplified}
\end{equation}
and the onsite number-operator coefficient is
\begin{equation}
 A_{ii}^{(0)}=2JS+\frac{8J_\chi S^2}{\sqrt3}.
 \label{eq:tet-onsite}
\end{equation}
The chiral terms therefore survive at harmonic order and modify hopping
and pairing differently. In a field the tetrahedron is distorted, and we use
the general triangle expressions instead of the zero-field simplification.

\section{Magnons and response of the cubic phase}
\label{sec:cubic-magnons}
\noindent{\footnotesize\hyperref[supp:contents]{$\uparrow$\,Contents}}\par
The cubic phase has a twelve-site magnetic unit cell but only eight distinct
spin directions. The name comes from the cube those directions trace out in
spin space. What separates this
texture from the three-sublattice umbrella is that the scalar chirality has
the same sign on up and down triangles, so the chiral coupling contributes to
the classical energy and to the quadratic magnon Hamiltonian alike. In what
follows we first fix the texture and its canting in a field, then set up the
spin-wave Hamiltonian and use its eigenvectors to obtain the magnetization
and the susceptibility.

\subsection{Magnetic cell and zero-field texture}\label{supp:sub15}
Throughout this section we take
\begin{equation}
 \varphi=1.52,\qquad
 J=-\cos\varphi=-0.051,\qquad
 J_\chi=\sin\varphi=0.999 .
 \label{eq:cube-parameters}
\end{equation}
The nearest-neighbor exchange is therefore ferromagnetic, while the positive
chiral coupling favors negative scalar chirality. This point lies inside the
zero-field cubic window $1.430\lesssim\varphi\le\pi/2$ of the classical phase
diagram of Sec.~\ref{sec:skyrmion crystal ansatz}, and at this $\varphi$ the
cubic state is the lowest-energy candidate from $B_z=0$ up to its first-order
crossing with the polarized state, with no intervening texture.

The magnetic translations are
\begin{equation}
 \bm A_1=2\bm a_1+2\bm a_2,\qquad
 \bm A_2=-2\bm a_1+4\bm a_2 .
 \label{eq:cube-cell}
\end{equation}
Both have length $2\sqrt3\,a$, and the magnetic unit cell is twelve times larger than the structural unit cell. The reciprocal vectors, fixed by
$\bm B_i\cdot\bm A_j=2\pi\delta_{ij}$, are
\begin{equation}
 \bm B_1=\frac{2\pi}{3a}(1,0),\qquad
 \bm B_2=\frac{\pi}{3a}(-1,\sqrt3).
 \label{eq:cube-reciprocal}
\end{equation}
The magnetic Brillouin zone is a regular hexagon with one-twelfth the area of
the structural zone. We plot the bands along
$\bar\Gamma\!\to\!\bar M\!\to\!\bar K\!\to\!\bar\Gamma$,
with $\bar M=\bm B_1/2$ and $\bar K=(2\bm B_1+\bm B_2)/3$.

It is convenient to orient spin space so that a body diagonal of the cube
lies along $z$. With the three in-plane unit vectors
\begin{equation}
 \bm R_j=\left(\cos\frac{2\pi j}{3},
               -\sin\frac{2\pi j}{3},0\right),\qquad j=0,1,2,
 \label{eq:cube-R}
\end{equation}
we define two families of directions,
\begin{equation}
 \bm n_j^{(a)}=s_a\bm R_j+c_a\hat{\bm z},\qquad
 \bm n_j^{(b)}=-s_b\bm R_j+c_b\hat{\bm z},\qquad
 c_\nu=\cos\theta_\nu,\quad s_\nu=\sin\theta_\nu .
 \label{eq:cube-texture}
\end{equation}
The twelve basis sites $\bm r_\alpha=l_\alpha\bm a_1+w_\alpha\bm a_2$
and the direction assigned to each are
\begin{equation}
 \begin{array}{c|c|c@{\qquad}c|c|c}
 \alpha&(l_\alpha,w_\alpha)&\bm n_\alpha&
 \alpha&(l_\alpha,w_\alpha)&\bm n_\alpha\\ \hline
 0&(0,0)&\bm n_0^{(a)}&6&(-1,4)&+\hat{\bm z}\\
 1&(0,1)&\bm n_1^{(b)}&7&(1,1)&\bm n_2^{(a)}\\
 2&(0,2)&\bm n_0^{(b)}&8&(1,2)&+\hat{\bm z}\\
 3&(0,3)&\bm n_1^{(a)}&9&(1,3)&\bm n_2^{(b)}\\
 4&(0,4)&\bm n_0^{(b)}&10&(-1,2)&-\hat{\bm z}\\
 5&(0,5)&\bm n_1^{(b)}&11&(-1,3)&\bm n_2^{(b)}
 \end{array}
 \label{eq:cube-basis}
\end{equation}
At zero field, $c_a=1/3$, $c_b=-1/3$, and $s_a=s_b=2\sqrt2/3$, so the
directions are a global rotation of $(\pm1,\pm1,\pm1)/\sqrt3$. Four of the
cube's vertices appear once and their four antipodes twice, which is how the
twelve sites come to share only eight directions.

The basis directions satisfy
\begin{equation}
 \sum_{\alpha=0}^{11}\bm n_\alpha=0,\qquad
 \frac1{12}\sum_\alpha\bm n_\alpha\bm n_\alpha^{\mathsf T}
       =\frac13\mathbb I,\qquad
 \langle\bm n_i\cdot\bm n_j\rangle_{\langle ij\rangle}=\frac19,
 \qquad
 \chi^{(0)}_\triangle
   \equiv\bm n_i\cdot(\bm n_j\times\bm n_k)
   =-\frac4{3\sqrt3}.
 \label{eq:cube-invariants}
\end{equation}
With three bonds and two elementary triangles per site, the zero-field
classical energy density is
\begin{equation}
 E_{\rm cub}(B_z=0)=\frac13 JS^2
             -\frac8{3\sqrt3}J_\chi S^3
             =-0.196 .
 \label{eq:cube-energy-zero}
\end{equation}
Summing the oriented solid angle of every triangle and dividing by $4\pi$
gives a topological charge of $Q=-2$ per magnetic cell.

\subsection{Canting in the magnetic field}\label{supp:sub16}
The evolution of the cubic state that the field selects keeps the form of
Eqs.~\eqref{eq:cube-texture} and \eqref{eq:cube-basis}. The two polar angles
become functions of $B_z$, while the two $+z$ sites and the single $-z$ site
stay on the field axis. Substituting this texture into Eq.~\eqref{eq:Hparam}
gives the energy per site
\begin{equation}
 \begin{aligned}
 E(\theta_a,\theta_b;B_z)
 ={}&\frac{JS^2}{4}
       \left(2c_a+2s_as_b+4c_ac_b-1+3c_b^2\right)\\
 &+\frac{\sqrt3J_\chi S^3}{4}
       \left[2s_as_b(c_b-1)-(c_a+1)s_b^2\right]\\
 &-\frac{B_zS}{12}\left(3c_a+6c_b+1\right).
 \end{aligned}
 \label{eq:cube-energy-angles}
\end{equation}
The canting angles then follow from their zero-field values by
solving $\partial E/\partial\theta_a=0$ and $\partial E/\partial\theta_b=0$.
We also check the resulting texture for stationarity against all transverse spin variations. The classical magnetization of the branch is
\begin{equation}
 M_z^{\rm cl}(B_z)
 =-\frac{d E_{\rm cub}}{dB_z}
 =\frac{S}{12}\left(3c_a+6c_b+1\right).
 \label{eq:cube-Mclassical}
\end{equation}
It varies nonlinearly with field because the two groups of inclined spins
cant by different amounts.

\subsection{Local-frame expansion and the surviving chiral terms}\label{supp:sub17}

For an exchange bond $\langle p,q\rangle$, the normal and anomalous
off-diagonal coefficients are
\begin{equation}
 t^{J}_{pq}=\frac{JS}{2}\bm u_p\cdot\bm u_q^*,\qquad
 \Delta^{J}_{pq}=\frac{JS}{2}\bm u_p\cdot\bm u_q.
 \label{eq:cube-exchange-bond}
\end{equation}
The same bond adds $-JS\bm n_p\cdot\bm n_q$ to the number-operator
coefficient at both of its end points. The chiral piece is easiest to see after
writing $\bm\xi_i=\bm u_i^*a_i+\bm u_i a_i^\dagger$. For a counterclockwise
triangle $(p,q,r)$ the quadratic part of the spin triple product is
\begin{equation}
 X^{(2)}_{pqr}
 =-S^2\chi^{(0)}_{pqr}
       \sum_{\ell=p,q,r}a_\ell^\dagger a_\ell
  +\frac{S^2}{2}\sum_{\rm cyc}
       \bm n_r\cdot(\bm\xi_p\times\bm\xi_q).
 \label{eq:cube-chiral-quadratic}
\end{equation}
Each cyclic edge $p\to q$ therefore contributes
\begin{equation}
 t^\chi_{pq;r}
   =\frac{J_\chi S^2}{2}
       \bm n_r\cdot(\bm u_p\times\bm u_q^*),\qquad
 \Delta^\chi_{pq;r}
   =\frac{J_\chi S^2}{2}
       \bm n_r\cdot(\bm u_p\times\bm u_q),
 \label{eq:cube-chiral-bond}
\end{equation}
plus their Hermitian conjugates, and each vertex of the triangle picks up the diagonal contribution
$-J_\chi S^2\chi^{(0)}_{pqr}$.

These terms do not cancel between the two triangles that share a bond. If
the two are traversed as $(p,q,r)$ and $(q,p,\ell)$, their combined normal
coefficient is proportional to
$(\bm n_r-\bm n_\ell)\cdot(\bm u_p\times\bm u_q^*)$, and in the cubic
texture the opposite vertices $r$ and $\ell$ generally carry different spin
directions. The six triangles around any site also all share the same
zero-field chirality, so the chiral diagonal contribution comes out to
$+8J_\chi S^2/\sqrt3$ instead of zero. The chiral coupling is thus already
present at the harmonic level; its effect cannot be left to magnon
interactions.

\FloatBarrier
\section{Unrestricted minimization of the skyrmion phases beyond the ansatz}
\label{sec:phase41-unrestricted}

\label{supp:sub22}

We now consider the accuracy of the ansatz phases by freely relaxing all spins in search for a lower energy state compared to the ansatz. The total classical energy and its derivative are
\begin{equation}
 \begin{aligned}
 H_{\rm cl}={}&JS^2\sum_{\langle ij\rangle}\bm n_i\cdot\bm n_j
 +J_\chi S^3\sum_\triangle\chi_{ijk}-B_zS\sum_i n_i^z,\\
 \bm g_i={}&JS^2\sum_{j\in\partial i}\bm n_j
 +J_\chi S^3\sum_{(i,j,k)}\bm n_j\times\bm n_k-B_zS\hat{\bm z},
 \end{aligned}
 \label{eq:p41-gradient}
\end{equation}
with $\chi_{ijk}=\bm n_i\cdot(\bm n_j\times\bm n_k)$ and each incident triangle cyclically
ordered with $i$ first. We minimize with the quasi-Newton method L-BFGS-B~\cite{Byrd1995LBFGSB,Zhu1997LBFGSB},
as implemented in SciPy~\cite{Virtanen2020SciPy}, using these analytic derivatives. Each spin is described by two coordinates of a
local stereographic chart, bounded to $[-1,1]$, and the charts are recentred on the current configuration after every block of
iterations, so the spin length stays fixed and no direction is excluded. The stationarity criterion is
\begin{equation}
 \tau_{\max}=\max_i|\bm n_i\times\bm g_i|\le\epsilon_\tau,
 \label{eq:p41-torque}
\end{equation}
with $\epsilon_\tau=10^{-8}$. Unlike the seeded relaxation of Section \ref{seeded_relaxation}, which relaxes each optimized ansatz once on its own cell and from the exact seed by local field alignment and then reuses the pooled states across the phase diagram grid, here we minimize  at each of nine representative points of Table \ref{tab:p41-points} with a quasi-Newton method from many seeds and cells, including perturbed seeds, supercells, other families and random starts, relaxing every state at the point where it is compared.
At each point the starting configurations include the labeled ansatz on its own cell, both exact and perturbed, and its supercells.
They also include the other labeled families and every family of the competitor set, seeded by their optimized ansatz textures.
Other random and smooth starts fill general cells.
Finally, the best states of every point are transported to every other point, and cells with up to 1300 sites and supercells with up to 2416 sites are included.
In total there are 12{,}966 minimizations on 539 distinct periodic cells. A third of them, mostly random starts in large cells,
did not reach the torque criterion within their iteration limit. 

\begin{figure}[!htbp]
 \centering
 \includegraphics[width=\textwidth]{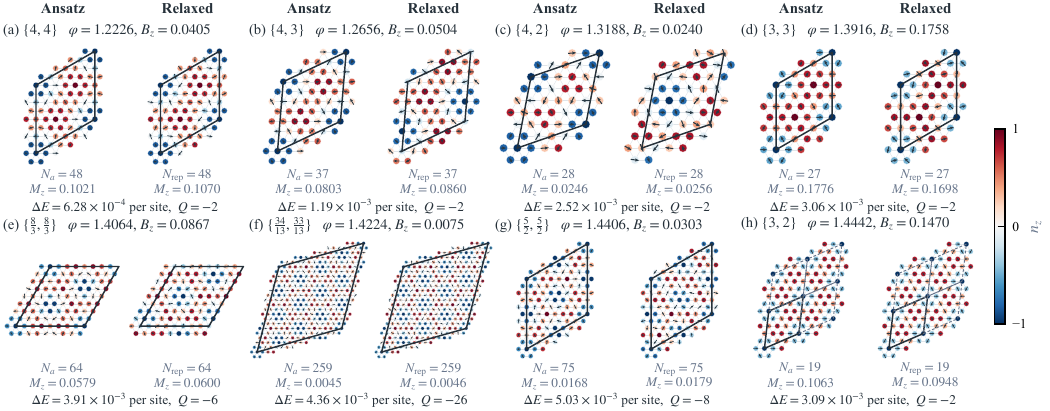}
 \caption{\textbf{Selected skyrmion phases of Fig.~\ref{fig:ansatz_diagram}(b) before and after unrestricted relaxation}, at the
 representative points of Table~\ref{tab:p41-points}. Left: the optimized ansatz on its common-period cell of
 $N_a$ sites; right: the lowest-energy state found by free relaxation over all tested cells,
 which in every case is the relaxed texture on the same cell, with smallest repeating cell $N_{\rm rep}$. The unit cell boundary is shown in solid black. Red and blue encode $n_i^z\in[-1,1]$ and dark arrows show the
 in-plane components. $\Delta E=E_{\rm ansatz}-E_{\rm relaxed}$ is calculated per site. A magnetic cell of $N$ sites can hold several skyrmions, each of charge $-2$, so its total charge is $Q=-2N\cdot n_{sk}$ with $n_{sk}$ is the skyrmion density as defined in Fig.~\ref{fig:ansatz_diagram}(d), e.g.\ $Q=-6$ for the three skyrmions of the 64-site cell.}
 \label{fig:p41-textures}
\end{figure}

\begin{figure}[!htbp]
 \centering
 \includegraphics[width=0.75\textwidth]{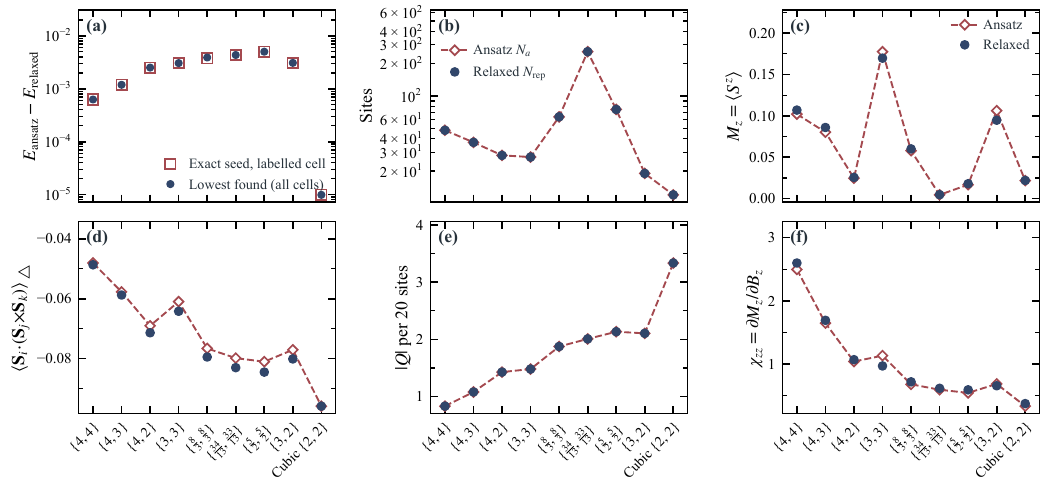}
 \caption{\textbf{Comparison of the skyrmion phases at the points of Table~\ref{tab:p41-points} to their unrestricted minimized states.}
 (a) Energy lowering per site under relaxation: the single relaxation from the exact ansatz seed on the labeled cell (squares)
 and the lowest state found over all cells (circles).
 (b) Ansatz cell size $N_a$ and relaxed repeat cell $N_{\rm rep}$. (c) Magnetization per site. (d) Scalar chirality $S^3\bar\chi$ per counterclockwise triangle.
 (e) Topological charge density, as $|Q|$ per 20 sites where $Q$ is the total charge of the magnetic cell $Q=-2N\cdot n_{sk}$ with $n_{sk}$ is the skyrmion density. (f) Longitudinal susceptibility: regular response of the optimized ansatz (diamonds) and the static
 response of the relaxed stationary state (circles). Dashed lines connect the ansatz values to guide the eye.}
 \label{fig:p41-field}
\end{figure}

The result within this search is that at all nine points the lowest state found is the relaxed texture of the labelled
family on its own common-period cell (see Table~\ref{tab:p41-points} and Figs. \ref{fig:p41-textures} \ref{fig:p41-field}).

\begin{table}[!htbp]
 \centering
 \small\setlength{\tabcolsep}{2pt}
 \begin{tabular}{lcccccc}
 \hline
 Label & $\varphi$ & $B_z$ & $N$ & $Q$ & $E_{\rm ansatz}$ & $E_{\rm relaxed}$\\
 \hline
 $\{4,4\}$ & 1.2226 & 0.0405 & 48 & $-2$ & $-0.2804933$ & $-0.2811209$\\
 $\{4,3\}$ & 1.2656 & 0.0504 & 37 & $-2$ & $-0.2615324$ & $-0.2627247$\\
 $\{4,2\}$ & 1.3188 & 0.0240 & 28 & $-2$ & $-0.2383709$ & $-0.2408929$\\
 $\{3,3\}$ & 1.3916 & 0.1758 & 27 & $-2$ & $-0.2262781$ & $-0.2293397$\\
 $\{\tfrac83,\tfrac83\}$ & 1.4064 & 0.0867 & 64 & $-6$ & $-0.2109182$ & $-0.2148269$\\
 $\{\tfrac{34}{13},\tfrac{33}{13}\}$ & 1.4224 & 0.0075 & 259 & $-26$ & $-0.2035380$ & $-0.2079004$\\
 $\{\tfrac52,\tfrac52\}$ & 1.4406 & 0.0303 & 75 & $-8$ & $-0.1984447$ & $-0.2034777$\\
 $\{3,2\}$ & 1.4442 & 0.1470 & 19 & $-2$ & $-0.2060593$ & $-0.2091529$\\
 Cubic $\{2,2\}$ & 1.5108 & 0.0597 & 12 & $-2$ & $-0.1977402$ & $-0.1977501$\\
 \hline
 \end{tabular}
 \caption{Representative points of the labelled phases of Fig.~\ref{fig:ansatz_diagram}(b) and energies per site of the optimized ansatz and of the lowest unrestricted state found.
 In every case the lowest state lies on the labelled family's own cell. $Q$ is the charge of the whole $N$-site magnetic cell, which holds $N\cdot n_{sk}$ skyrmions of charge $-2$ each ($n_{sk}$ is the skyrmion density as defined in Fig.~\ref{fig:ansatz_diagram}(d)), so $Q=-6$, $-26$ and $-8$ for $\{\tfrac83,\tfrac83\}$, $\{\tfrac{34}{13},\tfrac{33}{13}\}$ and $\{\tfrac52,\tfrac52\}$ correspond to three, thirteen and four $Q=-2$ skyrmions per cell.}
 \label{tab:p41-points}
\end{table}

\section{A horizontal cut at $B_z=0.1$}
\label{supp:horizontal}
\begin{figure}[!htbp]
\centering
\includegraphics[width=\textwidth]{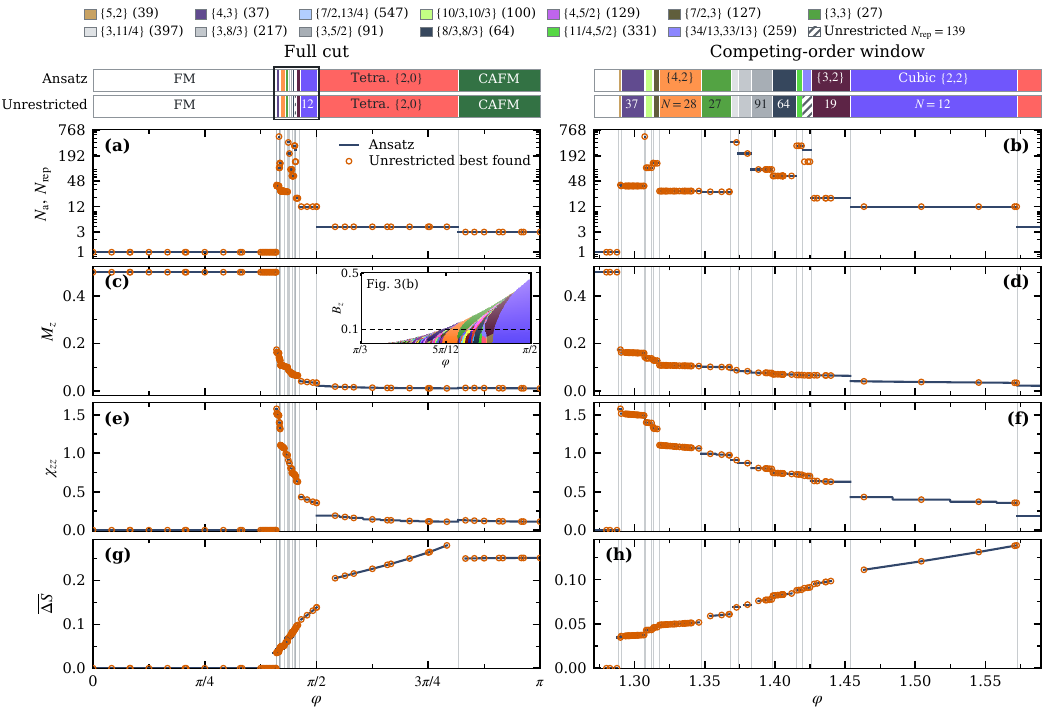}
\caption{\textbf{Horizontal cut at $B_z=0.1$}: the whole cut (left) and the competing-order window $1.28\lesssim\varphi\lesssim1.59$ (right),
marked by the rectangle on the left strips. The two strips show the ansatz and the unrestricted states, and the key names their
narrow regions, with the cell size $N_a$ in parentheses. Rows show the repeating cell size, the
classical magnetization, $\chi_{zz}=\partial M_z/\partial B_z$ at fixed $\varphi$, and the mean spin reduction. The spin
reduction is not computed for cells above 450 sites. The inset in (c) is
Fig.~\ref{fig:ansatz_diagram}(b) with this cut marked. Thin vertical lines mark ansatz boundaries.}
\label{fig:horizontal-cut}
\end{figure}

The constant field $B_z=0.1$ crosses the skyrmion window of Fig.~\ref{fig:ansatz_diagram}(b) from the ferromagnet to the
cubic $\{2,2\}$ crystal, through the labelled $\{4,3\}$, $\{4,2\}$, $\{3,3\}$, $\{8/3,8/3\}$ and $\{3,2\}$ regions and many
narrow unlabelled ones. Beyond $\varphi=\pi/2$ it continues through the tetrahedral and canted $120^\circ$ states of
Fig.~\ref{fig:ansatz_diagram}(a). Along this line we compared the
skyrmion-lattice ansatz with free relaxation on general cells. Figure~\ref{fig:horizontal-cut} shows the whole cut and the competing-order window
$1.28\lesssim\varphi\lesssim1.59$, with every state drawn in its color of Fig.~\ref{fig:ansatz_diagram}.

\begin{figure}[!htbp]
\centering
\includegraphics[width=0.8\textwidth,height=0.6\textheight,keepaspectratio]{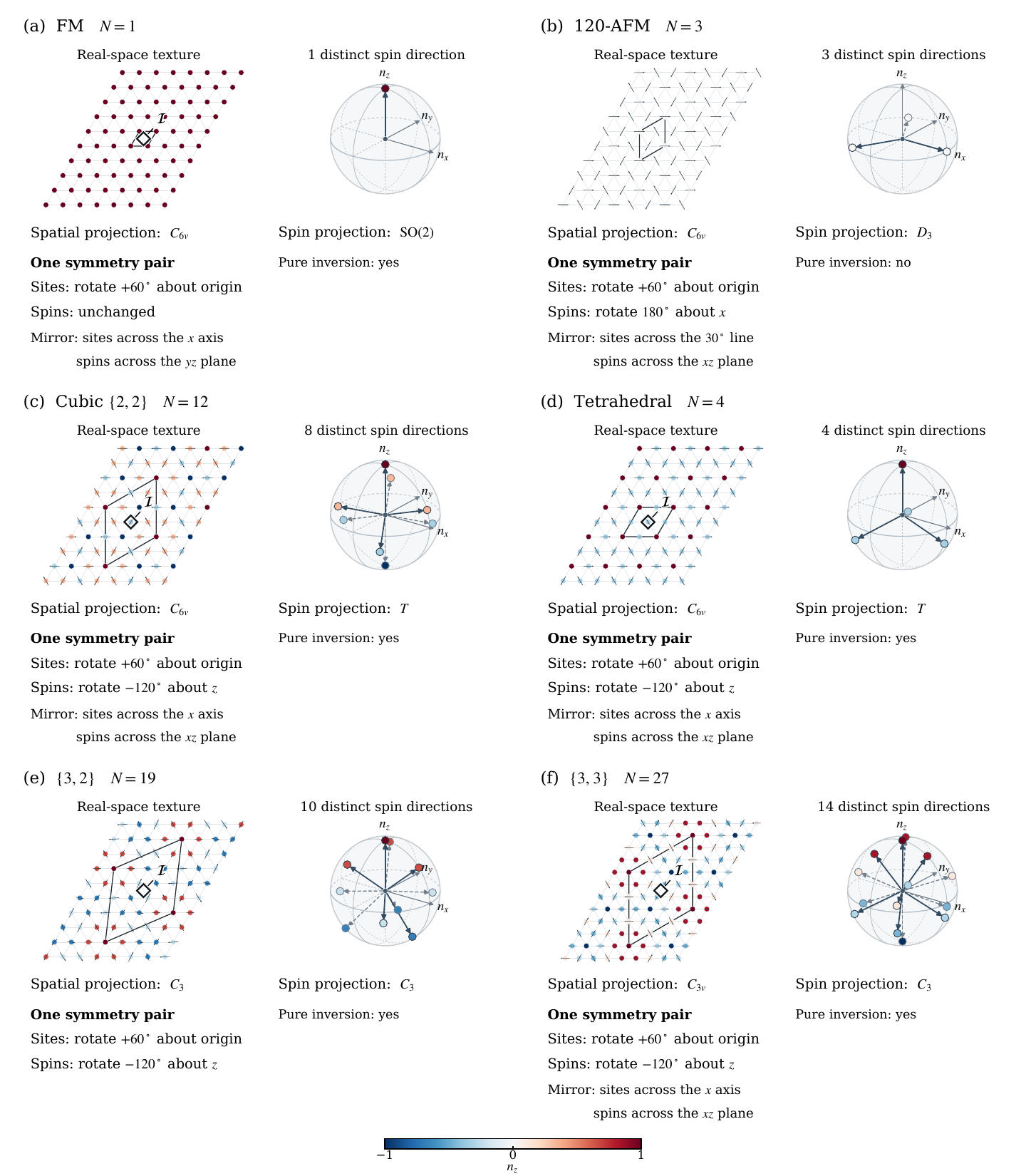}
\caption{\textbf{Symmetry of six named ansatz representatives at
$B_z=0$.} Lattice textures and distinct actual spin directions
are shown separately.
Spatial and proper-spin groups are the projections in
Eq.~\eqref{eq:horizontal-group-projections}. An open diamond labeled $\mathcal I$ marks one verified real-space
inversion center $\mathbf c_I$: the site action
$\mathbf r\mapsto2\mathbf c_I-\mathbf r$ leaves every spin unchanged.}
\label{fig:horizontal-symmetry-atlas-B0}
\end{figure}

\section{Symmetries of the different textures}
\label{sec:symmetry}
Now we analyze the symmetries of the various spin textures of the phase diagram and their constraints on the measurable magnetic susceptibility tensor.
\subsection{Symmetries of the chiral Hamiltonian and magnetic textures: basic requirements}\label{supp:sub25}
Firstly, the scalar-chirality interaction breaks time reversal at a fixed nonzero
$J_\chi$, but preserves every proper global spin rotation. Consequently, the
continuous spin symmetry is $SO(3)$ at zero field and $SO(2)$, or equivalently
$U(1)$, about $z$ at $B_z>0$. The field explicitly removes rotations that tilt
$z$; however it does not remove rotations about $z$.

The absence of spin--orbit coupling in our Hamiltonian means that a spin rotation does not have to equal
the associated spatial rotation. We therefore describe a texture by
spin-space operations $[U\Vert\{A|\mathbf t\}]$, where $A$ acts in real space with real space translation $\mathbf{t}$ and $U$ acts in spin space, rather than a
magnetic point group \cite{Etxebarria2025}. In the
triangular-lattice coordinates, an operation is a symmetry of a given texture only if it leaves it invariant
\begin{equation}
 \begin{aligned}
 \mathbf n(A\mathbf r+\mathbf t)&=U\mathbf n(\mathbf r)
 \quad\text{at every site}\; \mathbf{r},
 \end{aligned}
 \label{eq:horizontal-spin-space-test}
\end{equation}
where $\mathbf S_i=S\mathbf n_i$. At generic $J_\chi\ne0$, an allowed
symmetry of the Hamiltonian satisfies
\begin{equation}
 \det A\,\det U=+1,\qquad
 U\hat{\mathbf z}=\hat{\mathbf z}\quad(B_z>0).
 \label{eq:horizontal-chiral-operation}
\end{equation}
The first condition follows because a lattice reflection reverses the
counterclockwise triangle orientation, while an improper spin transformation
reverses the scalar triple product. Thus a bare lattice mirror is not a
symmetry of this chiral Hamiltonian. A mirror can survive when accompanied
by an improper spin operation, which represents time reversal combined with
a proper spin rotation. At $J_\chi=0$ this determinant requirement is absent.

\subsection{Point groups of the magnetic orders}\label{supp:sub26}

We first form the full spin point group $\mathcal P$ by discarding
translations from the accepted spin-space operations. Here ``accepted''
requires both texture invariance, Eq.~\eqref{eq:horizontal-spin-space-test},
and the Hamiltonian and field conditions in
Eq.~\eqref{eq:horizontal-chiral-operation}. Real space and spin projections specify
which part of this group is being considered:
\begin{equation}
 \begin{aligned}
 \mathcal P&=\{(U,A):\exists\,\mathbf t,\ \text{s.t. } (U,A,\mathbf t)
                  \text{ is accepted}\},\\
 G_r&=\{A:\exists\,U,\ (U,A)\in\mathcal P\},\\
 G_s^+&=\{U:\det U=1,\ \exists\,A,\ (U,A)\in\mathcal P\}.
 \end{aligned}
 \label{eq:horizontal-group-projections}
\end{equation}
$G_r$ is the spatial point-group projection after translations are
discarded; $G_s^+$ is the proper spin-rotation projection. Neither projection alone specifies
the full spin-space group. However, our main focus will be on the latter since it is the one which constrains the magnetic susceptibility tensor, even when a spin rotation requires an
accompanying lattice translation.

\subsection{Point-group constraints on the magnetic susceptibility tensor}\label{supp:sub27}
On a regular stationary branch, the magnetic susceptibility static equilibrium tensor is
\begin{equation}
 \chi_{\alpha\beta}
 =\frac{\partial M_\alpha}{\partial B_\beta}
 =-\frac{\partial^2 E_{\min}}{\partial B_\alpha\partial B_\beta}.
 \label{eq:horizontal-static-chi-definition}
\end{equation}
For a fixed stationary state, a spin symmetry constrains this
static susceptibility by
\begin{equation}
 \boldsymbol\chi=U\boldsymbol\chi U^{\mathsf T}.
 \label{eq:horizontal-neumann-spin}
\end{equation}
The spin matrix $U$, rather than the real-space matrix $A$, acts on both
indices \cite{Etxebarria2025}. Since the static tensor is an energy Hessian, it is symmetric.
Writing its six initially independent entries as
\begin{equation}
 \boldsymbol\chi=\begin{pmatrix}
 a&d&e\\d&b&f\\e&f&c
 \end{pmatrix},\qquad
 R_3=\begin{pmatrix}
 -\tfrac12&-\tfrac{\sqrt3}{2}&0\\
 \tfrac{\sqrt3}{2}&-\tfrac12&0\\
 0&0&1
 \end{pmatrix},
 \label{eq:horizontal-chi-generator}
\end{equation}
where $R_3$ is a three-fold rotation around the z-axis. The condition $R_3\boldsymbol\chi R_3^{\mathsf T}
=\boldsymbol\chi$ gives $a=b$ and $d=e=f=0$. Therefore
\begin{equation}
 \chi_{\rm ax}\equiv
 \begin{pmatrix}
 \chi_\perp&0&0\\0&\chi_\perp&0\\0&0&\chi_\parallel
 \end{pmatrix}.
 \label{eq:horizontal-axial-form}
\end{equation}
This two-parameter form follows from $C_3$, $D_3$, or $SO(2)$;
the extra twofold rotations of $D_3$ do not further restrict a symmetric
rank-two tensor. Thus all six finite-field states considered in this section
have the axial point-group constraint in Table~\ref{tab:horizontal-symmetries}.

For $T$, choose spin axes in which generators include
\begin{equation}
 C_{2x}=\operatorname{diag}(1,-1,-1),\qquad
 C_{2y}=\operatorname{diag}(-1,1,-1),\qquad
 C_{3,[111]}=\begin{pmatrix}0&0&1\\1&0&0\\0&1&0\end{pmatrix}.
 \label{eq:horizontal-tetra-generators}
\end{equation}
The twofold generators set $d=e=f=0$; the cyclic generator sets
$a=b=c$. The zero-field cubic and tetrahedral states therefore
obey the one-parameter constraint
\begin{equation}
 \chi_{\rm iso}\equiv\chi_0\,\mathbf I_3.
 \label{eq:horizontal-isotropic-form}
\end{equation}
In contrast, a texture
with only $G_s^+=C_1$ can have all six symmetric entries allowed by its
point group. Pure spatial inversion has $U=\mathsf I_3$ and adds no
constraints. This distinction is
relevant to the relaxed $N=91$, $N=127$ and $N=129$ states, whose only
point operation is inversion, and to the $N=217$, $331$ and $397$ states,
which have none.

\subsection{Additional constraint from free spin rotation}\label{supp:sub28}
For this Hamiltonian, a global orientation of  every spin and the applied field by the same proper rotation $R$ is a symmetry of the Hamiltonian:
\[
 \mathcal H(\{R\mathbf S_i\};R\mathbf B)
 =\mathcal H(\{\mathbf S_i\};\mathbf B).
\]
The exchange and scalar-chirality terms are unchanged by $R$, and the
Zeeman term is unchanged because
$(R\mathbf B)\cdot(R\mathbf S_i)=\mathbf B\cdot\mathbf S_i$.
Thus two fields of equal magnitude have the same minimized energy:
rotating a minimizing texture supplies a minimizing texture for the
rotated field.

At fixed $\varphi$, write $B=|\mathbf B|$ and
$\hat{\mathbf B}=\mathbf B/B$. On a smooth equilibrium branch, the
energy per site therefore depends only on $B$. Taking its field
derivative gives the magnetization per site:
\begin{equation}
 E_{\min}(\mathbf B)=F(B),\qquad
 \mathbf M=-\frac{\partial E_{\min}}{\partial\mathbf B}
          =M(B)\hat{\mathbf B},\qquad
 M(B)=-F'(B).
 \label{eq:horizontal-rotational-energy}
\end{equation}
where $F$ is the minimum energy; a function of the magnitude of the field. In particular, the freely equilibrated magnetization is parallel to the
field.

The susceptibility differentiates both the magnitude $M(B)$ and
the direction $\hat{\mathbf B}$. For $B>0$, the required chain-rule
identities are
\[
 \frac{\partial B}{\partial B_\beta}=\hat B_\beta,
 \qquad
 \frac{\partial\hat B_\alpha}{\partial B_\beta}
 =\frac{\delta_{\alpha\beta}-\hat B_\alpha\hat B_\beta}{B}.
\]
Applying the product rule to $M_\alpha=M(B)\hat B_\alpha$ gives
\[
 \chi_{\alpha\beta}
 =\frac{dM}{dB}\frac{\partial B}{\partial B_\beta}\hat B_\alpha
  +M(B)\frac{\partial\hat B_\alpha}{\partial B_\beta}.
\]
Substituting the two identities separates the response perpendicular
and parallel to the field:
\begin{equation}
 \chi_{\alpha\beta}
 =\frac{M(B)}{B}\bigl(\delta_{\alpha\beta}
       -\hat B_\alpha\hat B_\beta\bigr)
 +\frac{dM}{dB}\hat B_\alpha\hat B_\beta.
 \label{eq:horizontal-susceptibility-ward}
\end{equation}
For $\mathbf B=B_z\hat{\mathbf z}$ with $B_z>0$, this becomes
\begin{equation}
 \boldsymbol\chi_{_{B_z}}
 =\operatorname{diag}\left(\frac{M_z}{B_z},
                          \frac{M_z}{B_z},
                          \frac{dM_z}{dB_z}\right).
 \label{eq:horizontal-chi-tensor}
\end{equation}
The transverse and longitudinal entries have different origins.
A small transverse field $\delta B_x$ tilts the field through
$\delta B_x/B_z$ without changing its magnitude to first order.
The magnetization follows that tilt, so
$\delta M_x=(M_z/B_z)\delta B_x$; the same argument holds for $y$.
A small longitudinal field $\delta B_z$ instead changes the field
magnitude, giving $\delta M_z=(dM_z/dB_z)\delta B_z$.

This result uses the rotational property of the Hamiltonian, not a point symmetry of the chosen texture. It therefore also holds for freely oriented unrestricted states.

\section{Magnon entropy, specific heat and free energy}
\label{sec:spin-entropy}
The magnetic phases found above differ not only in their ground-state energies and magnon spectra but also in how much entropy their spins carry at low temperature. This matters for the stability of the spin ordering of the Wigner crystal at small temperatures. 
In this section, we compute the spin entropy across the phase diagram of Fig.~\ref{fig:ansatz_diagram} at low temperature and also calculate the magnon specific heat and the thermal free energy.

\subsection{Magnon entropy}\label{supp:sub30}
In each ordered phase the ground state is a single texture, up to global symmetry operations, so $S\to0$ as $T\to0$. At $0<T\ll\tilde J$ the only configurations that remain accessible are small deviations from the ordered texture, the spin waves excitations. The low-temperature spin entropy is therefore the entropy of a gas of magnons.

\begin{figure}[!htbp]
 \centering
 \includegraphics[width=0.95\textwidth]{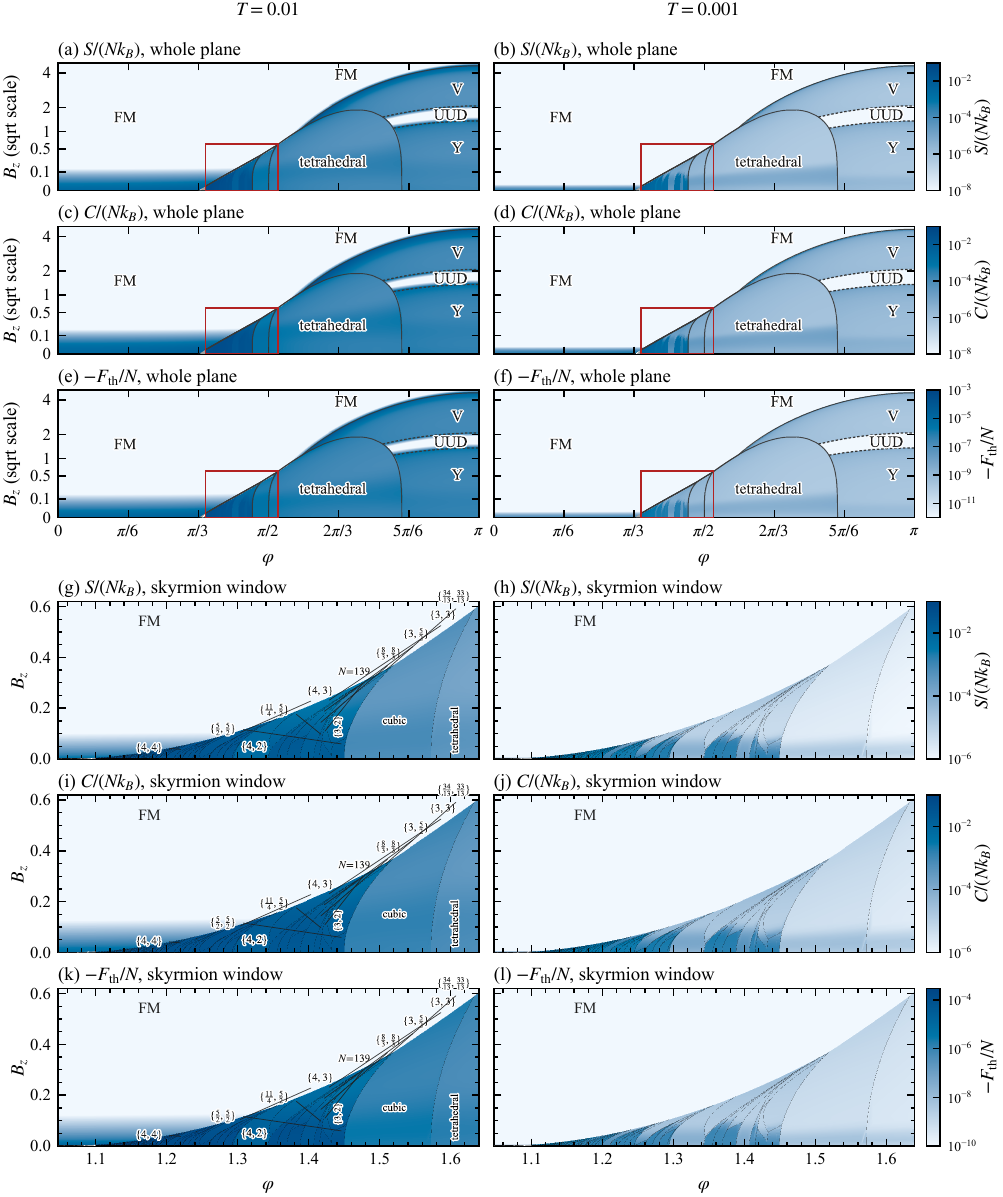}
 \caption{\textbf{Magnon entropy, specific heat and thermal free energy across the phase diagram at $T=0.01$ (left) and $T=0.001$ (right).}
 (a), (b) $S/N$, Eq.~\eqref{eq:se-S}, (c), (d) $C/N$, Eq.~\eqref{eq:se-cx}, and (e), (f) $-F_{\rm th}/N$, Eq.~\eqref{eq:se-F}, over the
 whole $(\varphi,B_z)$ plane. (g), (h) $S/N$, (i), (j) $C/N$ and (k), (l) $-F_{\rm th}/N$ in the skyrmion window, marked by the
 rectangle in (a)--(f).
 The tiny tail at $\pi/3<\varphi<1.10$, $B_z\lesssim0.005$ is not computed. Each row shares one logarithmic color scale, and
 values below its lower end are drawn white. The zero-point energy is not included in $F_{\rm th}$. On finer integration meshes
 the $T=0.001$ values change by less than $0.5\%$.}
 \label{fig:se-thermo}
\end{figure}

In linear spin-wave theory the paraunitary transformation brings the Hamiltonian of Eq.~\eqref{eq:H2} to the diagonal form
\begin{equation}
 H_2=E_0+\sum_{\bm k,\nu}\omega_\nu(\bm k)\Big(b^\dagger_{\nu\bm k}b_{\nu\bm k}+\tfrac12\Big),
 \label{eq:se-H2}
\end{equation}
a set of independent harmonic oscillators, one for every magnetic-zone momentum $\bm k$ and branch $\nu$. A single oscillator of frequency $\omega$ holds $n=0,1,2,\dots$ quanta. Its partition function is $z=\sum_n e^{-n\omega/T}=(1-e^{-\omega/T})^{-1}$, and its free energy is $f=T\ln(1-e^{-\omega/T})$. The entropy $s=-\partial f/\partial T$ depends only on the ratio $x=\omega/T$,
\begin{equation}
 s(x)=\frac{x}{e^{x}-1}-\ln\!\big(1-e^{-x}\big)=(1+n)\ln(1+n)-n\ln n ,
 \label{eq:se-sx}
\end{equation}
where $n=1/(e^x-1)$ is the Bose occupation. The second form is the familiar counting of indistinguishable bosons in one state. The oscillators are independent, so their entropies add
\begin{equation}
 \frac{S}{N}=\frac{1}{N_{\rm c}}\Big\langle\sum_{\nu=1}^{N_{\rm c}}s\big(\omega_\nu(\bm k)/T\big)\Big\rangle_{\rm MBZ}=\int_0^\infty\! d\omega\,g(\omega)\,s(\omega/T),
 \label{eq:se-S}
\end{equation}
where $N_{\rm c}$ is the number of sites of the magnetic cell, the average runs over the magnetic Brillouin zone, and $g(\omega)$ is the magnon density of states per site, normalized to $\int g\,d\omega=1$. Figure~\ref{fig:se-thermo} maps $S/N$ at $T=0.01$ and $T=0.001$ over the whole phase diagram [panels (a),(b)] and in the skyrmion window [panels (g),(h)]. In the Y and V states the accidental zero mode is given its order-$1/S$ pseudo-Goldstone gap, obtained from the curvature of the zero-point energy on the degenerate manifold~\cite{afmQOBDRau2018}, and on the UUD plateau the gaps of Eq.~\eqref{main:eq-uud-gaps} are used.

\subsection{Free energy and specific heat}\label{supp:sub31}

The partition function of independent oscillators is the product of the single-oscillator ones, $Z=e^{-E_0/T}\prod_{\bm k,\nu}z_{\nu\bm k}$, so $F=-T\ln Z=E_0+F_{\rm th}$ with the thermal free energy per site
\begin{equation}
 \frac{F_{\rm th}}{N}=\frac{T}{N_{\rm c}}\Big\langle\sum_{\nu}\ln\!\big(1-e^{-\omega_\nu(\bm k)/T}\big)\Big\rangle_{\rm MBZ}.
 \label{eq:se-F}
\end{equation}
The ground-state energy $E_0$ of Eq.~\eqref{eq:se-H2} contains the classical energy and the zero-point energy $\tfrac12\sum\omega$ of the magnons. It does not depend on $T$, and we leave it out of $F_{\rm th}$. Every term of Eq.~\eqref{eq:se-F} is negative, so thermal magnons always lower the free energy. The thermal energy is $U_{\rm th}=F_{\rm th}+TS$, and the specific heat at fixed field is
\begin{equation}
 \frac{C}{N}=T\frac{\partial (S/N)}{\partial T}=\frac{1}{N_{\rm c}}\Big\langle\sum_{\nu}c\big(\omega_\nu(\bm k)/T\big)\Big\rangle_{\rm MBZ},\qquad
 c(x)=\frac{x^2e^x}{(e^x-1)^2}.
 \label{eq:se-cx}
\end{equation}
therefore
\begin{equation}
 \frac{C}{N}=\int_0^\infty d\omega\,g(\omega)\,c(\omega/T).
 \label{main:eq-C}
\end{equation}

 The free energy, $F_{\rm th}=-\int_0^T S(T')\,dT'$, decides the thermal competition between phases: of two states with ground-state energies $E_0^{(1)}$ and $E_0^{(2)}$, the one with the lower $E_0+F_{\rm th}$ wins at temperature $T$, so the state with more soft magnons is more favored upon heating.

\subsection{Power laws of $S,C,F_{th}$}\label{supp:sub32}
For a gapless mode with linear dispersion $\omega=v|\bm k|$, and for a gapless quadratic dispersion $\omega=D|\bm k|^2$, and for a $\Delta$-gapped $\omega=\Delta+D|\bm k|^2$ dispersion, evaluating the integral in Eq.~\eqref{eq:se-S}, and using $\int_0^\infty x\,s(x)\,dx=3\zeta(3)$ and $\int_0^\infty s(x)\,dx=\pi^2/3$ (with lattice constant $a=1$), gives respectively
\begin{align}
 \text{linear: }&\frac{S}{N}=\frac{3\sqrt3\,\zeta(3)}{8\pi^2}\,T^2\!\int_0^{2\pi}\!\frac{d\theta}{v(\theta)^2}
 \nonumber\\
 &\phantom{\frac{S}{N}}=\frac{3\sqrt3\,\zeta(3)}{4\pi}\,\frac{T^2}{v^2}\quad,
 \label{eq:se-linear}\\
 \text{quadratic: }&\frac{S}{N}=\frac{\sqrt3\,\pi}{24}\,\frac{T}{D},
 \label{eq:se-quadratic}\\
 \text{gapped: }&\frac{S}{N}\simeq\frac{\sqrt3}{8\pi D}\,(\Delta+2T)\,e^{-\Delta/T},\qquad T\ll\Delta .
 \label{eq:se-gapped}
\end{align}
This gives the power laws of the specific heat and of the free energy,
\begin{align}
 S=a_2T^2:&\quad C=2a_2T^2,\quad F_{\rm th}=-\tfrac13a_2T^3,\nonumber\\
 S=a_1T:&\quad C=a_1T,\quad\ \ F_{\rm th}=-\tfrac12a_1T^2,\nonumber\\
 \text{gapped:}&\quad C\simeq g\Big(\frac{\Delta^2}{T}+2\Delta+2T\Big)e^{-\Delta/T},\quad F_{\rm th}\simeq-gT^2e^{-\Delta/T},
 \label{eq:se-CFlaws}
\end{align}
with $g=\sqrt3/(8\pi D)$.

\end{document}